\documentclass[reprint, superscriptaddress, amsmath, amssymb, aps]{revtex4-2}

\usepackage{mathtools}
\usepackage{bm}
\usepackage{mathrsfs}
\usepackage{stmaryrd}
\usepackage{nicefrac}

\usepackage{array}
\usepackage{booktabs}
\usepackage{multirow}
\usepackage{makecell}
\usepackage{dcolumn}

\usepackage{graphicx}
\usepackage{subcaption}
\usepackage[dvipsnames]{xcolor}

\usepackage{siunitx}

\usepackage{xspace}
\usepackage[english]{babel}

\usepackage{hyperref}
\usepackage{cleveref}

\usepackage[T1]{fontenc}

\usepackage[cm]{sfmath}

\begin{document}

\title{Machine-learning solute--defect binding energies across the periodic table}

\author{Deepak Somani}
\affiliation{Laboratory of Materials Design and Simulation (MADES), Institute of Materials, \'{E}cole Polytechnique F\'{e}d\'{e}rale de Lausanne (EPFL), 1015 Lausanne, Switzerland}

\author{Anirudh Raju Natarajan}
\email{anirudh.natarajan@epfl.ch}
\affiliation{Laboratory of Materials Design and Simulation (MADES), Institute of Materials, \'{E}cole Polytechnique F\'{e}d\'{e}rale de Lausanne (EPFL), 1015 Lausanne, Switzerland}

\begin{abstract}
  Solute interactions with crystalline defects govern the macroscopic properties of alloys, yet computing their binding energies across chemical and defect spaces remains expensive. We introduce a framework that predicts solute--defect binding energies from first-principles calculations on defect-free bulk crystals alone. Two linear models using atomic cluster expansion descriptors are trained on density functional theory calculations of dilute solute substitutions in binary intermetallic prototypes, capturing static binding energies and solute-induced forces driving atomic relaxation. We parameterize the framework for 571 combinations of 16 metallic solvents and 36 solute elements. The models reproduce first-principles binding energies at grain boundaries, dislocations, vacancies, and self-interstitials. Predicted yield strengths for Al and Fe binary alloys agree with experiments. Grain-boundary segregation isotherms and solid-solution strengthening can be computed for all these chemistries. Rapid prediction of solute--defect binding energies across multiple defect types enables the simultaneous optimization of several defect-related properties, which we demonstrate by screening dilute tungsten alloys for additions that both resist grain growth and strengthen the grain interior.
\end{abstract}

\maketitle

\section{Introduction}
\label{sec:introduction}

Materials used in technological applications are typically polycrystalline and contain defects such as vacancies, dislocations, grain boundaries, and stacking faults. The interaction of solute atoms with these defects controls a wide range of macroscopic properties. Solute segregation to grain boundaries, for instance, can stabilize nanocrystalline microstructures against grain growth~\cite{WEISSMULLER1993261}, while favorable solute--dislocation interactions enhance the strength of alloys~\cite{FLEISGHER1961996, Labusch1970}. These phenomena are qualitatively well understood, and mechanistic models exist to predict the resulting properties. However, the quantitative inputs to these models, such as solute--defect binding energies, must be computed separately for each alloy chemistry and each defect type.

Solute--dislocation interactions have received significant attention, as they are the primary input to theories of solid-solution strengthening. Electronic structure calculations based on density functional theory (DFT) can provide accurate solute--dislocation binding energies, but require careful treatment of the long-range elastic fields surrounding the dislocation core. Flexible boundary conditions based on the lattice Green function enable first-principles dislocation calculations in small simulation cells~\cite{Trinkle_lattice_green, Woodward_Trinkle_DFT_disl}. Cheaper alternatives include elastic estimates based on solute misfit volumes~\cite{Nag_2020}, classical interatomic potentials that trade accuracy for speed~\cite{Ghafarollahi_Maresca_Curtin_BCC}, and machine-learned interatomic potentials trained on large datasets of electronic structure calculations~\cite{screw_mlip}. The binding energies are the inputs to analytical strengthening theories that predict the critical resolved shear stress (CRSS) as a function of temperature, strain rate, and composition. For face-centered cubic (FCC) alloys, a theory built on the interaction of solutes with edge dislocations quantitatively reproduces experimental yield stress measurements across several binary and multicomponent systems~\cite{LEYSON_CURTIN_Al, VARVENNE_CURTIN_FCC}. An analogous theory for body-centered cubic (BCC) alloys, where screw-dislocation motion governs plastic flow, captures the characteristic plateau in strength observed at elevated temperatures. It agrees well with experiments for a wide range of refractory binary alloys and high-entropy alloys~\cite{MARESCA_CURTIN_BCC, Ghafarollahi_Maresca_Curtin_BCC, GHAFAROLLAHI_Curtin_BCC}. In each case, however, the binding energies must be recomputed for every solute--solvent combination.

Solute interactions with planar defects such as grain boundaries and stacking faults have also been studied extensively, because they control microstructural stability and mechanical response. High-throughput electronic structure calculations have mapped the segregation and cohesion effects of solutes at specific grain boundaries in metals such as iron~\cite{MAI_Fe} and the stacking fault energies of dilute magnesium alloys~\cite{AHMAD_CURTIN_Mg}. These calculations identified chemistries that improve the strength and toughness of steels or promote ductility in magnesium alloys. A parallel line of research addresses solute interactions with the full population of grain-boundary sites in a polycrystal. Because each grain-boundary site has a distinct local atomic environment, a complete description of segregation requires the full spectrum of site-specific segregation energies rather than a single representative value~\cite{MATSON_SCHUH_GB}. To construct these spectra, initial work combined large-scale atomistic simulations based on empirical interatomic potentials with machine learning to identify a representative set of local environments and predict their segregation energies~\cite{Wagih_Schuh_2020_EAM}. Subsequent work replaced the empirical potentials with coupled quantum-mechanics/molecular-mechanics (QM/MM) calculations~\cite{Wagih_Schuh_2022}. More recent extensions incorporate vibrational entropy, non-dilute solute--solute interactions, and universal machine-learned interatomic potentials~\cite{TUCHINDA_SCHUH_GB_Vibration, schuh_solute_solute, MATSON_SCHUH_GB}. These spectra are the input to segregation theories built on extensions of the McLean isotherm~\cite{mclean1957grain}. All of these approaches, however, rely on either expensive first-principles methods or interatomic potentials of limited transferability. They are also parameterized for a specific defect type, so describing solutes at any other defect requires a new model.

Here we introduce a framework that predicts solute--defect binding energies across the periodic table from first-principles calculations that never contain the defect. Prior work computes these energies by explicitly placing a solute atom near the defect in an electronic structure or atomistic simulation. We instead exploit the observation that the local atomic environments at defects such as grain boundaries and dislocations resemble those found in bulk structural prototypes, including topologically close-packed phases. We use DFT to compute the energies of dilute solute substitutions in a small set of structurally distinct prototypes mined from crystallographic databases. These energies train a linear model on atomic cluster expansion descriptors~\cite{ACE_formalism}. The model learns how a solute interacts with arbitrary local environments of the solvent. A second, simpler model of the solute-induced forces accounts for local relaxation. Together, the two models predict solute--defect binding energies for a wide range of defects and alloy chemistries. We parameterize the framework for 16 metallic solvents and 36 solute elements. We validate its predictions against direct DFT calculations of solute--defect binding energies reported in the literature and against measured yield strengths of Al and Fe alloys. We then screen dilute solute additions to tungsten for alloys that are simultaneously stabilized in nanocrystalline form through grain-boundary segregation and strengthened through solid-solution effects. This example illustrates how binding energies computed consistently across defect types enable the design of alloys against multiple properties simultaneously.

\section{Results}
\label{sec:results}

\subsection{A general learning framework for quantifying solute--defect binding energies}

\begin{figure}
  \centering
  \includegraphics[width=0.48\textwidth]{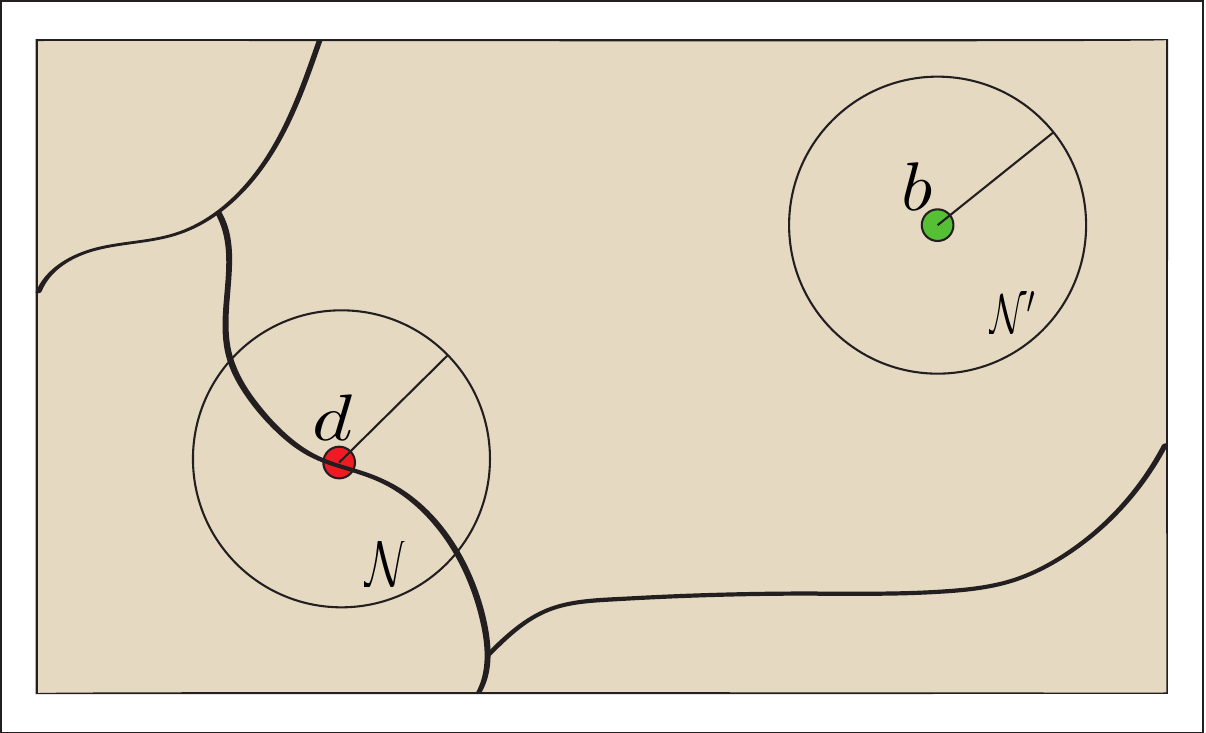}
  \caption{Schematic of the solute--defect binding energy and the local environments around each site. A single solute occupies either a defect site $d$, here on a grain boundary, or a bulk site $b$ in the grain interior, with all remaining sites occupied by the solvent. The binding energy is the difference between the two total energies. Circles mark the local atomic environments $\mathcal{N}$ and $\mathcal{N}^{\prime}$ of the two sites, which set the static contribution to the binding energy.}
  \label{fig:solute_defect_binding_energy_schematic}
\end{figure}

The solute--defect binding energy measures the energetic preference of a solute atom for a defect site over a bulk site. It is the energy difference between two crystals that differ only in the location of a single solute atom $X$ dissolved in a solvent $S$ (\cref{fig:solute_defect_binding_energy_schematic}):
\begin{multline}
  \label{eq:solute_defect_binding_energy}
  \Delta E_{d}^{\textrm{binding}} = E(\{\sigma_{d}=X,\sigma_{i\neq d}=S\},\bm{r}_{d}^{*}) \\
  - E(\{\sigma_{b}=X,\sigma_{i\neq b}=S\},\bm{r}_{b}^{*})
\end{multline}
where $\sigma_{i}$ denotes the chemical species occupying site $i$. The first term is the total energy of the crystal with the solute at defect site $d$ and the solvent on all remaining sites, evaluated at the relaxed atomic positions $\bm{r}_{d}^{*}$. The second term is the corresponding energy with the solute at a bulk site $b$, representative of the undefected lattice, evaluated at its relaxed positions $\bm{r}_{b}^{*}$. A negative binding energy indicates that the solute prefers the defect site. The binding energy can be decomposed into a static contribution evaluated at the pure-solvent reference positions $\bm{r}_0$ and relaxation contributions from the atomic displacements induced by the solute:
\begin{equation}
  \label{eq:solute_defect_binding_energy_with_relaxation}
  \begin{split}
    \Delta E_{d}^{\textrm{binding}} & = E(\{\sigma_{d}=X,\sigma_{i\neq d}=S\},\bm{r}_0)       \\
    & - E(\{\sigma_{b}=X,\sigma_{i\neq b}=S\},\bm{r}_0)       \\
    & + \Delta E_{d}^{\textrm{relaxation}} - \Delta E_{b}^{\textrm{relaxation}}
  \end{split}
\end{equation}
where $\Delta E_{d}^{\textrm{relaxation}} = E(\{\sigma_{d}=X,\sigma_{i\neq d}=S\},\bm{r}_{d}^{*}) - E(\{\sigma_{d}=X,\sigma_{i\neq d}=S\},\bm{r}_{0})$ is the energy change upon relaxing from $\bm{r}_{0}$ to $\bm{r}_{d}^{*}$, and $\Delta E_{b}^{\textrm{relaxation}}$ is defined analogously for the bulk site. The reference positions $\bm{r}_{0}$ are those of a relaxed pure-solvent crystal containing both bulk-like and defect regions such as grain boundaries or dislocations. They include the relaxation of the pure solvent, but not the displacements induced by the solute. \Cref{eq:solute_defect_binding_energy_with_relaxation} can be written more compactly as:
\begin{equation}
  \label{eq:solute_defect_binding_energy_with_relaxation_redefined}
  \Delta E_{d}^{\textrm{binding}} = \Delta E_{d}^{\textrm{static}} - \Delta E_{b}^{\textrm{static}} + \Delta E_{d}^{\textrm{relaxation}} - \Delta E_{b}^{\textrm{relaxation}}
\end{equation}
where $\Delta E_{d}^{\textrm{static}} = E(\{\sigma_{d}=X,\sigma_{i\neq d}=S\},\bm{r}_0) - E(\{\sigma_{i}=S\},\bm{r}_0)$ is the energy of substituting the solute at the defect site relative to the pure-solvent crystal, both evaluated at the positions $\bm{r}_0$, and $\Delta E_{b}^{\textrm{static}}$ is the analogous quantity for the bulk site. Neither term has a direct physical interpretation in isolation, as each depends on the choice of reference energy. Their difference, which enters the binding energy, is well defined and independent of the reference. \Cref{eq:solute_defect_binding_energy_with_relaxation_redefined} is an exact decomposition of the binding energy into static and relaxation contributions. The framework developed here constructs a separate model for each contribution. Neither model requires explicit calculations on large crystals containing a solute at a defect or bulk site.

We now show that the static contribution $\Delta E_{d}^{\textrm{static}}$ depends only on the local atomic environment of the substituted site. Consider a crystal containing $N$ atomic sites, each occupied by either the solvent or the solute. A configuration of the crystal is described by an occupation vector $\vec{\sigma}$ and a set of atomic coordinates $\bm{r} = \{\vec{r}_1, \vec{r}_2, \cdots, \vec{r}_N\}$. The energy of a configuration can be expressed as a sum over cluster interactions of increasing body order,
\begin{equation}
  E(\vec{\sigma},\bm{r}) =
  \underbrace{\sum_{i} E^{(1)}_{i}}_{\text{one-body}} +
  \underbrace{\sum_{i<j} E^{(2)}_{ij}}_{\text{pairs}} +
  \underbrace{\sum_{i<j<k} E^{(3)}_{ijk}}_{\text{triplets}} + \cdots
\end{equation}
where $(i,j,k)$ denotes distinct sites of the crystal. This can be written compactly as:
\begin{equation}
  E = \sum_C \mathcal{E}_C,
\end{equation}
where $\mathcal{E}_C$ denotes the contribution of cluster $C$. This decomposition is general and does not assume any specific functional form or truncation.

At fixed atomic positions, substituting a solute at site $d$ modifies only the contributions from clusters containing $d$. The static energy difference at the defect site is therefore:
\begin{equation}
  \Delta E_{d}^{\textrm{static}} =
  \sum_{\substack{C \\ d \in C}}
  \left[
    \mathcal{E}_C^{\text{solute}} - \mathcal{E}_C^{\text{pure}}
  \right].
  \label{eq:defect_cluster_exact}
\end{equation}
Since all contributing clusters contain $d$, and cluster contributions decay with the distance between their sites, $\Delta E_{d}^{\textrm{static}}$ depends only on the local environment of site $d$ and can be expanded as:
\begin{equation}
  \Delta E_{d}^{\textrm{static}} = \sum_\nu V_{\nu} \, \Phi_{d,\nu} (\bm{r}),
  \label{eq:defect_local_function}
\end{equation}
where $V_\nu$ are expansion coefficients and $\Phi_{i,\nu}$ are descriptors of the local environment around any site $i$, here evaluated at site $i=d$. These descriptors must be invariant under rigid rotations, translations, inversions, and permutations of atoms of the same species. The expansion in \cref{eq:defect_local_function} is formally exact in the limit of an infinite basis, but in practice must be truncated. Modern interatomic potentials manage this truncation through non-linear functional forms or neural networks. Here we use a linear expansion and construct the descriptors $\Phi_{i,\nu}$ using the atomic cluster expansion (ACE) formalism~\cite{ACE_formalism}.

An identical expression holds for $\Delta E_{b}^{\textrm{static}}$, with the bulk site $b$ replacing $d$. Since the coefficients $V_\nu$ are shared between both expressions, the static contribution to the binding energy depends only on the difference in local descriptors between the defect and bulk sites.

Evaluating the relaxation contributions $\Delta E_{d}^{\textrm{relaxation}}$ and $\Delta E_{b}^{\textrm{relaxation}}$ requires the relaxed positions $\bm{r}_{d}^{*}$ and $\bm{r}_{b}^{*}$, which differ from the pure-solvent equilibrium positions $\bm{r}_0$ because of the forces the solute exerts on its neighbors. Given a model for the interatomic interactions, the relaxed configuration is obtained by minimizing the total energy:
\begin{equation}
  E(\{\sigma_d = X, \; \sigma_{i \neq d} = S\}, \bm{r}^*) =
  \min_{\bm{r}} \; E(\{\sigma_d = X, \; \sigma_{i \neq d} = S\}, \bm{r}).
  \label{eq:minimize_energy}
\end{equation}
Decomposing the total energy into a pure-solvent reference term and a solute-induced perturbation gives $E(\{\sigma_d = X, \; \sigma_{i \neq d} = S\}, \bm{r}) = E_{\text{ref}}^{S}(\bm{r}) + \Delta E_{d}^{\text{solute}}(\bm{r})$. In the picture introduced by Kanzaki~\cite{KANZAKI195724}, the solute modifies local interactions and acts as a source of perturbative forces on the surrounding lattice. These forces drive atomic displacements from $\bm{r}_0$ that lower the total energy. The force on atom $i$ is:
\begin{equation}
  \begin{split}
    \mathbf{F}_i(\bm{r}) & = -\nabla_i E(\{\sigma_d = X, \; \sigma_{j \neq d} = S\}, \bm{r})                       \\
    & = \mathbf{F}_{i,\text{solvent}}(\bm{r}) - \nabla_i \Delta E_{d}^{\text{solute}}(\bm{r})
  \end{split}
\end{equation}
where $\mathbf{F}_{i,\text{solvent}}(\bm{r})$ is the force from solvent interactions and $\Delta \mathbf{F}_i^{\text{solute}}(\bm{r}) \equiv -\nabla_i \Delta E_{d}^{\text{solute}}(\bm{r})$ is the perturbative force from the solute, which can be written in the same cluster form as \cref{eq:defect_cluster_exact}:
\begin{equation}
  \Delta \mathbf{F}_i^{\text{solute}}(\bm{r}) =
  -\nabla_i
  \sum_{\substack{C \\ d \in C}}
  \left[
    \mathcal{E}_C^{\text{solute}} - \mathcal{E}_C^{\text{pure}}
  \right].
  \label{eq:perturbative_force_expansion}
\end{equation}
While \cref{eq:perturbative_force_expansion} is exact, it is difficult to represent using descriptors centered solely on site $d$. Modern local descriptor formulations group all clusters up to a given body order into a single site descriptor, so isolating only the clusters that connect $d$ to its neighbors is impractical. We therefore approximate the solute-induced energy $\Delta E_{d}^{\text{solute}}$ using pair interactions between $d$ and its neighbors. Because pair terms are shared between two sites, they couple the solute directly to each neighboring atom. The approximation retains the leading force contributions from changes in the distances between the solute and its neighbors, and avoids the complexity of multi-site descriptors. Taking derivatives with respect to atomic coordinates yields:
\begin{equation}
  \Delta F^{\text{solute}}_{i,\alpha} =
  - \sum_{\nu} P_\nu \,
  \frac{r_{di,\alpha}}{r_{di}}
  \frac{\partial \Phi^{(2)}_{d,\nu}}{\partial r_{di}},
  \label{eq:force_difference_ace}
\end{equation}
where $\Phi^{(2)}_{d,\nu}$ are the pair descriptors centered on site $d$, $r_{di}$ is the distance between site $d$ and atom $i$, $\alpha$ is the Cartesian component, and $P_{\nu}$ is an expansion coefficient giving the contribution of descriptor $\nu$ to the perturbative force.

\subsection{Learning and evaluation workflow}
\label{subsec: workflow}

\begin{figure}
  \centering
  \includegraphics[width=0.49\textwidth]{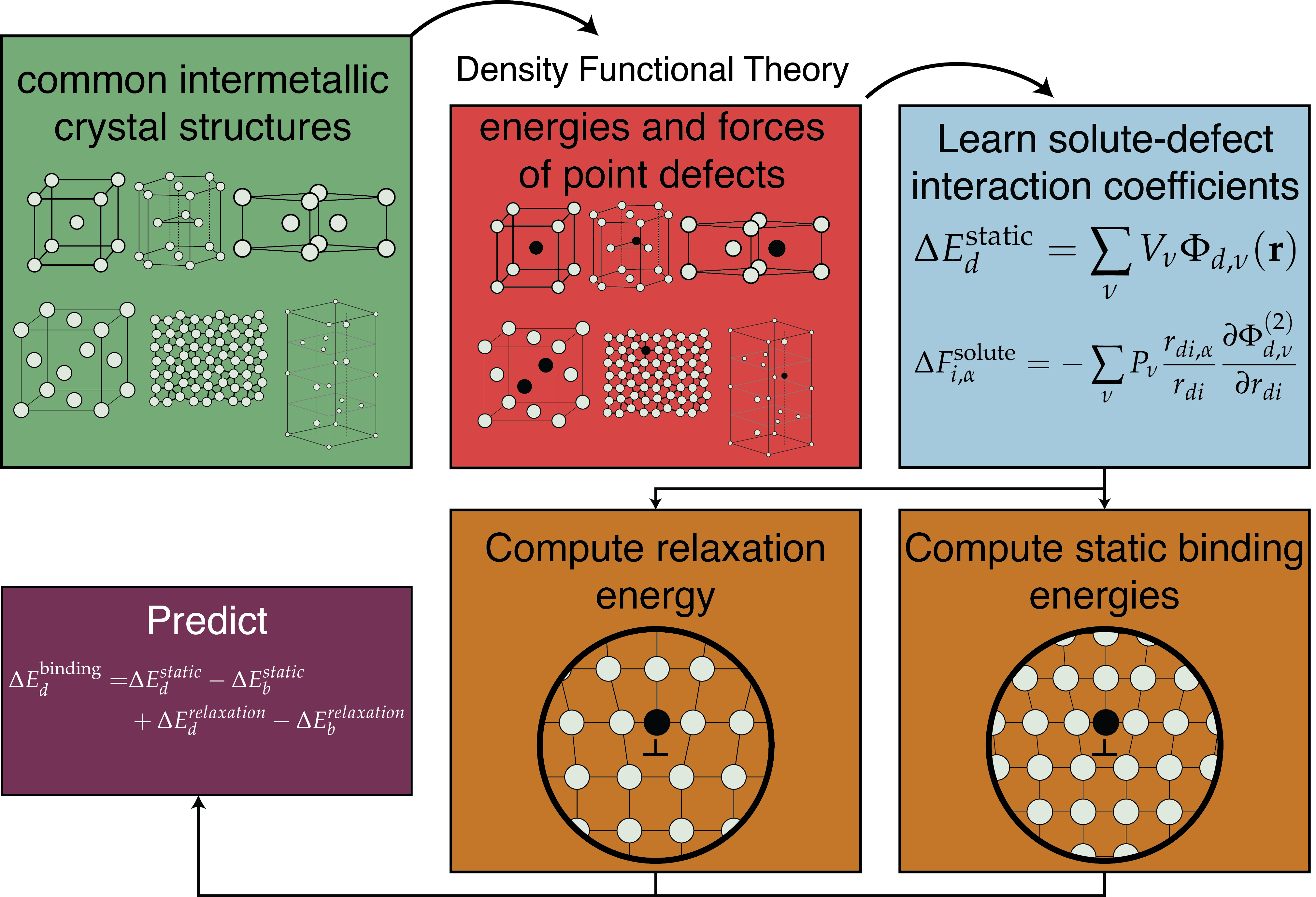}
  \caption{Workflow for learning and predicting solute--defect binding energies. A pool of common intermetallic crystal structures supplies dilute solute substitutions, whose energies and forces are computed with density functional theory. These data are used to fit the expansion coefficients $V_{\nu}$ and $P_{\nu}$ of \cref{eq:defect_local_function,eq:force_difference_ace}. The coefficients are then applied to a large cell containing the defect, here an edge dislocation, to obtain the static and relaxation contributions at the defect and bulk sites. The binding energy is obtained from \cref{eq:solute_defect_binding_energy_with_relaxation_redefined}.}
  \label{fig:mldefect_workflow}
\end{figure}
\Cref{eq:solute_defect_binding_energy_with_relaxation_redefined,eq:defect_local_function,eq:force_difference_ace} together define a framework for predicting solute--defect binding energies without explicit calculations on structures containing the defect. As illustrated in \cref{fig:mldefect_workflow}, the coefficients of the latter two expressions can be fitted to calculations on bulk crystal structures in which a single solvent atom is replaced by a solute. The resulting energy change is described by \cref{eq:defect_local_function}, and the change in forces on neighboring atoms by \cref{eq:force_difference_ace}. Repeating these substitutions across a pool of crystalline phases yields the energy and force differences that train the expansion coefficients $V_{\nu}$ and $P_{\nu}$. Because the expansion coefficients are independent of the local structural environment, they can be applied directly to any atomic configuration, including complex defect environments, without being fitted to those structures.

The accuracy of the trained model depends on whether the pool of structures covers the range of local environments encountered by a solute near a defect. Topologically close-packed intermetallics, such as the Laves and $\sigma$ phases, host local environments that resemble those at grain boundaries~\cite{Liebscher_laves}. Close-packed phases with different stacking sequences, such as FCC, hexagonal close-packed (HCP), and double hexagonal close-packed, capture environments characteristic of dislocation cores~\cite{VAMSI_planar_fault}. Although such structural analogies have been established for specific defect types in specific crystal structures, the broader set of bulk phases needed to cover arbitrary defect environments is not known \textit{a priori}. We therefore adopt a library of all experimentally reported binary intermetallic prototypes as the training pool, so that the training environments span the structural diversity found across metals.

This library, compiled by Kolli \textit{et al.}~\cite{Kolli}, spans several structurally distinct prototypes. Within each prototype, we use crystallographic symmetry to identify the symmetrically distinct sites, each with its own local atomic environment. A representative subset of sites is then selected by farthest-point sampling in descriptor space, using the Mahalanobis distance computed from ACE descriptors~\cite{piersante_prm}. Sampling begins from a seed pool of high-symmetry prototypes, namely HCP, FCC, BCC, the $\omega$ phase, and the C15 Laves phase. The site with the largest Mahalanobis distance to the current pool is then added iteratively until a target number of sites is reached. For each selected site, we compute the energies and forces of a supercell of at least 128 atoms with and without a solute on that site. The differences in energy and in the forces on neighboring atoms provide the training data for the expansion coefficients $V_{\nu}$ and $P_{\nu}$ in \cref{eq:defect_local_function,eq:force_difference_ace}. The number of training sites, the descriptor construction, and the DFT settings are given in \cref{sec:methods}. \Cref{sec:si_training_convergence} discusses the convergence of the models with training-set size.

Once the expansion coefficients are learned, predicting the binding energy for any solute--solvent--defect combination requires no additional first-principles calculations. As illustrated in the final stage of \cref{fig:mldefect_workflow}, a large cell containing the defect of interest is first constructed and relaxed using an interatomic potential for the pure solvent. The learned energy model then gives the static contributions $\Delta E_d^{\textrm{static}}$ and $\Delta E_b^{\textrm{static}}$ from the local descriptors at the defect and bulk sites of this relaxed structure. To determine the relaxation contributions, a single solute atom is placed at the defect or bulk site, and the perturbative forces induced by the substitution are computed from \cref{eq:force_difference_ace} and superimposed on the solvent forces. The structure is then relaxed under these total forces using \texttt{LAMMPS}~\cite{LAMMPS}, and the resulting energy change yields $\Delta E_d^{\textrm{relaxation}}$ and $\Delta E_b^{\textrm{relaxation}}$ for the defect and bulk sites, respectively. The solute--defect binding energy is then obtained from \cref{eq:solute_defect_binding_energy_with_relaxation_redefined}.

\subsection{Benchmarks of the learning formalism in prototypical aluminum alloys}

\begin{figure}[t]

  \centering
  \includegraphics[width=0.49\textwidth]{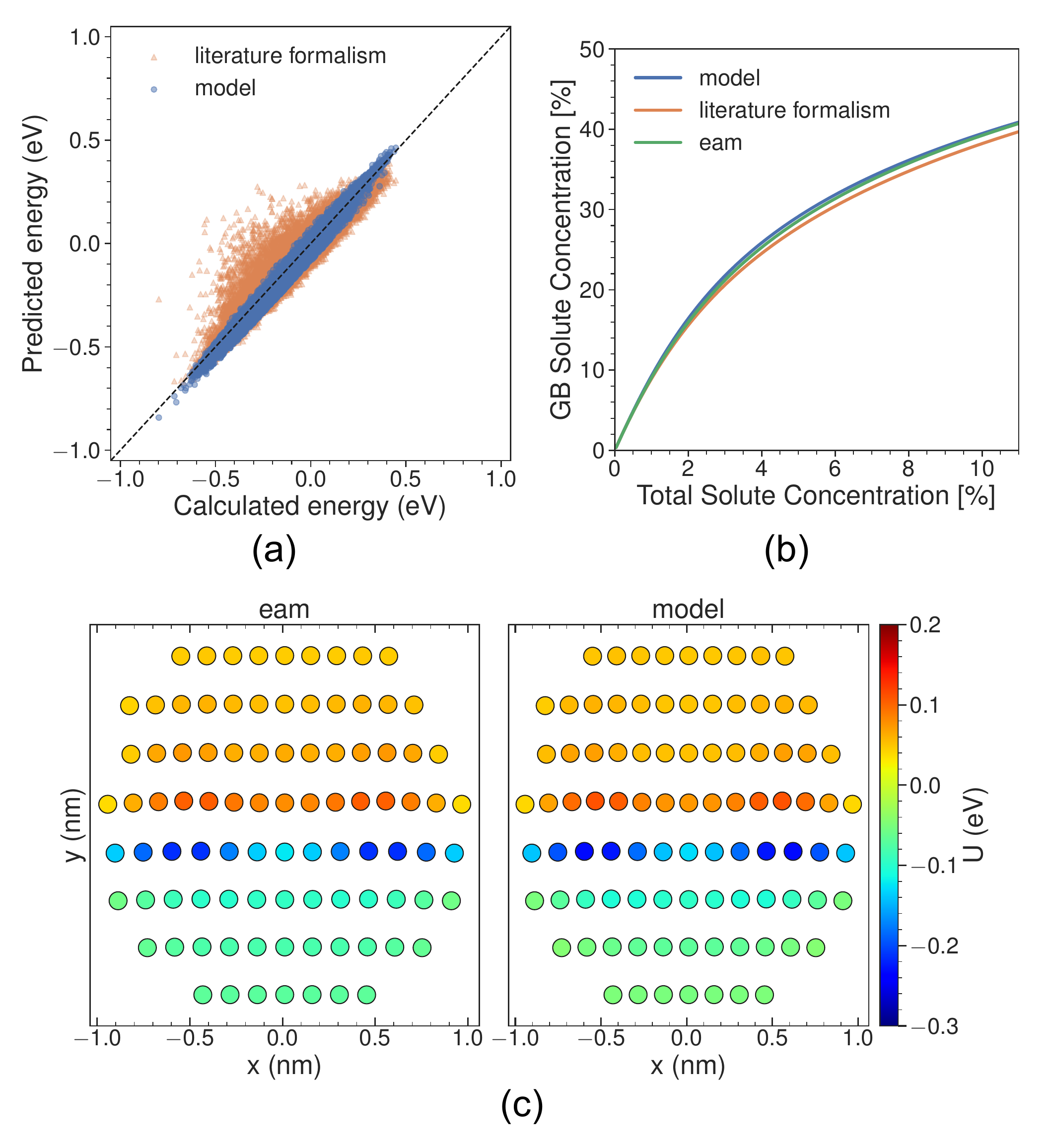}

  \caption{
    Benchmark comparison for Mg in Al using the EAM potential.
    (a) Predicted versus directly calculated grain-boundary site-binding energies for the present model and for a model parameterized following the learning formalism of Wagih \textit{et al.}~\cite{Wagih_Schuh_2020_EAM}.
    (b) Corresponding grain-boundary segregation isotherms from both models, compared with the direct EAM reference for an average grain size of 15\,nm at $T=600$\,K.
    (c) Predicted Mg site-binding energies near edge-dislocation cores, compared with direct calculations using the same potential.
  }

  \label{fig:almg_benchmark}
\end{figure}

We first validate the framework on dilute aluminum alloys, where DFT-based models reproduce the experimentally observed grain-boundary segregation and solid-solution strengthening. Because direct DFT calculations of solute--defect binding energies are computationally demanding, we begin with an embedded-atom method (EAM) potential. The predictions of the framework can then be compared against binding energies computed directly with the same potential. Using the Al--Mg EAM potential~\cite{Al_Mg_eam_pot}, we parameterized the model from 150 static calculations of single solute substitutions across 94 structurally distinct bulk prototypes. The training set contains no defects. \Cref{sec:methods} describes the training procedure. \Cref{fig:almg_benchmark}a compares the predicted binding energies of Mg at random grain-boundary sites against direct EAM calculations. It also shows predictions from a model that we parameterized with the learning formalism of Wagih \textit{et al.}~\cite{Wagih_Schuh_2020_EAM}. That approach learns segregation energies directly from large-scale simulations of grain boundaries using the EAM potential, with descriptors evaluated at the boundary sites of the pure-solvent structure, before any solute-induced relaxation. Although its training data contain no defect environments, our framework reduces the root-mean-square error (RMSE) of the grain-boundary predictions from 48\,meV to 23\,meV. We attribute this improvement to the separation of the binding energy into a static contribution, set by the local environment of the unrelaxed defect site, and a relaxation contribution. The separation retains accuracy when solute-induced displacements substantially alter the local coordination. Both models reproduce the direct EAM segregation isotherms across the solute concentrations considered (\cref{fig:almg_benchmark}b). The present model also reproduces binding energies near the edge dislocation, with site-wise accuracy similar to that at the grain boundaries (\cref{fig:almg_benchmark}c). Sites within the extra half-plane repel Mg, while sites in the tensile region below the slip plane attract Mg, in agreement with the direct EAM calculations.

\begin{figure}[t]
  \centering

  \includegraphics[width=0.49\textwidth]{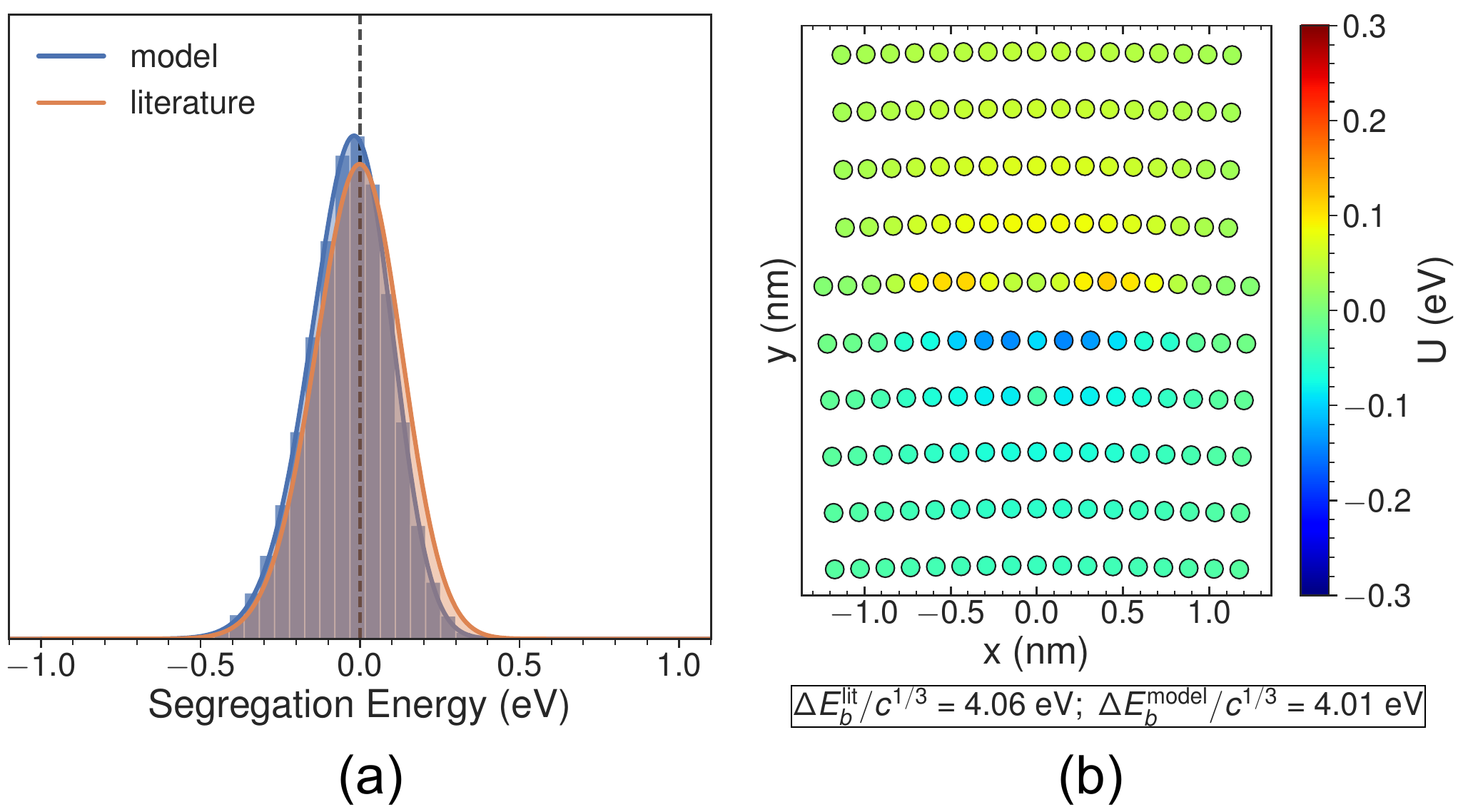}

  \caption{
    DFT benchmark for Mg in Al.
    (a) Comparison of the predicted grain-boundary segregation-energy distribution for random grain boundaries in Al with literature results~\cite{Wagih_Schuh_2022}.
    (b) Predicted Mg site-binding energies near an edge-dislocation core compared with reported DFT calculations~\cite{LEYSON_CURTIN_Al}. The corresponding characteristic strengthening barrier, $\Delta E_b/c^{1/3}$, is 4.01\,eV for the present model, in close agreement with the literature value of 4.06\,eV.
  }

  \label{fig:almg_dft}
\end{figure}

We next parameterized a DFT-based model for Mg in Al from 150 electronic structure calculations. The training RMSEs are 27\,meV on energies and 42\,meV\,\AA$^{-1}$ on forces. The predicted grain-boundary segregation spectrum agrees closely with the QM/MM calculations of Wagih and Schuh~\cite{Wagih_Schuh_2022} (\cref{fig:almg_dft}a). When used as input to a McLean-type segregation isotherm~\cite{mclean1957grain}, the predicted segregation energies reproduce the grain-boundary solute concentrations obtained from the QM/MM data~\cite{Wagih_Schuh_2022} across the full temperature range. The framework also reproduces the DFT binding energies of Mg to an edge dislocation reported by Leyson \textit{et al.}~\cite{LEYSON_CURTIN_Al} (\cref{fig:almg_dft}b). We used these binding energies as input to the edge-dislocation strengthening model of Leyson \textit{et al.}~\cite{LEYSON_CURTIN_Al}, with all other parameters unchanged. The model gives a zero-temperature CRSS of 356\,MPa and an energy barrier for dislocation motion of 4.01\,eV, against 342\,MPa and 4.06\,eV with the reference binding energies. \Cref{sec:si_relax_validation} benchmarks the relaxation contribution directly against DFT at an Al $\Sigma5(0\bar{1}\bar{3})$ grain boundary. The relaxed binding energies predicted from the perturbative forces reproduce the direct DFT values with an RMSE of 93\,meV, which is small relative to the binding energies themselves. For Al--Mg, the framework predicts both solute--defect binding energies and the macroscopic alloy properties derived from them, although it is parameterized entirely on defect-free bulk crystals.

\begin{figure*}[t]
  \centering
  \includegraphics[width=\textwidth]{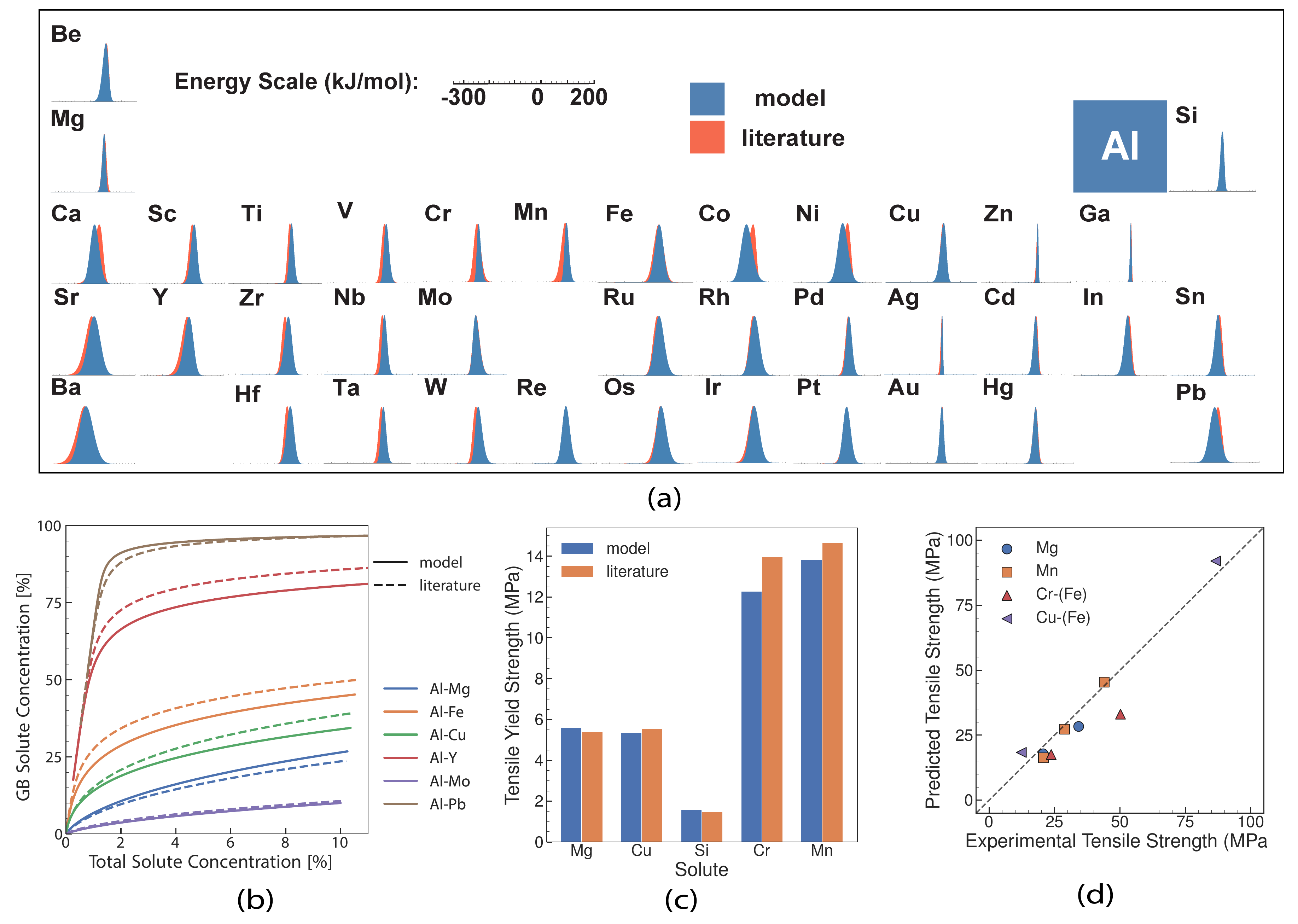}
  \caption{
    Grain-boundary segregation and solid-solution strengthening benchmarks for multiple solutes in Al using DFT data.
    (a) Comparison of predicted grain-boundary segregation-energy distributions across the periodic table with literature reference calculations~\cite{Wagih_Schuh_2022}.
    (b) Corresponding segregation isotherms for selected solutes obtained from the predicted energetics and compared with literature results~\cite{Wagih_Schuh_2022}.
    (c) Predicted tensile yield strengthening for five different solutes at $T=78$\,K and a solute concentration of 1\,at.\%, compared with values obtained from the literature~\cite{LEYSON_CURTIN_Al}.
    (d) Predicted versus experimentally measured tensile yield strengthening at $T=78$\,K for Al--Mg, Al--Mn, Al--Cr, and Al--Cu alloys at the experimentally investigated solute concentrations~\cite{DIAK1998223, DIAK19971019}. For Al--Cr and Al--Cu, the experimentally reported trace Fe concentrations are included, and the Fe strengthening contribution is parameterized from experimental Al--Fe data following Leyson \textit{et al.}~\cite{LEYSON_CURTIN_Al}.
    In (c,d), the calculated shear strengths are converted to tensile yield strengths using a Taylor factor of $M=3$.
  }
  \label{fig:alx_gb}
\end{figure*}

We extend the framework to 38 substitutional solutes in Al, drawn from the main-group and transition metals, excluding radioactive and f-block elements. We trained separate energy and force models for each solute from 150 DFT calculations. The training RMSEs are below 90\,meV on energies and 130\,meV\,\AA$^{-1}$ on forces. The predicted grain-boundary segregation spectra agree with the QM/MM calculations of Wagih and Schuh~\cite{Wagih_Schuh_2022} across the periodic table (\cref{fig:alx_gb}a). The largest discrepancies occur for Co, Ni, Mn, and Cr, which may reflect differences in the treatment of magnetism. We then used the predicted segregation energies as input to a McLean-type isotherm for polycrystalline grain boundaries and compared the resulting isotherms at 700\,K with those of Wagih and Schuh (\cref{fig:alx_gb}b). To match their conditions, we adopted a grain-boundary site fraction of 15\%, corresponding to a grain diameter of 10\,nm and a grain-boundary thickness of 0.5\,nm. The predicted isotherms agree quantitatively for all solutes shown. Deviations appear only once the grain-boundary or bulk solute concentration exceeds 1 to 2\,at.\%.

The defect interaction model also yields binding energies between solutes and edge dislocations in Al. For five solutes at 78\,K and 1\,at.\%, the predicted solid-solution strengthening agrees to within 12\% with the values reported by Leyson \textit{et al.}~\cite{LEYSON_CURTIN_Al} (\cref{fig:alx_gb}c). The corresponding tensile yield strengths, obtained with the same strengthening model, agree quantitatively with measurements at 78\,K over a range of solute concentrations~\cite{DIAK1998223, DIAK19971019} (\cref{fig:alx_gb}d). Together, the results in \cref{fig:alx_gb} show that the framework reproduces both the grain-boundary segregation spectra and the solid-solution strengthening of dilute Al alloys across the periodic table.

\subsection{Learning the defect interaction spectra across the periodic table}
\label{sec:learn-defect-inter}

Having established the accuracy of the framework against direct calculations in aluminum alloys, we apply it to learn solute--defect interactions across the periodic table. We consider a chemical space comprising 16 metallic solvents and 36 solute elements. For comparison with literature data, we evaluated further solutes in four solvents: Be, Si, and Cd in Al and W, He and Bi in W, Si and Ge in Fe, and Ge in V. The resulting dataset comprises 571 solute--solvent combinations. For each combination, electronic structure calculations provide the static energies and forces of 150 dilute solute substitutions across 94 crystalline prototypes. We then parameterize separate energy and force models for each combination, as described in \cref{sec:methods}. Across the full dataset, the mean training RMSE is 46\,meV on energies and 78\,meV\,\AA$^{-1}$ on forces.

\begin{figure}
  \centering
  \begin{subfigure}{0.49\textwidth}
    \centering
    \includegraphics[width=\textwidth]{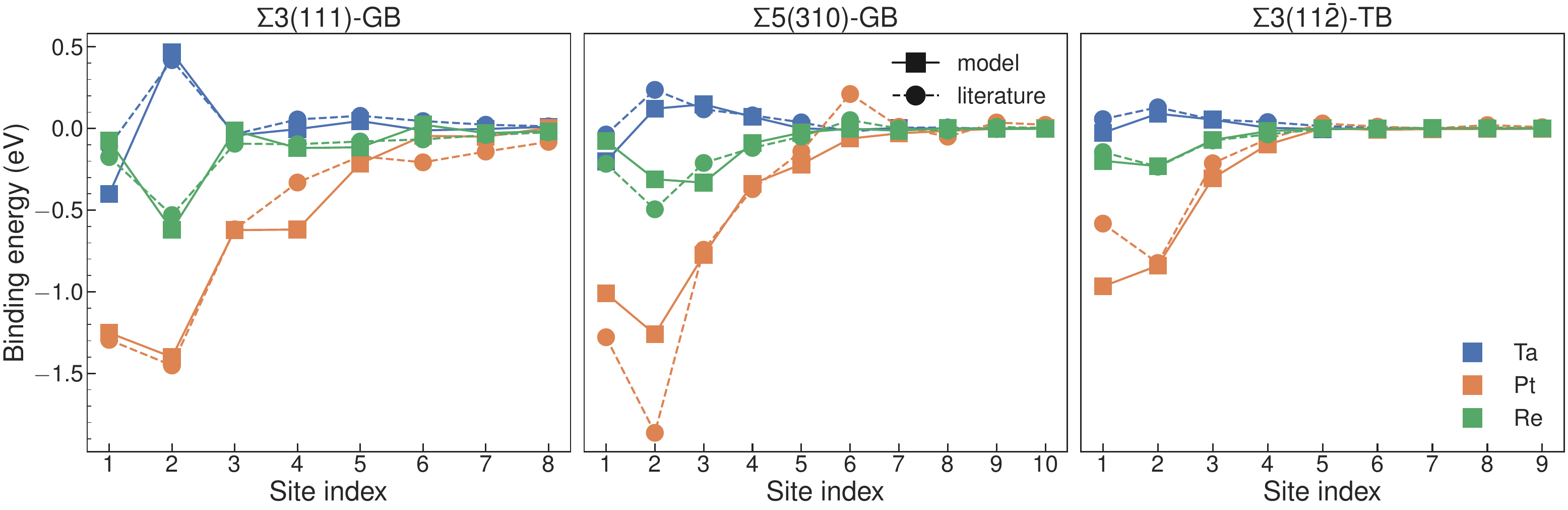}
    \caption{}
    \label{fig:w_x_gb}
  \end{subfigure}
  \hfill
  \begin{subfigure}{0.49\textwidth}
    \centering
    \includegraphics[width=\textwidth]{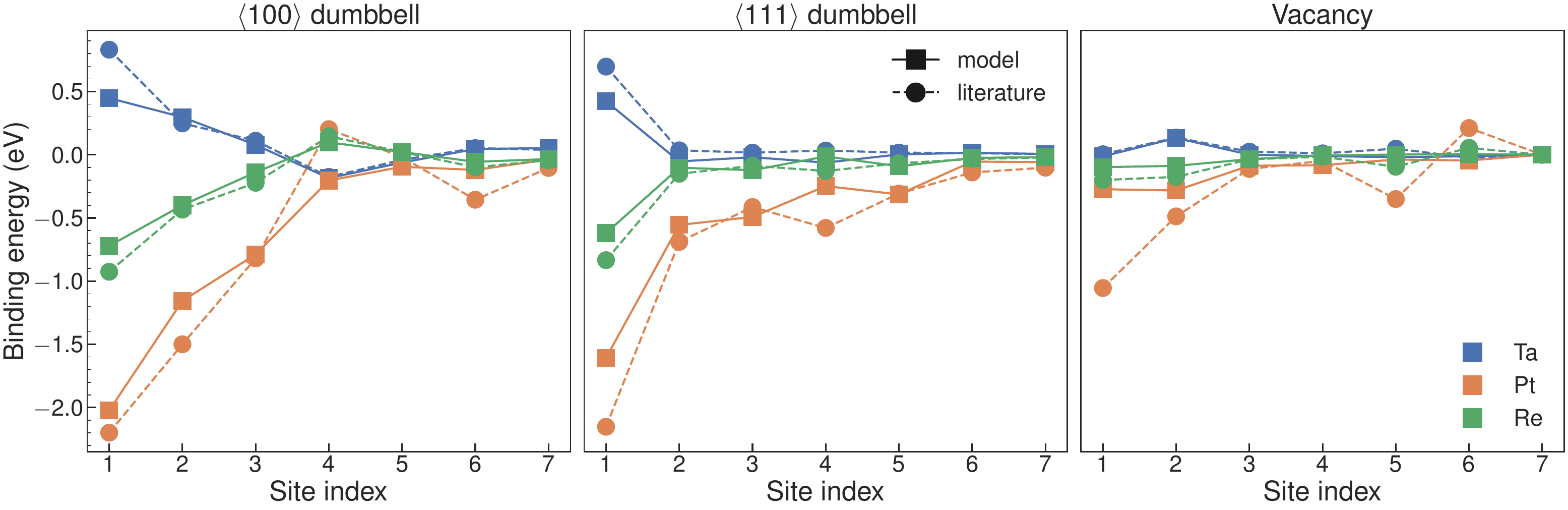}
    \caption{}
    \label{fig:w_x_vac_dumbbell}
  \end{subfigure}
  \caption{Comparison of predicted and reference binding energies~\cite{Liang_Qi_desc} for Pt, Re, and Ta solutes in W at (a) the $\Sigma 3(111)$ and $\Sigma 5(310)$ grain boundaries and the $\Sigma 3(11\bar{2})$ twin boundary, and (b) vacancies and dumbbells.}
  \label{fig:w_x_all}
\end{figure}

To test the transferability of the framework to solvents beyond aluminum, we benchmark a subset of these models against literature DFT calculations of solute--defect binding energies. These span planar, line, and point defects, none of which appear in the training data. \Cref{fig:w_x_gb} compares the predicted segregation energies of Pt, Re, and Ta in W with the DFT calculations of Hu \textit{et al.}~\cite{Liang_Qi_desc} at the $\Sigma 3(111)$ and $\Sigma 5(310)$ grain boundaries and the $\Sigma 3(11\bar{2})$ twin boundary. The model reproduces the sign and the relative magnitude of the binding energies at all three boundaries. Pt binds strongly to the $\Sigma 3(111)$ and $\Sigma 5(310)$ boundaries and less strongly to the $\Sigma 3(11\bar{2})$ twin boundary. Ta binds favorably to some sites of the $\Sigma 3(111)$ boundary and unfavorably to others. The model reproduces this site-to-site variation without any fitting to the defect environment.

Beyond these planar defects, we examine the interaction of the same solutes with point defects in W, namely two self-interstitial dumbbell configurations and a vacancy in \cref{fig:w_x_vac_dumbbell}. The predictions track the reference calculations across the solute set. The largest deviation occurs for Pt at the first-nearest-neighbor site of a vacancy, where the model predicts a binding energy near $-0.3$\,eV against a DFT value of $-1.0$\,eV. The weaker interactions of Re and Ta are reproduced accurately.

\begin{figure}
  \centering

  \begin{subfigure}[t]{0.49\linewidth}
    \centering
    \includegraphics[width=\linewidth]{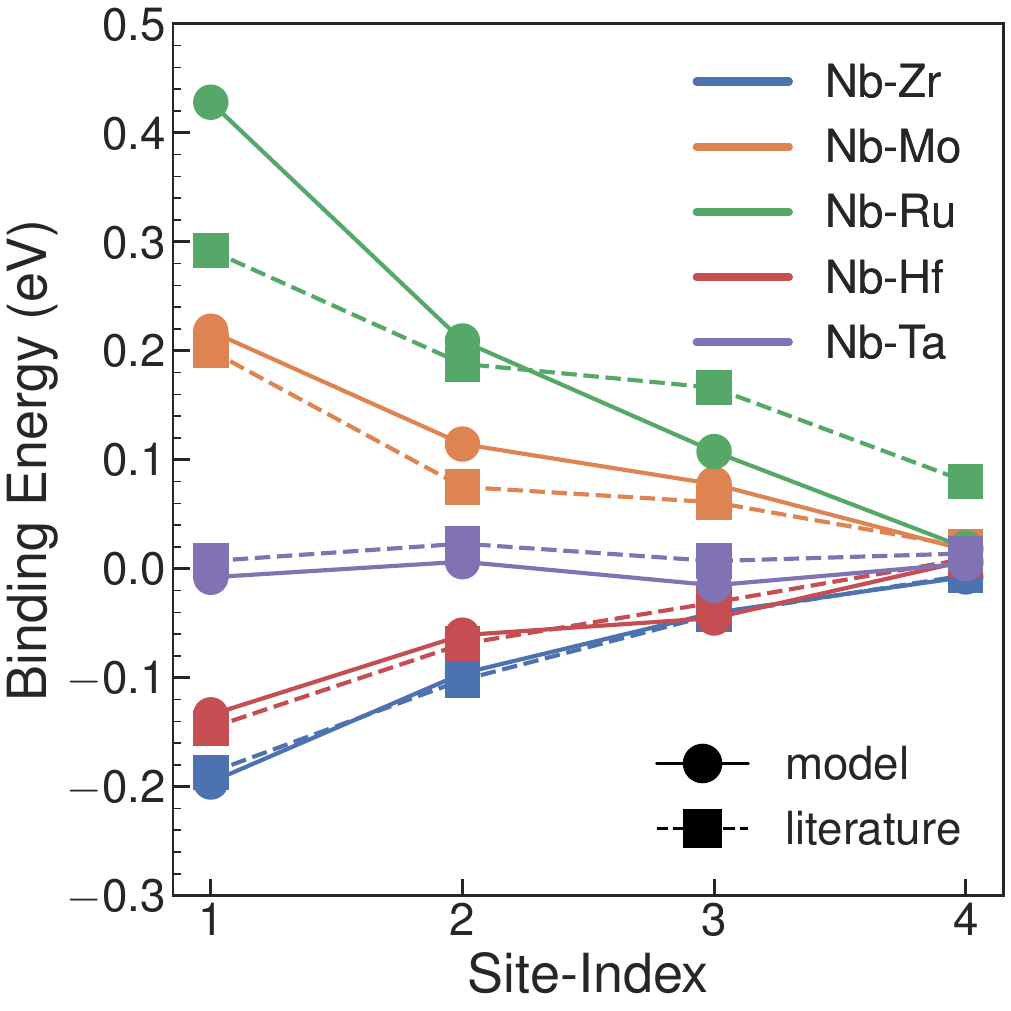}
    \caption{}
    \label{fig:nb_x_screw}
  \end{subfigure}
  \hfill
  \begin{subfigure}[t]{0.49\linewidth}
    \centering
    \includegraphics[width=\linewidth]{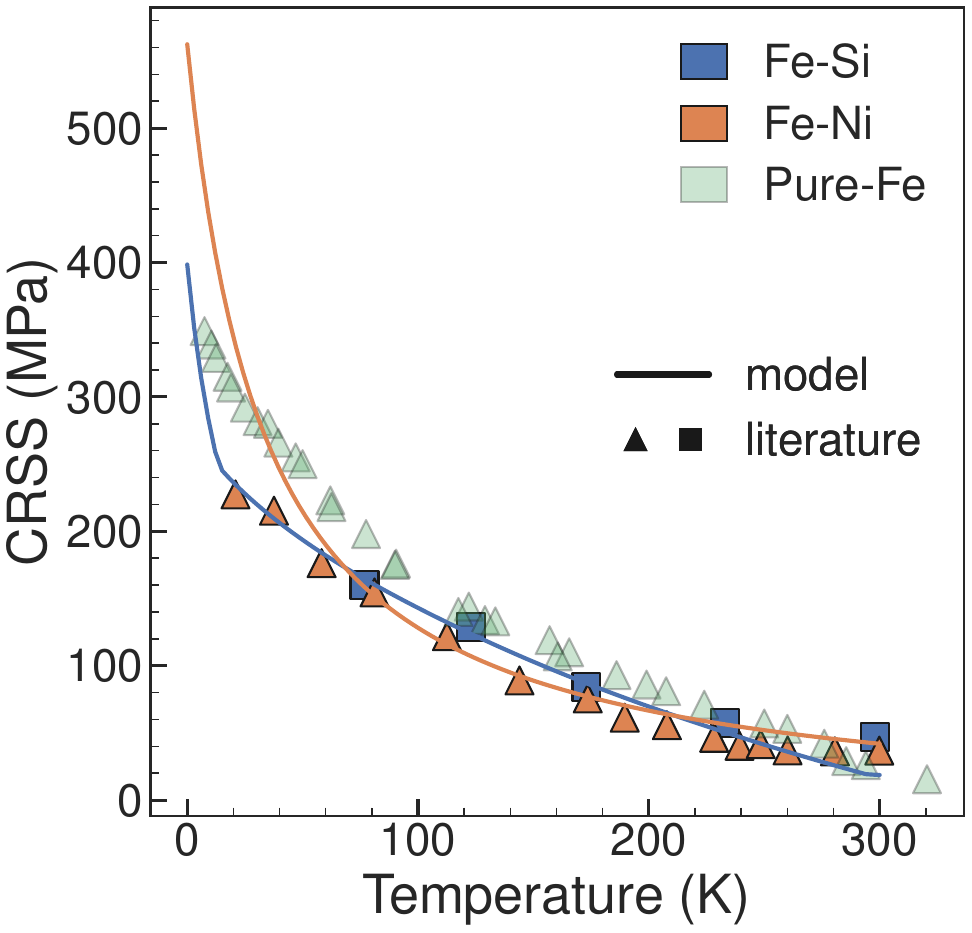}
    \caption{}
    \label{fig:fe_strengthening}
  \end{subfigure}

  \caption{(a) Benchmark of predicted solute--screw-dislocation binding energies for solutes in Nb, compared with DFT reference calculations~\cite{RAO_BCC}, at the corresponding symmetry-inequivalent sites around the $\frac{1}{2}\langle111\rangle$ screw-dislocation core.
  (b) Predicted solid-solution strengthening for Fe--Si and Fe--Ni, obtained by combining the predicted solute--screw-dislocation binding energies with the strengthening model~\cite{GHAFAROLLAHI_Curtin_BCC}, and compared with experimental values~\cite{KITAJIMA1979965, CHEN19811171}.}
  \label{fig:FeNb_benchmarks}
\end{figure}

Having tested a single solvent across several defect types, we now hold the defect type fixed and vary the solute. The predicted solute--screw binding energies in Nb agree with the DFT calculations of Rao \textit{et al.}~\cite{RAO_BCC} with an RMSE of 39\,meV across the solute set (\cref{fig:nb_x_screw}). The Supplementary Information (\Cref{sec:si_screw_validation}) shows similar agreement for additional solutes in Nb and for screw dislocations in W, Ta, Fe, and Mo.

These solute--screw binding energies are the direct input to theories of strengthening in BCC alloys. We combine those predicted for Fe--Si and Fe--Ni with the double-kink nucleation and kink-migration strengthening model~\cite{GHAFAROLLAHI_CURTIN_double_kink,GHAFAROLLAHI_CURTIN_kink_mig}. The predicted binding energies in Fe agree closely with the independent DFT calculations of Wakeda \textit{et al.}~\cite{WAKEDA_screw_Fe} (\Cref{fig:si_fe_screw_validation}). For both alloys, the predicted strengthening from 0 to 300\,K at a solute concentration of 1\,at.\% agrees quantitatively with experimental measurements~\cite{KITAJIMA1979965,CHEN19811171} (\cref{fig:fe_strengthening}). The validation of strengthening predictions extends from edge dislocations in Al to screw dislocations in Fe alloys.

\section{Discussion}
\label{sec:discussion}

The framework developed in this study parameterizes the static and relaxation contributions to the solute--defect binding energy from the energies and forces of a small pool of periodic crystal structures. These structures are drawn from the library of experimentally reported binary intermetallic prototypes compiled by Kolli \textit{et al.}~\cite{Kolli}, chosen to span a wide range of local coordination environments. Parameterizing and applying the model requires DFT calculations on these bulk structures and an interatomic potential for the pure solvent. Suitable potentials are available for most technologically relevant metals, so the framework requires no new potential fitting. Although the training set contains no defect structures, the resulting models reproduce solute--defect binding energies across the solvents and defect types examined here, in Al (\cref{fig:almg_dft,fig:alx_gb}), W (\cref{fig:w_x_all}), and Nb and Fe (\cref{fig:FeNb_benchmarks}). They also reproduce the macroscopic properties derived from those energies, including finite-temperature segregation isotherms and the CRSS.

Across the benchmarks, the RMSE relative to the reference DFT calculations ranges from 39\,meV to 180\,meV, depending on the solvent and the defect. These errors are small relative to the binding energies themselves. At each defect examined, the model separates the solutes that bind from those that are repelled and reproduces the relative strength of binding among them, even where individual magnitudes deviate. Individual sites, however, are predicted poorly in some cases, such as the binding of Pt to a vacancy in W (\cref{fig:w_x_vac_dumbbell}). Site-level predictions are therefore not a quantitative substitute for a direct calculation. They remain useful for design, where the relevant question is which solutes bind and how strongly they bind relative to one another. The properties derived from these energies average over many sites and are insensitive to deviations of this size, as shown by the segregation isotherms in \cref{fig:alx_gb}b, the strengthening predictions in \cref{fig:alx_gb}d, and the CRSS in \cref{fig:fe_strengthening}.

Some of the differences between our predictions and previous calculations arise from the treatment of magnetism, which some reference studies neglect. \Cref{fig:si_w_screw_validation} illustrates this for screw dislocations in W, where solutes with appreciable magnetic moments deviate most from calculations performed without spin polarization. Because the training set requires only small bulk supercells rather than large defect cells, we include spin polarization in the training calculations for all magnetic solvents and solutes. Magnetism may also explain the discrepancies for Co, Ni, Mn, and Cr in Al (\cref{fig:alx_gb}a).

The framework differs from existing methods for predicting solute--defect interactions in the training data it requires. The method of Wagih \textit{et al.}~\cite{Wagih_Schuh_2020_EAM} learns segregation energies directly from grain-boundary environments and is confined to that defect type, so every other defect requires a separate model. Here, a single model covers grain boundaries, dislocations, vacancies, and self-interstitials, because its expansion coefficients are learned from bulk local environments rather than from any particular defect. Treating relaxation explicitly, rather than absorbing it into descriptors of the solute-free defect structure, halves the grain-boundary prediction error in Al--Mg, from 48\,meV to 23\,meV (\cref{fig:almg_benchmark}a).

Interatomic potentials can also reproduce defect energetics without defect structures in their training data, provided the training set is built with care. Poul \textit{et al.}~\cite{Poul2025} generate such sets with ASSYST, a targeted search over space groups, and obtain accurate defect energies from the resulting potentials. Our approach, in contrast, requires an interatomic potential only for the pure solvent, not for the alloy. It also replaces a training set tuned to sample many space groups with a fixed, data-mined library that represents the coordination environments of experimentally reported binary intermetallics. The same library transfers directly across solvents, and its small size makes it practical to parameterize models for every solvent considered here, as reported in the Supplementary Information and the accompanying dataset.

\subsection{Trends in solute--defect interactions across the periodic table}
\label{sec:chem-trends-solute}

\begin{figure}
  \centering

  \begin{subfigure}{0.49\linewidth}
    \centering
    \includegraphics[width=\linewidth]{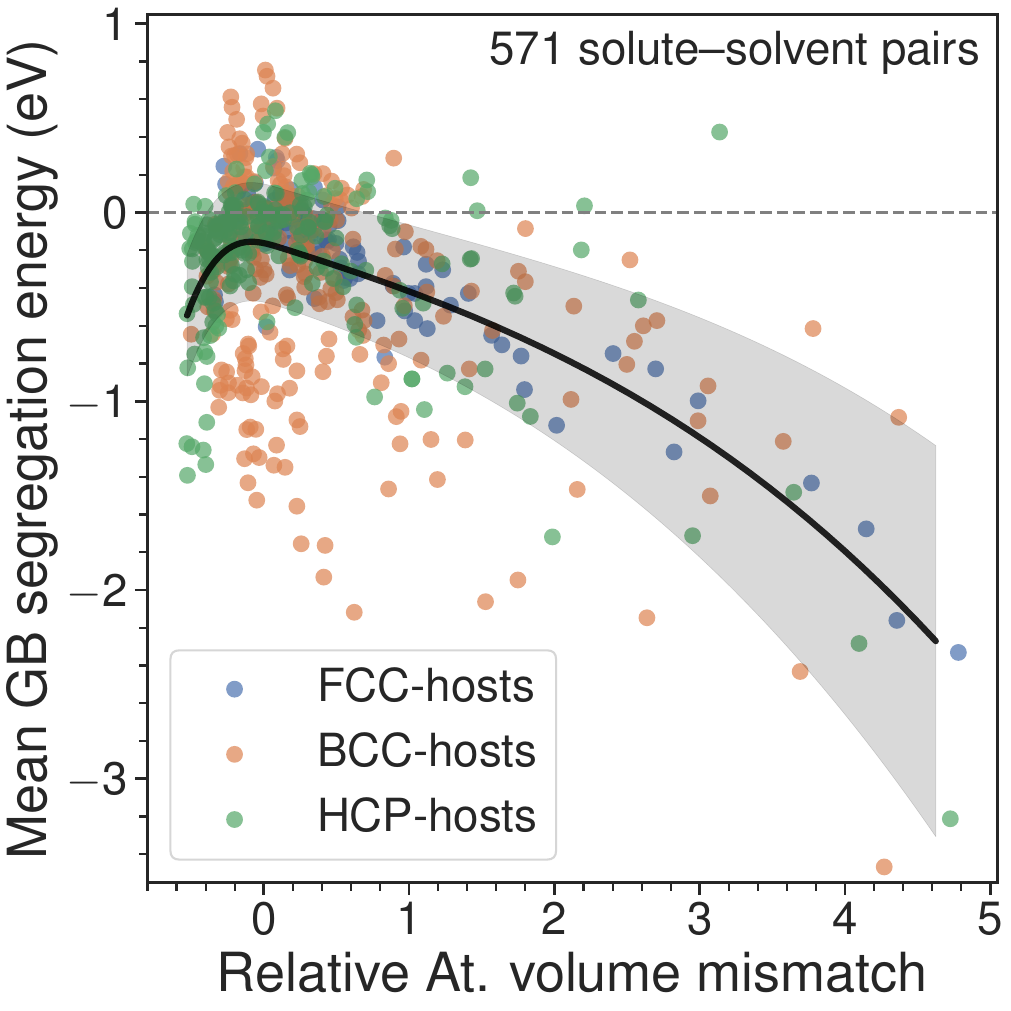}
    \caption{}
    \label{fig:gb_volume_misfit}
  \end{subfigure}
  \hfill
  \begin{subfigure}{0.49\linewidth}
    \centering
    \includegraphics[width=\linewidth]{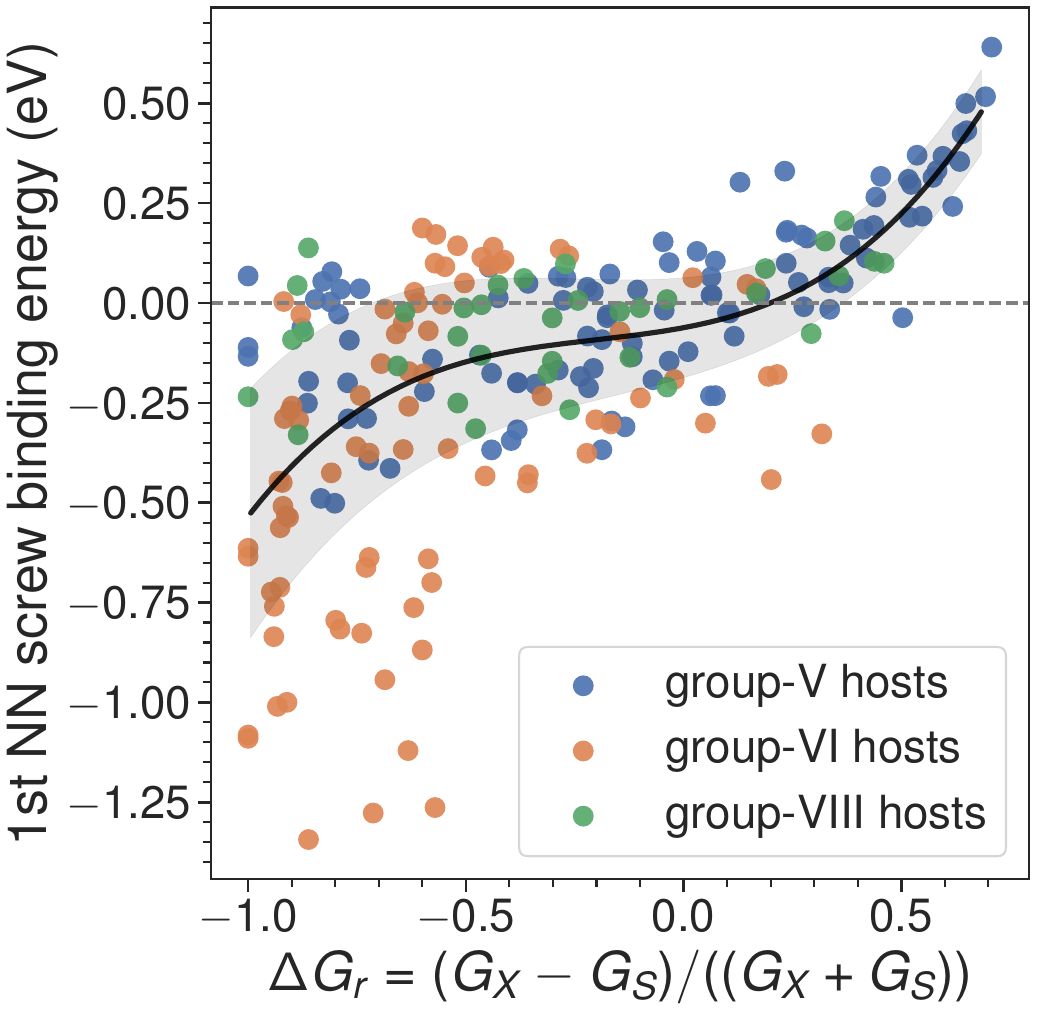}
    \caption{}
    \label{fig:screw_shear}
  \end{subfigure}

  \caption{Physical descriptors governing solute--defect interactions. (a) Mean grain-boundary segregation energy as a function of relative atomic volume mismatch. Over-sized solutes show an increasing preference for grain-boundary sites. (b) First-nearest-neighbor screw-dislocation binding energy as a function of relative shear modulus mismatch. Softer solutes tend to bind more strongly to screw dislocations.}
  \label{fig:descriptor_trends}
\end{figure}

The dataset covers metals from across the periodic table, so it can be used to examine the general trends that govern solute--defect interactions rather than the behavior of individual systems. Those trends can then be connected to established continuum descriptions. We analyzed the dependence of the calculated binding energies on simple continuum-inspired descriptors, treating solute interactions with grain boundaries and with screw dislocations in BCC metals separately. \Cref{fig:descriptor_trends} summarizes the two correlations that emerge from this analysis.

For grain boundaries, we use the mean segregation energy over all boundary sites as a proxy for the strength of the interaction. Strongly negative values identify solutes that segregate to the boundary, while positive values identify solutes that remain in the bulk. \Cref{fig:gb_volume_misfit} plots this quantity against the relative atomic volume mismatch, $\Delta V_r = (V_{\mathrm{solute}} - V_{\mathrm{solvent}})/V_{\mathrm{solvent}}$, for solvents with FCC, BCC, and HCP structures. The atomic volume is approximated from the metallic radius. Among oversized solutes, the mean segregation energy becomes progressively more negative as the solute volume increases relative to that of the solvent. Solutes larger than the solvent therefore prefer grain boundaries, where sites with excess free volume are available, consistent with the accepted picture that size mismatch drives segregation. Undersized solutes also show negative mean segregation energies, although smaller in magnitude than those of oversized solutes. The tendency to segregate is thus smallest for solutes closely matched in size to the solvent.

Solute interactions with screw dislocations depend on a different descriptor. We take the binding energy at the site nearest the dislocation line as a proxy for the strength of the interaction. It correlates with the relative shear modulus mismatch, $\Delta G_r = (G_{\mathrm{solute}}-G_{\mathrm{solvent}})/(G_{\mathrm{solute}}+G_{\mathrm{solvent}})$, rather than with atomic size. The absence of a size correlation is expected, since in isotropic elasticity a screw dislocation produces no hydrostatic stress field and does not couple to the volume misfit of a solute. \Cref{fig:screw_shear} shows that the first-nearest-neighbor site becomes increasingly attractive as the solute shear modulus falls below that of the solvent, while stiffer solutes bind weakly or are repelled. This trend is qualitatively consistent with classical modulus-misfit descriptions of solute--dislocation interactions~\cite{FLEISGHER1961996,ROY2021110877}. In those descriptions, elastically softer solutes lower the dislocation energy and are attracted to the core, whereas stiffer solutes produce a less favorable interaction. The group-VI solvents Cr, Mo, and W depart from this trend. In these solvents, many solutes bind considerably more strongly than their shear modulus mismatch suggests, and the binding energies scatter widely at a given $\Delta G_r$. Factors beyond elastic modulus mismatch therefore contribute to the binding energy in these stiff refractory solvents, and quantitative models of the kind developed here are needed to capture them.

\subsection{Importance of atomic relaxation in solute--defect binding energies}

\begin{figure}
  \centering
  \includegraphics[width=\linewidth]{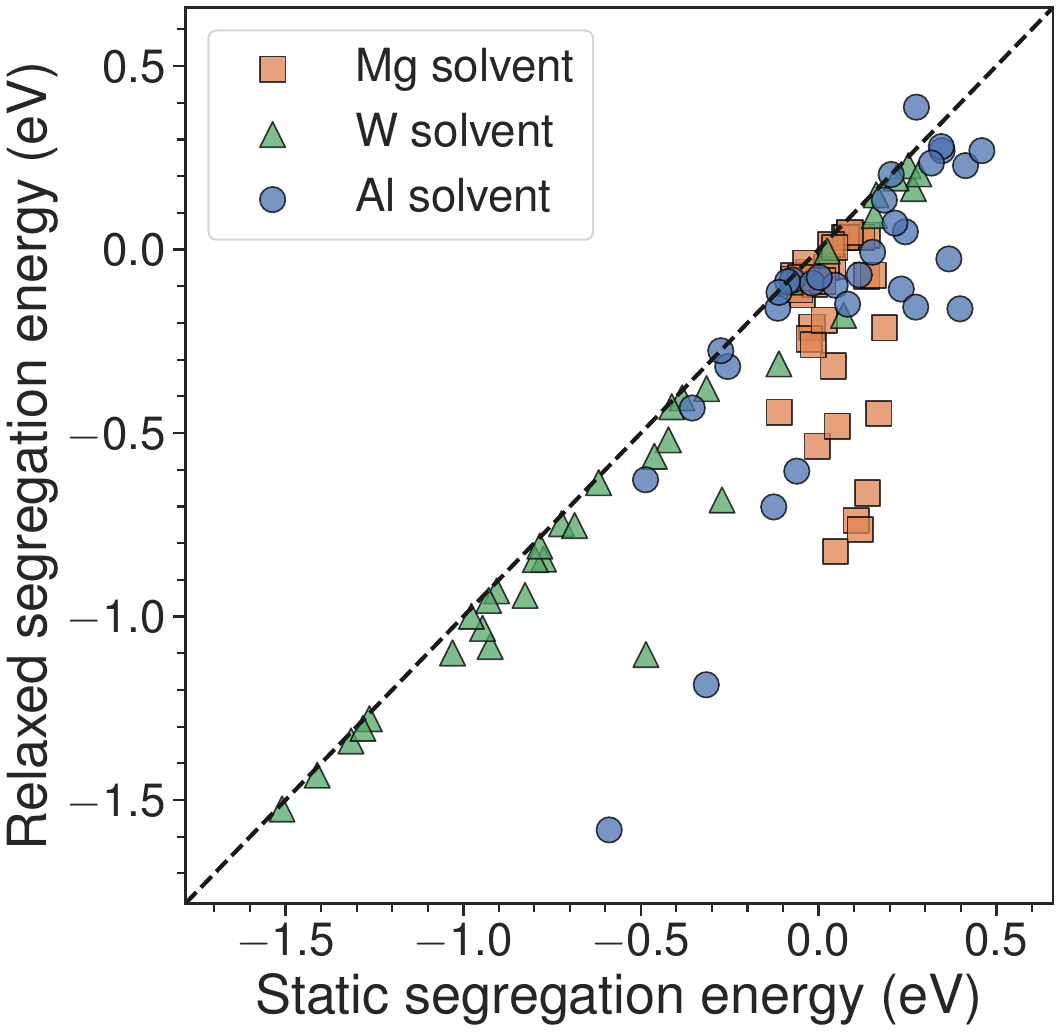}
  \caption{Static versus fully relaxed mean segregation energies at random grain boundaries in W, Al, and Mg polycrystals. Each point is one solute, averaged over all boundary sites. The dashed line marks equality between the two, and points below it are segregation energies lowered by atomic relaxation.}
  \label{fig:relaxation_importance}
\end{figure}

The decomposition of the solute--defect binding energy into static and relaxation contributions in \cref{eq:solute_defect_binding_energy_with_relaxation_redefined} allows the two to be assessed separately. The static term measures the chemical interaction between the solute and the local environment of the defect site before any atomic displacement. The relaxation term measures the energy recovered as the surrounding solvent atoms accommodate the solute. \Cref{fig:relaxation_importance} compares static and fully relaxed grain-boundary segregation energies for three solvents spanning a wide range of elastic stiffness.

The relative size of the two contributions depends on the stiffness of the solvent surrounding the defect. W, among the stiffest elemental metals, shows an almost one-to-one correspondence between static and relaxed segregation energies, even for solutes with large atomic size mismatch. In W, the interaction is set largely by the local chemical environment before relaxation. Al and Mg are far more compliant, and relaxation lowers the segregation energy of many solutes in both, in some cases by more than 0.5\,eV. We observe the same behavior across the full set of 16 solvents. Stiffer solvents show smaller relaxation effects, while more compliant solvents accommodate larger relaxations.

In stiff solvents, the static interaction between the solute and the local environment of the defect therefore sets the binding energy. In compliant solvents, the accommodation of the size misfit between solute and solvent adds a relaxation contribution comparable in magnitude to the static term. Full structural relaxation is necessary for mechanically soft solvents, and whenever accurate binding energies at individual sites are required. Al is one such compliant solvent, which is why treating relaxation explicitly, rather than through descriptors of the solute-free defect structure, improves the Al--Mg grain-boundary predictions reported above (\cref{fig:almg_benchmark}a). For stiffer solvents, static calculations alone provide a reliable description of segregation trends.

\subsection{Designing strong and stable nanocrystalline tungsten alloys}

The ability to predict solute--defect energetics across multiple defect types enables the design of alloys against several properties at once. In a polycrystal, solute atoms are not exposed to a single defect type but partition among grain boundaries, dislocations, vacancies, and other crystalline defects according to their respective binding energies. Designing against one defect in isolation can therefore be misleading. As an example, we consider random grain boundaries and screw dislocations. Property models are well established for both, and the two compete for the same solute atoms. Solutes that segregate to grain boundaries restrict boundary mobility and resist grain growth at elevated temperature, but are no longer available in the grain interior to impede dislocation motion. Solutes that remain in solution strengthen the grains, but leave the boundaries free to migrate.

\begin{figure*}[t]
  \centering
  \begin{subfigure}[b]{0.55\textwidth}
    \centering
    \includegraphics[width=\textwidth]{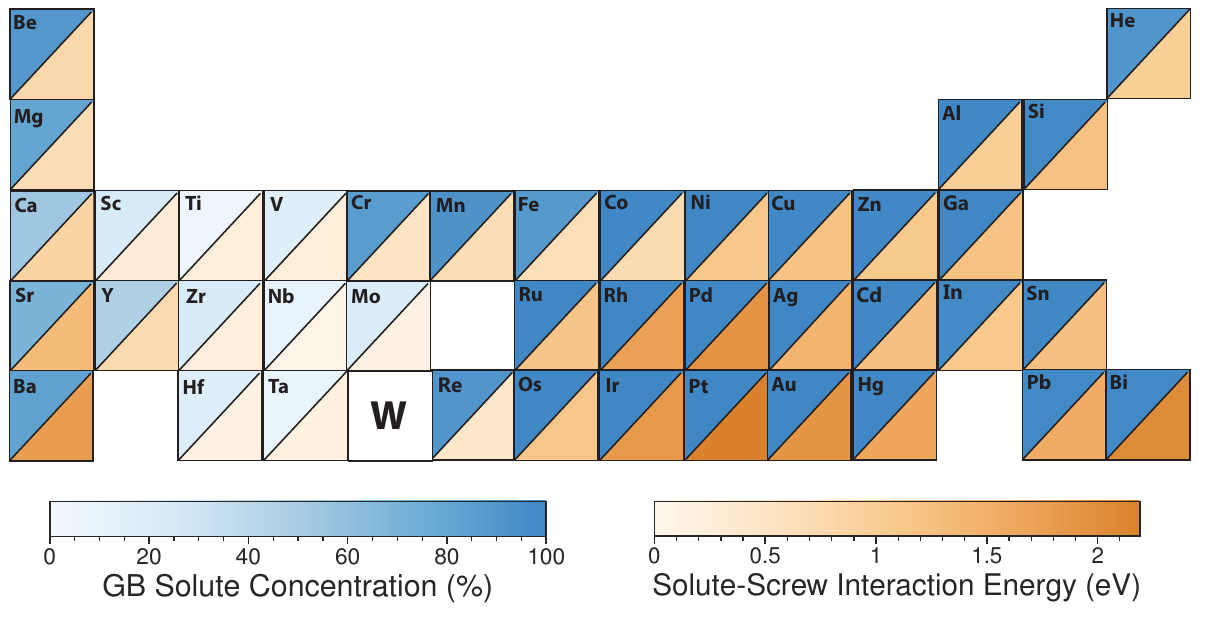}
    \caption{}
  \end{subfigure}
  \hfill
  \begin{subfigure}[b]{0.42\textwidth}
    \centering
    \includegraphics[width=\textwidth]{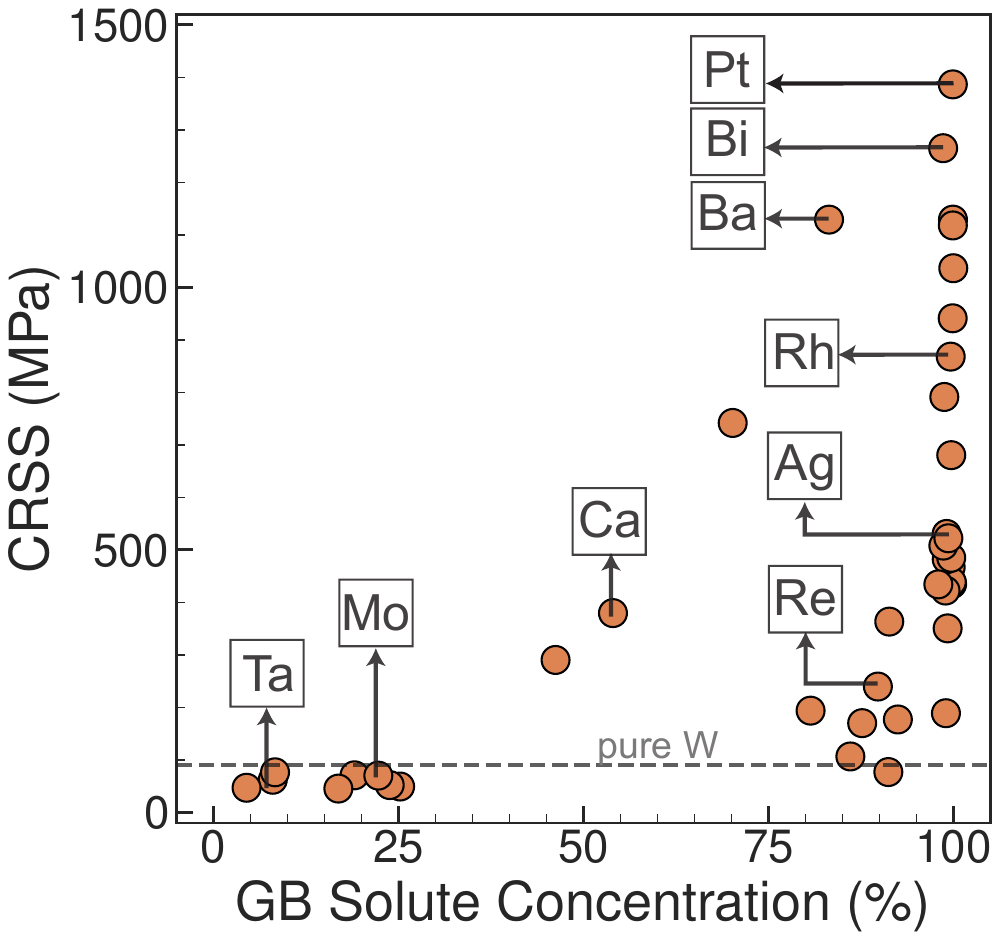}
    \caption{}
  \end{subfigure}

  \caption{
    Multi-defect screening of dilute solutes in W for simultaneous grain-boundary stabilization and solid-solution strengthening. (a) Periodic-table representation of the predicted equilibrium grain-boundary solute concentration and solute--screw-dislocation binding energy for W--X alloys. The upper-left and lower-right halves of each element cell indicate the grain-boundary solute concentration and solute--screw binding energy, respectively. The grain-boundary concentrations are evaluated at $T=500$\,K for an average grain diameter of 100\,nm and a total solute concentration of 3\,at.\%. (b) Combined alloy-design map of the predicted CRSS as a function of the equilibrium grain-boundary solute concentration. Grain-boundary segregation determines the residual solute concentration in the bulk, which is subsequently used in the screw-dislocation strengthening model to evaluate the CRSS at $T=500$\,K.
  }
  \label{fig:w_x_alloy_design}
\end{figure*}

Nanocrystalline tungsten is an attractive candidate material for future fusion reactors. Its thermal stability can be improved by grain-boundary segregation~\cite{Donaldson2018}, while solid-solution strengthening within the grains is controlled by the interaction of solutes with screw dislocations~\cite{Groger2008}. \Cref{fig:w_x_alloy_design}a summarizes these two defect interactions across the solute space. For each W--X system, it shows the equilibrium grain-boundary solute concentration together with the corresponding solute--screw binding energy. The grain-boundary concentrations are obtained from the predicted segregation-energy spectra using the spectral extension of the McLean isotherm~\cite{mclean1957grain}. We assume a representative microstructure with a grain diameter of 100\,nm, an effective grain-boundary thickness of 0.5\,nm, an overall solute concentration of 3\,at.\%, and a temperature of 500\,K. The residual solute concentration in the grain interior is then combined with the predicted solute--screw binding energies to calculate the CRSS using the screw-dislocation strengthening model~\cite{GHAFAROLLAHI_Curtin_BCC}.

\Cref{fig:w_x_alloy_design}b shows the resulting candidates. Pt, Bi, Rh, Ag, and Re combine strong grain-boundary segregation with a large increase in CRSS. Mo, Nb, Ta, and Ti provide little strengthening despite remaining predominantly in solution. The present framework does not include solute--solute interactions. These may affect the segregation behavior of elements that segregate strongly, because their concentration at the grain boundaries becomes high. The screen remains useful for identifying candidate solutes for further study.

Combining the energetics of several defect types within physically based models of segregation and strengthening therefore provides a practical route to the computational design of nanocrystalline alloys that are simultaneously stable and strong.

\section{Methods}
\label{sec:methods}

\subsection{Electronic structure calculations and model training}

\subsubsection{Electronic structure calculations}

All electronic structure calculations were performed with density functional theory as implemented in VASP 6.3.0~\cite{kresse1996efficient,kresse1996efficiency}, using the projector augmented-wave method~\cite{blochl1994projector,kresse1999ultrasoft} with the PBE exchange-correlation functional~\cite{perdew1996generalized} and the PBE 54 PAW datasets. A plane-wave cutoff of 550\,eV was used throughout, together with fully automatic $\Gamma$-centered $k$-point meshes generated from a length parameter of 55\,\AA\ and first-order Methfessel--Paxton smearing with a width of 0.2\,eV. Calculations were non-spin-polarized except for systems containing magnetic solvents or solutes, for which spin polarization was enabled with appropriate initial magnetic moments.

For each solvent, the equilibrium volume of each prototype was first obtained by relaxing the cell volume at fixed ionic positions. A supercell containing at least 128 atoms was then constructed at this volume, and the symmetrically distinct substitutional sites within each of the 94 crystalline prototypes were identified. For each solute--solvent combination, static single-point calculations were performed at 150 sites across these prototypes, selected as described in \cref{subsec: workflow}, with no further structural relaxation. These calculations provide the total energies and atomic forces used to parameterize the expansion coefficients. \Cref{sec:si_training_convergence} reports the convergence of the models with respect to the number of training sites.

\subsubsection{Model training}

The energy model was parameterized using ACE descriptors computed with \texttt{pacemaker}~\cite{pacemaker}, with a cutoff radius of 8.0\,\AA, a radial basis of $n_{\mathrm{radmax}} = 15, 8, 4$, and an angular basis of $l_{\mathrm{max}} = 0, 8, 4$ for correlation orders 1, 2, and 3, respectively. The force model was parameterized using only pair descriptors, with $n_{\mathrm{radmax}} = 6$ and a cutoff radius of 6.0\,\AA. The energy model was fit using LassoCV from scikit-learn~\cite{scikit-learn} with five-fold cross-validation. Because the force training set is much larger, the force model was fit by ordinary linear least squares without regularization.

\subsection{Grain-boundary segregation}

The grain-boundary binding energies were evaluated in $20\times20\times20$\,nm$^{3}$ polycrystals containing 16 randomly oriented grains, prepared following the procedure of Wagih and Schuh~\cite{Wagih_Schuh_2022}. The pure-solvent structures were annealed and relaxed using published classical interatomic potentials for Al and Mg~\cite{Al_Mg_eam_pot}, Cu~\cite{Cai_Ye_AlCu_1996}, Mo, Cr, Ta, and Fe~\cite{Lee_Baskes_BCC_2001}, Nb~\cite{Fellinger_Nb_2010}, V~\cite{Olsson_V_2009}, W~\cite{Ackland_Thetford_W_1987}, Ti and Zr~\cite{Kim_TiZr_2006}, Hf~\cite{Daw_HfB_2011}, Zn~\cite{Jang_Zn_2018}, Ni~\cite{Lee_Ni_2003}, and Co~\cite{Dong_Co_2012}.

Grain-boundary segregation was computed with the spectral extension of the McLean isotherm~\cite{mclean1957grain}, following the procedure described in Refs.~\cite{MATSON_SCHUH_GB,Wagih_Schuh_2022}. For each solute--solvent combination, the predicted spectrum of grain-boundary binding energies, written here as $\Delta E \equiv \Delta E_{d}^{\textrm{binding}}$, was fitted to a skew-normal distribution,
\begin{equation}
  \label{eq:skew_normal_gb}
  \begin{split}
    F(\Delta E) & = \frac{1}{\sqrt{2 \pi}\sigma}\exp\left(-\frac{(\Delta E-\mu)^{2}}{2\sigma^{2}}\right) \\
    & \times \mathrm{erfc}\left(-\frac{\alpha (\Delta E-\mu)}{\sqrt{2} \sigma}\right)
  \end{split}
\end{equation}
where $\mu$, $\sigma$, and $\alpha$ are the location, scale, and shape parameters of the distribution. The fitted spectrum was then inserted into the continuous form of the spectral segregation isotherm,
\begin{equation}
  \label{eq:continuous_spectral_concentration}
  \begin{split}
    X_{\mathrm{tot}} = {} & (1-f^{\mathrm{gb}})X_{\mathrm{b}} + f^{\mathrm{gb}}\int_{-\infty}^{\infty} F(\Delta E) \\
    & \times \left[1 + \frac{1-X_{\mathrm{b}}}{X_{\mathrm{b}}}\exp\left(\frac{\Delta E}{k_{\mathrm{B}}T}\right)\right]^{-1} \mathrm{d}\Delta E
  \end{split}
\end{equation}
where the first term accounts for the solute retained in the grain interiors at concentration $X_{\mathrm{b}}$ and the second for the solute held within the grain-boundary volume fraction $f^{\mathrm{gb}}$. The volume fraction is set by the grain size $D$ and the grain-boundary thickness $t$ through $f^{\mathrm{gb}} = 1 - \left[(D-t)/D\right]^{3}$. The isotherm enforces mass conservation, so that solute accumulating at the boundaries is depleted from the grain interiors. \Cref{eq:continuous_spectral_concentration} was solved for $X_{\mathrm{b}}$ at a fixed total concentration $X_{\mathrm{tot}}$. The integral in the second term then gives the average grain-boundary concentration $\overline{X}_{\mathrm{gb}}$.

\subsection{Solid-solution strengthening}

Solid-solution strengthening was computed using two established theories, each applied in the dilute limit to the solvent class for which it was developed. Strengthening in Al was obtained using the edge-dislocation solute-strengthening model of Leyson \textit{et al.}~\cite{LEYSON_CURTIN_Al}. Strengthening in BCC solvents was obtained using the screw-dislocation model of Ghafarollahi and Curtin, which treats double-kink nucleation and kink migration~\cite{GHAFAROLLAHI_CURTIN_double_kink,GHAFAROLLAHI_CURTIN_kink_mig,GHAFAROLLAHI_Curtin_BCC}. The principal atomistic input to both models is the set of solute--dislocation binding energies at sites surrounding the dislocation core. Here, these energies were predicted by the framework rather than computed directly. The dislocation line tension and the solute misfit volumes required by the edge-dislocation model were taken from Leyson \textit{et al.}~\cite{LEYSON_CURTIN_Al}. For Al, the calculated shear strengths were converted to tensile yield strengths using a Taylor factor of $M=3$.

For Fe, the screw-dislocation model was evaluated with a Peierls stress of 400\,MPa, a Burgers vector of $b=2.486$\,\AA\ obtained from DFT, a kink width of $w_k=12b$, and $N=170$ statistically independent nucleation segments. The reference strain rate was $10^{4}\,\mathrm{s^{-1}}$. The applied strain rate of $1.7\times10^{-4}\,\mathrm{s^{-1}}$ matches the conditions of the experiments used for comparison~\cite{KITAJIMA1979965,CHEN19811171}.

\begin{acknowledgments}
  This research was supported by the Swiss National Science Foundation (grant number 215178). The authors also acknowledge access to Eiger at the Swiss National Supercomputing Centre with project ID mr30 under the NCCR MARVEL's share, as well as partial financial support through NCCR MARVEL, a National Centre of Competence in Research funded by the Swiss National Science Foundation (grant number 205602).
\end{acknowledgments}

\bibliography{references}

\begin{thebibliography}{62}%
\makeatletter
\providecommand \@ifxundefined [1]{%
 \@ifx{#1\undefined}
}%
\providecommand \@ifnum [1]{%
 \ifnum #1\expandafter \@firstoftwo
 \else \expandafter \@secondoftwo
 \fi
}%
\providecommand \@ifx [1]{%
 \ifx #1\expandafter \@firstoftwo
 \else \expandafter \@secondoftwo
 \fi
}%
\providecommand \natexlab [1]{#1}%
\providecommand \enquote  [1]{``#1''}%
\providecommand \bibnamefont  [1]{#1}%
\providecommand \bibfnamefont [1]{#1}%
\providecommand \citenamefont [1]{#1}%
\providecommand \href@noop [0]{\@secondoftwo}%
\providecommand \href [0]{\begingroup \@sanitize@url \@href}%
\providecommand \@href[1]{\@@startlink{#1}\@@href}%
\providecommand \@@href[1]{\endgroup#1\@@endlink}%
\providecommand \@sanitize@url [0]{\catcode `\\12\catcode `\$12\catcode
  `\&12\catcode `\#12\catcode `\^12\catcode `\_12\catcode `\%12\relax}%
\providecommand \@@startlink[1]{}%
\providecommand \@@endlink[0]{}%
\providecommand \url  [0]{\begingroup\@sanitize@url \@url }%
\providecommand \@url [1]{\endgroup\@href {#1}{\urlprefix }}%
\providecommand \urlprefix  [0]{URL }%
\providecommand \Eprint [0]{\href }%
\providecommand \doibase [0]{https://doi.org/}%
\providecommand \selectlanguage [0]{\@gobble}%
\providecommand \bibinfo  [0]{\@secondoftwo}%
\providecommand \bibfield  [0]{\@secondoftwo}%
\providecommand \translation [1]{[#1]}%
\providecommand \BibitemOpen [0]{}%
\providecommand \bibitemStop [0]{}%
\providecommand \bibitemNoStop [0]{.\EOS\space}%
\providecommand \EOS [0]{\spacefactor3000\relax}%
\providecommand \BibitemShut  [1]{\csname bibitem#1\endcsname}%
\let\auto@bib@innerbib\@empty
\bibitem [{\citenamefont {Weissmüller}(1993)}]{WEISSMULLER1993261}%
  \BibitemOpen
  \bibfield  {author} {\bibinfo {author} {\bibfnamefont {J.}~\bibnamefont
  {Weissmüller}},\ }\bibfield  {title} {\bibinfo {title} {Alloy effects in
  nanostructures},\ }\href
  {https://doi.org/https://doi.org/10.1016/0965-9773(93)90088-S} {\bibfield
  {journal} {\bibinfo  {journal} {Nanostructured Materials}\ }\textbf {\bibinfo
  {volume} {3}},\ \bibinfo {pages} {261} (\bibinfo {year} {1993})},\ \bibinfo
  {note} {proceedings of the First International Conference on Nanostructured
  Materials}\BibitemShut {NoStop}%
\bibitem [{\citenamefont {Fleisgher}(1961)}]{FLEISGHER1961996}%
  \BibitemOpen
  \bibfield  {author} {\bibinfo {author} {\bibfnamefont {R.}~\bibnamefont
  {Fleisgher}},\ }\bibfield  {title} {\bibinfo {title} {Solution hardening},\
  }\href {https://doi.org/https://doi.org/10.1016/0001-6160(61)90242-5}
  {\bibfield  {journal} {\bibinfo  {journal} {Acta Metallurgica}\ }\textbf
  {\bibinfo {volume} {9}},\ \bibinfo {pages} {996} (\bibinfo {year}
  {1961})}\BibitemShut {NoStop}%
\bibitem [{\citenamefont {Labusch}(1970)}]{Labusch1970}%
  \BibitemOpen
  \bibfield  {author} {\bibinfo {author} {\bibfnamefont {R.}~\bibnamefont
  {Labusch}},\ }\bibfield  {title} {\bibinfo {title} {A statistical theory of
  solid solution hardening},\ }\href {https://doi.org/10.1002/pssb.19700410221}
  {\bibfield  {journal} {\bibinfo  {journal} {physica status solidi (b)}\
  }\textbf {\bibinfo {volume} {41}},\ \bibinfo {pages} {659} (\bibinfo {year}
  {1970})}\BibitemShut {NoStop}%
\bibitem [{\citenamefont {Trinkle}(2008)}]{Trinkle_lattice_green}%
  \BibitemOpen
  \bibfield  {author} {\bibinfo {author} {\bibfnamefont {D.~R.}\ \bibnamefont
  {Trinkle}},\ }\bibfield  {title} {\bibinfo {title} {Lattice green function
  for extended defect calculations: Computation and error estimation with
  long-range forces},\ }\href {https://doi.org/10.1103/PhysRevB.78.014110}
  {\bibfield  {journal} {\bibinfo  {journal} {Phys. Rev. B}\ }\textbf {\bibinfo
  {volume} {78}},\ \bibinfo {pages} {014110} (\bibinfo {year}
  {2008})}\BibitemShut {NoStop}%
\bibitem [{\citenamefont {Woodward}\ \emph {et~al.}(2008)\citenamefont
  {Woodward}, \citenamefont {Trinkle}, \citenamefont {Hector},\ and\
  \citenamefont {Olmsted}}]{Woodward_Trinkle_DFT_disl}%
  \BibitemOpen
  \bibfield  {author} {\bibinfo {author} {\bibfnamefont {C.}~\bibnamefont
  {Woodward}}, \bibinfo {author} {\bibfnamefont {D.~R.}\ \bibnamefont
  {Trinkle}}, \bibinfo {author} {\bibfnamefont {L.~G.}\ \bibnamefont
  {Hector}},\ and\ \bibinfo {author} {\bibfnamefont {D.~L.}\ \bibnamefont
  {Olmsted}},\ }\bibfield  {title} {\bibinfo {title} {Prediction of dislocation
  cores in aluminum from density functional theory},\ }\href
  {https://doi.org/10.1103/PhysRevLett.100.045507} {\bibfield  {journal}
  {\bibinfo  {journal} {Phys. Rev. Lett.}\ }\textbf {\bibinfo {volume} {100}},\
  \bibinfo {pages} {045507} (\bibinfo {year} {2008})}\BibitemShut {NoStop}%
\bibitem [{\citenamefont {Nag}\ \emph {et~al.}(2020)\citenamefont {Nag},
  \citenamefont {Varvenne},\ and\ \citenamefont {Curtin}}]{Nag_2020}%
  \BibitemOpen
  \bibfield  {author} {\bibinfo {author} {\bibfnamefont {S.}~\bibnamefont
  {Nag}}, \bibinfo {author} {\bibfnamefont {C.}~\bibnamefont {Varvenne}},\ and\
  \bibinfo {author} {\bibfnamefont {W.~A.}\ \bibnamefont {Curtin}},\ }\bibfield
   {title} {\bibinfo {title} {Solute-strengthening in elastically anisotropic
  fcc alloys},\ }\href {https://doi.org/10.1088/1361-651X/ab60e0} {\bibfield
  {journal} {\bibinfo  {journal} {Modelling and Simulation in Materials Science
  and Engineering}\ }\textbf {\bibinfo {volume} {28}},\ \bibinfo {pages}
  {025007} (\bibinfo {year} {2020})}\BibitemShut {NoStop}%
\bibitem [{\citenamefont {Ghafarollahi}\ \emph {et~al.}(2019)\citenamefont
  {Ghafarollahi}, \citenamefont {Maresca},\ and\ \citenamefont
  {Curtin}}]{Ghafarollahi_Maresca_Curtin_BCC}%
  \BibitemOpen
  \bibfield  {author} {\bibinfo {author} {\bibfnamefont {A.}~\bibnamefont
  {Ghafarollahi}}, \bibinfo {author} {\bibfnamefont {F.}~\bibnamefont
  {Maresca}},\ and\ \bibinfo {author} {\bibfnamefont {W.}~\bibnamefont
  {Curtin}},\ }\bibfield  {title} {\bibinfo {title} {Solute/screw dislocation
  interaction energy parameter for strengthening in bcc dilute to high entropy
  alloys},\ }\href {https://doi.org/10.1088/1361-651X/ab4969} {\bibfield
  {journal} {\bibinfo  {journal} {Modelling and Simulation in Materials Science
  and Engineering}\ }\textbf {\bibinfo {volume} {27}},\ \bibinfo {pages}
  {085011} (\bibinfo {year} {2019})}\BibitemShut {NoStop}%
\bibitem [{\citenamefont {Wang}\ \emph {et~al.}(2026)\citenamefont {Wang},
  \citenamefont {Abu-Odeh}, \citenamefont {Cook}, \citenamefont {Ritchie},
  \citenamefont {Asta},\ and\ \citenamefont {Rao}}]{screw_mlip}%
  \BibitemOpen
  \bibfield  {author} {\bibinfo {author} {\bibfnamefont {W.}~\bibnamefont
  {Wang}}, \bibinfo {author} {\bibfnamefont {A.~A.}\ \bibnamefont {Abu-Odeh}},
  \bibinfo {author} {\bibfnamefont {D.~H.}\ \bibnamefont {Cook}}, \bibinfo
  {author} {\bibfnamefont {R.~O.}\ \bibnamefont {Ritchie}}, \bibinfo {author}
  {\bibfnamefont {M.}~\bibnamefont {Asta}},\ and\ \bibinfo {author}
  {\bibfnamefont {S.}~\bibnamefont {Rao}},\ }\bibfield  {title} {\bibinfo
  {title} {A theoretical study of solid solution strengthening in the
  refractory medium entropy alloy nb45ta25ti15hf15},\ }\href
  {https://doi.org/https://doi.org/10.1016/j.matdes.2025.115368} {\bibfield
  {journal} {\bibinfo  {journal} {Materials \& Design}\ }\textbf {\bibinfo
  {volume} {261}},\ \bibinfo {pages} {115368} (\bibinfo {year}
  {2026})}\BibitemShut {NoStop}%
\bibitem [{\citenamefont {Leyson}\ \emph {et~al.}(2012)\citenamefont {Leyson},
  \citenamefont {Hector},\ and\ \citenamefont {Curtin}}]{LEYSON_CURTIN_Al}%
  \BibitemOpen
  \bibfield  {author} {\bibinfo {author} {\bibfnamefont {G.}~\bibnamefont
  {Leyson}}, \bibinfo {author} {\bibfnamefont {L.}~\bibnamefont {Hector}},\
  and\ \bibinfo {author} {\bibfnamefont {W.}~\bibnamefont {Curtin}},\
  }\bibfield  {title} {\bibinfo {title} {Solute strengthening from first
  principles and application to aluminum alloys},\ }\href
  {https://doi.org/https://doi.org/10.1016/j.actamat.2012.03.037} {\bibfield
  {journal} {\bibinfo  {journal} {Acta Materialia}\ }\textbf {\bibinfo {volume}
  {60}},\ \bibinfo {pages} {3873} (\bibinfo {year} {2012})}\BibitemShut
  {NoStop}%
\bibitem [{\citenamefont {Varvenne}\ \emph {et~al.}(2016)\citenamefont
  {Varvenne}, \citenamefont {Luque},\ and\ \citenamefont
  {Curtin}}]{VARVENNE_CURTIN_FCC}%
  \BibitemOpen
  \bibfield  {author} {\bibinfo {author} {\bibfnamefont {C.}~\bibnamefont
  {Varvenne}}, \bibinfo {author} {\bibfnamefont {A.}~\bibnamefont {Luque}},\
  and\ \bibinfo {author} {\bibfnamefont {W.~A.}\ \bibnamefont {Curtin}},\
  }\bibfield  {title} {\bibinfo {title} {Theory of strengthening in fcc high
  entropy alloys},\ }\href
  {https://doi.org/https://doi.org/10.1016/j.actamat.2016.07.040} {\bibfield
  {journal} {\bibinfo  {journal} {Acta Materialia}\ }\textbf {\bibinfo {volume}
  {118}},\ \bibinfo {pages} {164} (\bibinfo {year} {2016})}\BibitemShut
  {NoStop}%
\bibitem [{\citenamefont {Maresca}\ and\ \citenamefont
  {Curtin}(2020)}]{MARESCA_CURTIN_BCC}%
  \BibitemOpen
  \bibfield  {author} {\bibinfo {author} {\bibfnamefont {F.}~\bibnamefont
  {Maresca}}\ and\ \bibinfo {author} {\bibfnamefont {W.~A.}\ \bibnamefont
  {Curtin}},\ }\bibfield  {title} {\bibinfo {title} {Theory of screw
  dislocation strengthening in random bcc alloys from dilute to
  “high-entropy” alloys},\ }\href
  {https://doi.org/https://doi.org/10.1016/j.actamat.2019.10.007} {\bibfield
  {journal} {\bibinfo  {journal} {Acta Materialia}\ }\textbf {\bibinfo {volume}
  {182}},\ \bibinfo {pages} {144} (\bibinfo {year} {2020})}\BibitemShut
  {NoStop}%
\bibitem [{\citenamefont {Ghafarollahi}\ and\ \citenamefont
  {Curtin}(2022)}]{GHAFAROLLAHI_Curtin_BCC}%
  \BibitemOpen
  \bibfield  {author} {\bibinfo {author} {\bibfnamefont {A.}~\bibnamefont
  {Ghafarollahi}}\ and\ \bibinfo {author} {\bibfnamefont {W.~A.}\ \bibnamefont
  {Curtin}},\ }\bibfield  {title} {\bibinfo {title} {Screw-controlled strength
  of bcc non-dilute and high-entropy alloys},\ }\href
  {https://doi.org/https://doi.org/10.1016/j.actamat.2022.117617} {\bibfield
  {journal} {\bibinfo  {journal} {Acta Materialia}\ }\textbf {\bibinfo {volume}
  {226}},\ \bibinfo {pages} {117617} (\bibinfo {year} {2022})}\BibitemShut
  {NoStop}%
\bibitem [{\citenamefont {Mai}\ \emph {et~al.}(2025)\citenamefont {Mai},
  \citenamefont {Cui}, \citenamefont {Hickel}, \citenamefont {Neugebauer},\
  and\ \citenamefont {Ringer}}]{MAI_Fe}%
  \BibitemOpen
  \bibfield  {author} {\bibinfo {author} {\bibfnamefont {H.~L.}\ \bibnamefont
  {Mai}}, \bibinfo {author} {\bibfnamefont {X.-Y.}\ \bibnamefont {Cui}},
  \bibinfo {author} {\bibfnamefont {T.}~\bibnamefont {Hickel}}, \bibinfo
  {author} {\bibfnamefont {J.}~\bibnamefont {Neugebauer}},\ and\ \bibinfo
  {author} {\bibfnamefont {S.~P.}\ \bibnamefont {Ringer}},\ }\bibfield  {title}
  {\bibinfo {title} {A high-throughput ab initio study of elemental segregation
  and cohesion at ferritic-iron grain boundaries},\ }\href
  {https://doi.org/https://doi.org/10.1016/j.actamat.2025.121288} {\bibfield
  {journal} {\bibinfo  {journal} {Acta Materialia}\ }\textbf {\bibinfo {volume}
  {297}},\ \bibinfo {pages} {121288} (\bibinfo {year} {2025})}\BibitemShut
  {NoStop}%
\bibitem [{\citenamefont {Ahmad}\ \emph {et~al.}(2019)\citenamefont {Ahmad},
  \citenamefont {Yin}, \citenamefont {Wu},\ and\ \citenamefont
  {Curtin}}]{AHMAD_CURTIN_Mg}%
  \BibitemOpen
  \bibfield  {author} {\bibinfo {author} {\bibfnamefont {R.}~\bibnamefont
  {Ahmad}}, \bibinfo {author} {\bibfnamefont {B.}~\bibnamefont {Yin}}, \bibinfo
  {author} {\bibfnamefont {Z.}~\bibnamefont {Wu}},\ and\ \bibinfo {author}
  {\bibfnamefont {W.}~\bibnamefont {Curtin}},\ }\bibfield  {title} {\bibinfo
  {title} {Designing high ductility in magnesium alloys},\ }\href
  {https://doi.org/https://doi.org/10.1016/j.actamat.2019.04.019} {\bibfield
  {journal} {\bibinfo  {journal} {Acta Materialia}\ }\textbf {\bibinfo {volume}
  {172}},\ \bibinfo {pages} {161} (\bibinfo {year} {2019})}\BibitemShut
  {NoStop}%
\bibitem [{\citenamefont {Matson}\ \emph {et~al.}(2026)\citenamefont {Matson},
  \citenamefont {Tuchinda},\ and\ \citenamefont {Schuh}}]{MATSON_SCHUH_GB}%
  \BibitemOpen
  \bibfield  {author} {\bibinfo {author} {\bibfnamefont {T.~P.}\ \bibnamefont
  {Matson}}, \bibinfo {author} {\bibfnamefont {N.}~\bibnamefont {Tuchinda}},\
  and\ \bibinfo {author} {\bibfnamefont {C.~A.}\ \bibnamefont {Schuh}},\
  }\bibfield  {title} {\bibinfo {title} {Overview: The spectral model of grain
  boundary segregation},\ }\href
  {https://doi.org/https://doi.org/10.1016/j.actamat.2026.122109} {\bibfield
  {journal} {\bibinfo  {journal} {Acta Materialia}\ }\textbf {\bibinfo {volume}
  {313}},\ \bibinfo {pages} {122109} (\bibinfo {year} {2026})}\BibitemShut
  {NoStop}%
\bibitem [{\citenamefont {Wagih}\ \emph {et~al.}(2020)\citenamefont {Wagih},
  \citenamefont {Larsen},\ and\ \citenamefont {Schuh}}]{Wagih_Schuh_2020_EAM}%
  \BibitemOpen
  \bibfield  {author} {\bibinfo {author} {\bibfnamefont {M.}~\bibnamefont
  {Wagih}}, \bibinfo {author} {\bibfnamefont {P.~M.}\ \bibnamefont {Larsen}},\
  and\ \bibinfo {author} {\bibfnamefont {C.~A.}\ \bibnamefont {Schuh}},\
  }\bibfield  {title} {\bibinfo {title} {Learning grain boundary segregation
  energy spectra in polycrystals},\ }\href
  {https://doi.org/10.1038/s41467-020-20083-6} {\bibfield  {journal} {\bibinfo
  {journal} {Nature Communications}\ }\textbf {\bibinfo {volume} {11}},\
  \bibinfo {pages} {6376} (\bibinfo {year} {2020})}\BibitemShut {NoStop}%
\bibitem [{\citenamefont {Wagih}\ and\ \citenamefont
  {Schuh}(2022)}]{Wagih_Schuh_2022}%
  \BibitemOpen
  \bibfield  {author} {\bibinfo {author} {\bibfnamefont {M.}~\bibnamefont
  {Wagih}}\ and\ \bibinfo {author} {\bibfnamefont {C.~A.}\ \bibnamefont
  {Schuh}},\ }\bibfield  {title} {\bibinfo {title} {Learning grain-boundary
  segregation: From first principles to polycrystals},\ }\href
  {https://doi.org/10.1103/PhysRevLett.129.046102} {\bibfield  {journal}
  {\bibinfo  {journal} {Phys. Rev. Lett.}\ }\textbf {\bibinfo {volume} {129}},\
  \bibinfo {pages} {046102} (\bibinfo {year} {2022})}\BibitemShut {NoStop}%
\bibitem [{\citenamefont {Tuchinda}\ and\ \citenamefont
  {Schuh}(2023)}]{TUCHINDA_SCHUH_GB_Vibration}%
  \BibitemOpen
  \bibfield  {author} {\bibinfo {author} {\bibfnamefont {N.}~\bibnamefont
  {Tuchinda}}\ and\ \bibinfo {author} {\bibfnamefont {C.~A.}\ \bibnamefont
  {Schuh}},\ }\bibfield  {title} {\bibinfo {title} {The vibrational entropy
  spectra of grain boundary segregation in polycrystals},\ }\href
  {https://doi.org/https://doi.org/10.1016/j.actamat.2022.118630} {\bibfield
  {journal} {\bibinfo  {journal} {Acta Materialia}\ }\textbf {\bibinfo {volume}
  {245}},\ \bibinfo {pages} {118630} (\bibinfo {year} {2023})}\BibitemShut
  {NoStop}%
\bibitem [{\citenamefont {Matson}\ and\ \citenamefont
  {Schuh}(2021)}]{schuh_solute_solute}%
  \BibitemOpen
  \bibfield  {author} {\bibinfo {author} {\bibfnamefont {T.~P.}\ \bibnamefont
  {Matson}}\ and\ \bibinfo {author} {\bibfnamefont {C.~A.}\ \bibnamefont
  {Schuh}},\ }\bibfield  {title} {\bibinfo {title} {Atomistic assessment of
  solute-solute interactions during grain boundary segregation},\ }\bibfield
  {journal} {\bibinfo  {journal} {Nanomaterials}\ }\textbf {\bibinfo {volume}
  {11}},\ \href {https://doi.org/10.3390/nano11092360} {10.3390/nano11092360}
  (\bibinfo {year} {2021})\BibitemShut {NoStop}%
\bibitem [{\citenamefont {McLean}(1957)}]{mclean1957grain}%
  \BibitemOpen
  \bibfield  {author} {\bibinfo {author} {\bibfnamefont {D.}~\bibnamefont
  {McLean}},\ }\href@noop {} {\bibinfo {title} {Grain boundaries in metals
  oxford university press}} (\bibinfo {year} {1957})\BibitemShut {NoStop}%
\bibitem [{\citenamefont {Drautz}(2019)}]{ACE_formalism}%
  \BibitemOpen
  \bibfield  {author} {\bibinfo {author} {\bibfnamefont {R.}~\bibnamefont
  {Drautz}},\ }\bibfield  {title} {\bibinfo {title} {Atomic cluster expansion
  for accurate and transferable interatomic potentials},\ }\href
  {https://doi.org/10.1103/PhysRevB.99.014104} {\bibfield  {journal} {\bibinfo
  {journal} {Phys. Rev. B}\ }\textbf {\bibinfo {volume} {99}},\ \bibinfo
  {pages} {014104} (\bibinfo {year} {2019})}\BibitemShut {NoStop}%
\bibitem [{\citenamefont {Kanzaki}(1957)}]{KANZAKI195724}%
  \BibitemOpen
  \bibfield  {author} {\bibinfo {author} {\bibfnamefont {H.}~\bibnamefont
  {Kanzaki}},\ }\bibfield  {title} {\bibinfo {title} {Point defects in
  face-centred cubic lattice—i distortion around defects},\ }\href
  {https://doi.org/https://doi.org/10.1016/0022-3697(57)90003-3} {\bibfield
  {journal} {\bibinfo  {journal} {Journal of Physics and Chemistry of Solids}\
  }\textbf {\bibinfo {volume} {2}},\ \bibinfo {pages} {24} (\bibinfo {year}
  {1957})}\BibitemShut {NoStop}%
\bibitem [{\citenamefont {Šlapáková}\ \emph {et~al.}(2020)\citenamefont
  {Šlapáková}, \citenamefont {Zendegani}, \citenamefont {Liebscher},
  \citenamefont {Hickel}, \citenamefont {Neugebauer}, \citenamefont
  {Hammerschmidt}, \citenamefont {Ormeci}, \citenamefont {Grin}, \citenamefont
  {Dehm}, \citenamefont {Kumar},\ and\ \citenamefont
  {Stein}}]{Liebscher_laves}%
  \BibitemOpen
  \bibfield  {author} {\bibinfo {author} {\bibfnamefont {M.}~\bibnamefont
  {Šlapáková}}, \bibinfo {author} {\bibfnamefont {A.}~\bibnamefont
  {Zendegani}}, \bibinfo {author} {\bibfnamefont {C.}~\bibnamefont
  {Liebscher}}, \bibinfo {author} {\bibfnamefont {T.}~\bibnamefont {Hickel}},
  \bibinfo {author} {\bibfnamefont {J.}~\bibnamefont {Neugebauer}}, \bibinfo
  {author} {\bibfnamefont {T.}~\bibnamefont {Hammerschmidt}}, \bibinfo {author}
  {\bibfnamefont {A.}~\bibnamefont {Ormeci}}, \bibinfo {author} {\bibfnamefont
  {J.}~\bibnamefont {Grin}}, \bibinfo {author} {\bibfnamefont {G.}~\bibnamefont
  {Dehm}}, \bibinfo {author} {\bibfnamefont {K.}~\bibnamefont {Kumar}},\ and\
  \bibinfo {author} {\bibfnamefont {F.}~\bibnamefont {Stein}},\ }\bibfield
  {title} {\bibinfo {title} {Atomic scale configuration of planar defects in
  the nb-rich c14 laves phase nbfe2},\ }\href
  {https://doi.org/https://doi.org/10.1016/j.actamat.2019.11.004} {\bibfield
  {journal} {\bibinfo  {journal} {Acta Materialia}\ }\textbf {\bibinfo {volume}
  {183}},\ \bibinfo {pages} {362} (\bibinfo {year} {2020})}\BibitemShut
  {NoStop}%
\bibitem [{\citenamefont {Vamsi}\ and\ \citenamefont
  {Karthikeyan}(2018)}]{VAMSI_planar_fault}%
  \BibitemOpen
  \bibfield  {author} {\bibinfo {author} {\bibfnamefont {K.}~\bibnamefont
  {Vamsi}}\ and\ \bibinfo {author} {\bibfnamefont {S.}~\bibnamefont
  {Karthikeyan}},\ }\bibfield  {title} {\bibinfo {title} {High-throughput
  estimation of planar fault energies in a3b compounds with l12 structure},\
  }\href {https://doi.org/https://doi.org/10.1016/j.actamat.2017.10.029}
  {\bibfield  {journal} {\bibinfo  {journal} {Acta Materialia}\ }\textbf
  {\bibinfo {volume} {145}},\ \bibinfo {pages} {532} (\bibinfo {year}
  {2018})}\BibitemShut {NoStop}%
\bibitem [{\citenamefont {Kolli}\ \emph {et~al.}(2020)\citenamefont {Kolli},
  \citenamefont {Natarajan}, \citenamefont {Thomas}, \citenamefont {Pollock},\
  and\ \citenamefont {Van~der Ven}}]{Kolli}%
  \BibitemOpen
  \bibfield  {author} {\bibinfo {author} {\bibfnamefont {S.~K.}\ \bibnamefont
  {Kolli}}, \bibinfo {author} {\bibfnamefont {A.~R.}\ \bibnamefont
  {Natarajan}}, \bibinfo {author} {\bibfnamefont {J.~C.}\ \bibnamefont
  {Thomas}}, \bibinfo {author} {\bibfnamefont {T.~M.}\ \bibnamefont
  {Pollock}},\ and\ \bibinfo {author} {\bibfnamefont {A.}~\bibnamefont {Van~der
  Ven}},\ }\bibfield  {title} {\bibinfo {title} {Discovering hierarchies among
  intermetallic crystal structures},\ }\href
  {https://doi.org/10.1103/PhysRevMaterials.4.113604} {\bibfield  {journal}
  {\bibinfo  {journal} {Phys. Rev. Mater.}\ }\textbf {\bibinfo {volume} {4}},\
  \bibinfo {pages} {113604} (\bibinfo {year} {2020})}\BibitemShut {NoStop}%
\bibitem [{\citenamefont {Piersante}\ and\ \citenamefont
  {Natarajan}(2026)}]{piersante_prm}%
  \BibitemOpen
  \bibfield  {author} {\bibinfo {author} {\bibfnamefont {L.}~\bibnamefont
  {Piersante}}\ and\ \bibinfo {author} {\bibfnamefont {A.~R.}\ \bibnamefont
  {Natarajan}},\ }\bibfield  {title} {\bibinfo {title} {Machine learning
  interatomic potentials for solid-state precipitation},\ }\href
  {https://doi.org/10.1103/qyb1-7j1p} {\bibfield  {journal} {\bibinfo
  {journal} {Phys. Rev. Mater.}\ }\textbf {\bibinfo {volume} {10}},\ \bibinfo
  {pages} {093802} (\bibinfo {year} {2026})}\BibitemShut {NoStop}%
\bibitem [{\citenamefont {Thompson}\ \emph {et~al.}(2022)\citenamefont
  {Thompson}, \citenamefont {Aktulga}, \citenamefont {Berger}, \citenamefont
  {Bolintineanu}, \citenamefont {Brown}, \citenamefont {Crozier}, \citenamefont
  {in~'t Veld}, \citenamefont {Kohlmeyer}, \citenamefont {Moore}, \citenamefont
  {Nguyen}, \citenamefont {Shan}, \citenamefont {Stevens}, \citenamefont
  {Tranchida}, \citenamefont {Trott},\ and\ \citenamefont {Plimpton}}]{LAMMPS}%
  \BibitemOpen
  \bibfield  {author} {\bibinfo {author} {\bibfnamefont {A.~P.}\ \bibnamefont
  {Thompson}}, \bibinfo {author} {\bibfnamefont {H.~M.}\ \bibnamefont
  {Aktulga}}, \bibinfo {author} {\bibfnamefont {R.}~\bibnamefont {Berger}},
  \bibinfo {author} {\bibfnamefont {D.~S.}\ \bibnamefont {Bolintineanu}},
  \bibinfo {author} {\bibfnamefont {W.~M.}\ \bibnamefont {Brown}}, \bibinfo
  {author} {\bibfnamefont {P.~S.}\ \bibnamefont {Crozier}}, \bibinfo {author}
  {\bibfnamefont {P.~J.}\ \bibnamefont {in~'t Veld}}, \bibinfo {author}
  {\bibfnamefont {A.}~\bibnamefont {Kohlmeyer}}, \bibinfo {author}
  {\bibfnamefont {S.~G.}\ \bibnamefont {Moore}}, \bibinfo {author}
  {\bibfnamefont {T.~D.}\ \bibnamefont {Nguyen}}, \bibinfo {author}
  {\bibfnamefont {R.}~\bibnamefont {Shan}}, \bibinfo {author} {\bibfnamefont
  {M.~J.}\ \bibnamefont {Stevens}}, \bibinfo {author} {\bibfnamefont
  {J.}~\bibnamefont {Tranchida}}, \bibinfo {author} {\bibfnamefont
  {C.}~\bibnamefont {Trott}},\ and\ \bibinfo {author} {\bibfnamefont {S.~J.}\
  \bibnamefont {Plimpton}},\ }\bibfield  {title} {\bibinfo {title} {Lammps - a
  flexible simulation tool for particle-based materials modeling at the atomic,
  meso, and continuum scales},\ }\href
  {https://doi.org/10.1016/j.cpc.2021.108171} {\bibfield  {journal} {\bibinfo
  {journal} {Computer Physics Communications}\ }\textbf {\bibinfo {volume}
  {271}},\ \bibinfo {pages} {108171} (\bibinfo {year} {2022})}\BibitemShut
  {NoStop}%
\bibitem [{\citenamefont {Mendelev}\ \emph {et~al.}(2009)\citenamefont
  {Mendelev}, \citenamefont {Asta}, \citenamefont {Rahman},\ and\ \citenamefont
  {Hoyt}}]{Al_Mg_eam_pot}%
  \BibitemOpen
  \bibfield  {author} {\bibinfo {author} {\bibfnamefont {M.}~\bibnamefont
  {Mendelev}}, \bibinfo {author} {\bibfnamefont {M.}~\bibnamefont {Asta}},
  \bibinfo {author} {\bibfnamefont {M.}~\bibnamefont {Rahman}},\ and\ \bibinfo
  {author} {\bibfnamefont {J.}~\bibnamefont {Hoyt}},\ }\bibfield  {title}
  {\bibinfo {title} {Development of interatomic potentials appropriate for
  simulation of solid–liquid interface properties in al–mg alloys},\ }\href
  {https://doi.org/10.1080/14786430903260727} {\bibfield  {journal} {\bibinfo
  {journal} {Philosophical Magazine}\ }\textbf {\bibinfo {volume} {89}},\
  \bibinfo {pages} {3269} (\bibinfo {year} {2009})},\ \Eprint
  {https://arxiv.org/abs/https://doi.org/10.1080/14786430903260727}
  {https://doi.org/10.1080/14786430903260727} \BibitemShut {NoStop}%
\bibitem [{\citenamefont {Diak}\ \emph {et~al.}(1998)\citenamefont {Diak},
  \citenamefont {Upadhyaya},\ and\ \citenamefont {Saimoto}}]{DIAK1998223}%
  \BibitemOpen
  \bibfield  {author} {\bibinfo {author} {\bibfnamefont {B.}~\bibnamefont
  {Diak}}, \bibinfo {author} {\bibfnamefont {K.}~\bibnamefont {Upadhyaya}},\
  and\ \bibinfo {author} {\bibfnamefont {S.}~\bibnamefont {Saimoto}},\
  }\bibfield  {title} {\bibinfo {title} {Characterization of thermodynamic
  response by materials testing},\ }\href
  {https://doi.org/https://doi.org/10.1016/S0079-6425(98)00007-3} {\bibfield
  {journal} {\bibinfo  {journal} {Progress in Materials Science}\ }\textbf
  {\bibinfo {volume} {43}},\ \bibinfo {pages} {223} (\bibinfo {year}
  {1998})}\BibitemShut {NoStop}%
\bibitem [{\citenamefont {Diak}\ and\ \citenamefont
  {Saimoto}(1997)}]{DIAK19971019}%
  \BibitemOpen
  \bibfield  {author} {\bibinfo {author} {\bibfnamefont {B.}~\bibnamefont
  {Diak}}\ and\ \bibinfo {author} {\bibfnamefont {S.}~\bibnamefont {Saimoto}},\
  }\bibfield  {title} {\bibinfo {title} {The determination of solute clusters
  in dilute aluminum alloys using strain rate sensitivity},\ }\href
  {https://doi.org/https://doi.org/10.1016/S0921-5093(97)00342-0} {\bibfield
  {journal} {\bibinfo  {journal} {Materials Science and Engineering: A}\
  }\textbf {\bibinfo {volume} {234-236}},\ \bibinfo {pages} {1019} (\bibinfo
  {year} {1997})}\BibitemShut {NoStop}%
\bibitem [{\citenamefont {Hu}\ \emph {et~al.}(2019)\citenamefont {Hu},
  \citenamefont {Zhao}, \citenamefont {Zhang}, \citenamefont {Yang},
  \citenamefont {Zhang}, \citenamefont {Liu}, \citenamefont {Qian},\ and\
  \citenamefont {Qi}}]{Liang_Qi_desc}%
  \BibitemOpen
  \bibfield  {author} {\bibinfo {author} {\bibfnamefont {Y.-J.}\ \bibnamefont
  {Hu}}, \bibinfo {author} {\bibfnamefont {G.}~\bibnamefont {Zhao}}, \bibinfo
  {author} {\bibfnamefont {B.}~\bibnamefont {Zhang}}, \bibinfo {author}
  {\bibfnamefont {C.}~\bibnamefont {Yang}}, \bibinfo {author} {\bibfnamefont
  {M.}~\bibnamefont {Zhang}}, \bibinfo {author} {\bibfnamefont {Z.-K.}\
  \bibnamefont {Liu}}, \bibinfo {author} {\bibfnamefont {X.}~\bibnamefont
  {Qian}},\ and\ \bibinfo {author} {\bibfnamefont {L.}~\bibnamefont {Qi}},\
  }\bibfield  {title} {\bibinfo {title} {Local electronic descriptors for
  solute-defect interactions in bcc refractory metals},\ }\href
  {https://doi.org/10.1038/s41467-019-12452-7} {\bibfield  {journal} {\bibinfo
  {journal} {Nature Communications}\ }\textbf {\bibinfo {volume} {10}},\
  \bibinfo {pages} {4484} (\bibinfo {year} {2019})}\BibitemShut {NoStop}%
\bibitem [{\citenamefont {Rao}\ \emph {et~al.}(2023)\citenamefont {Rao},
  \citenamefont {Woodward},\ and\ \citenamefont {Akdim}}]{RAO_BCC}%
  \BibitemOpen
  \bibfield  {author} {\bibinfo {author} {\bibfnamefont {S.}~\bibnamefont
  {Rao}}, \bibinfo {author} {\bibfnamefont {C.}~\bibnamefont {Woodward}},\ and\
  \bibinfo {author} {\bibfnamefont {B.}~\bibnamefont {Akdim}},\ }\bibfield
  {title} {\bibinfo {title} {Solid solution softening and hardening in binary
  bcc alloys},\ }\href
  {https://doi.org/https://doi.org/10.1016/j.actamat.2022.118440} {\bibfield
  {journal} {\bibinfo  {journal} {Acta Materialia}\ }\textbf {\bibinfo {volume}
  {243}},\ \bibinfo {pages} {118440} (\bibinfo {year} {2023})}\BibitemShut
  {NoStop}%
\bibitem [{\citenamefont {Kitajima}\ \emph {et~al.}(1979)\citenamefont
  {Kitajima}, \citenamefont {Aono}, \citenamefont {Abe},\ and\ \citenamefont
  {Kuramoto}}]{KITAJIMA1979965}%
  \BibitemOpen
  \bibfield  {author} {\bibinfo {author} {\bibfnamefont {K.}~\bibnamefont
  {Kitajima}}, \bibinfo {author} {\bibfnamefont {Y.}~\bibnamefont {Aono}},
  \bibinfo {author} {\bibfnamefont {H.}~\bibnamefont {Abe}},\ and\ \bibinfo
  {author} {\bibfnamefont {E.}~\bibnamefont {Kuramoto}},\ }\bibfield  {title}
  {\bibinfo {title} {Solid solution hardening and softening in iron alloy
  single crystals between 4.2 k and 300 k},\ }in\ \href
  {https://doi.org/https://doi.org/10.1016/B978-1-4832-8412-5.50161-2} {\emph
  {\bibinfo {booktitle} {Strength of Metals and Alloys}}},\ \bibinfo {editor}
  {edited by\ \bibinfo {editor} {\bibfnamefont {P.}~\bibnamefont {HAASEN}},
  \bibinfo {editor} {\bibfnamefont {V.}~\bibnamefont {GEROLD}},\ and\ \bibinfo
  {editor} {\bibfnamefont {G.}~\bibnamefont {KOSTORZ}}}\ (\bibinfo  {publisher}
  {Pergamon},\ \bibinfo {year} {1979})\ pp.\ \bibinfo {pages}
  {965--970}\BibitemShut {NoStop}%
\bibitem [{\citenamefont {Chen}\ \emph {et~al.}(1981)\citenamefont {Chen},
  \citenamefont {Atteridge},\ and\ \citenamefont {Gerberich}}]{CHEN19811171}%
  \BibitemOpen
  \bibfield  {author} {\bibinfo {author} {\bibfnamefont {Y.}~\bibnamefont
  {Chen}}, \bibinfo {author} {\bibfnamefont {D.}~\bibnamefont {Atteridge}},\
  and\ \bibinfo {author} {\bibfnamefont {W.}~\bibnamefont {Gerberich}},\
  }\bibfield  {title} {\bibinfo {title} {Plastic flow of fe-binary alloys—i.
  a description at low temperatures},\ }\href
  {https://doi.org/https://doi.org/10.1016/0001-6160(81)90068-7} {\bibfield
  {journal} {\bibinfo  {journal} {Acta Metallurgica}\ }\textbf {\bibinfo
  {volume} {29}},\ \bibinfo {pages} {1171} (\bibinfo {year}
  {1981})}\BibitemShut {NoStop}%
\bibitem [{\citenamefont {Ghafarollahi}\ and\ \citenamefont
  {Curtin}(2020)}]{GHAFAROLLAHI_CURTIN_double_kink}%
  \BibitemOpen
  \bibfield  {author} {\bibinfo {author} {\bibfnamefont {A.}~\bibnamefont
  {Ghafarollahi}}\ and\ \bibinfo {author} {\bibfnamefont {W.~A.}\ \bibnamefont
  {Curtin}},\ }\bibfield  {title} {\bibinfo {title} {Theory of double-kink
  nucleation in dilute bcc alloys},\ }\href
  {https://doi.org/https://doi.org/10.1016/j.actamat.2020.07.008} {\bibfield
  {journal} {\bibinfo  {journal} {Acta Materialia}\ }\textbf {\bibinfo {volume}
  {196}},\ \bibinfo {pages} {635} (\bibinfo {year} {2020})}\BibitemShut
  {NoStop}%
\bibitem [{\citenamefont {Ghafarollahi}\ and\ \citenamefont
  {Curtin}(2021)}]{GHAFAROLLAHI_CURTIN_kink_mig}%
  \BibitemOpen
  \bibfield  {author} {\bibinfo {author} {\bibfnamefont {A.}~\bibnamefont
  {Ghafarollahi}}\ and\ \bibinfo {author} {\bibfnamefont {W.}~\bibnamefont
  {Curtin}},\ }\bibfield  {title} {\bibinfo {title} {Theory of kink migration
  in dilute bcc alloys},\ }\href
  {https://doi.org/https://doi.org/10.1016/j.actamat.2021.117078} {\bibfield
  {journal} {\bibinfo  {journal} {Acta Materialia}\ }\textbf {\bibinfo {volume}
  {215}},\ \bibinfo {pages} {117078} (\bibinfo {year} {2021})}\BibitemShut
  {NoStop}%
\bibitem [{\citenamefont {Wakeda}\ \emph {et~al.}(2017)\citenamefont {Wakeda},
  \citenamefont {Tsuru}, \citenamefont {Kohyama}, \citenamefont {Ozaki},
  \citenamefont {Sawada}, \citenamefont {Itakura},\ and\ \citenamefont
  {Ogata}}]{WAKEDA_screw_Fe}%
  \BibitemOpen
  \bibfield  {author} {\bibinfo {author} {\bibfnamefont {M.}~\bibnamefont
  {Wakeda}}, \bibinfo {author} {\bibfnamefont {T.}~\bibnamefont {Tsuru}},
  \bibinfo {author} {\bibfnamefont {M.}~\bibnamefont {Kohyama}}, \bibinfo
  {author} {\bibfnamefont {T.}~\bibnamefont {Ozaki}}, \bibinfo {author}
  {\bibfnamefont {H.}~\bibnamefont {Sawada}}, \bibinfo {author} {\bibfnamefont
  {M.}~\bibnamefont {Itakura}},\ and\ \bibinfo {author} {\bibfnamefont
  {S.}~\bibnamefont {Ogata}},\ }\bibfield  {title} {\bibinfo {title} {Chemical
  misfit origin of solute strengthening in iron alloys},\ }\href
  {https://doi.org/https://doi.org/10.1016/j.actamat.2017.04.017} {\bibfield
  {journal} {\bibinfo  {journal} {Acta Materialia}\ }\textbf {\bibinfo {volume}
  {131}},\ \bibinfo {pages} {445} (\bibinfo {year} {2017})}\BibitemShut
  {NoStop}%
\bibitem [{\citenamefont {Poul}\ \emph {et~al.}(2025)\citenamefont {Poul},
  \citenamefont {Huber},\ and\ \citenamefont {Neugebauer}}]{Poul2025}%
  \BibitemOpen
  \bibfield  {author} {\bibinfo {author} {\bibfnamefont {M.}~\bibnamefont
  {Poul}}, \bibinfo {author} {\bibfnamefont {L.}~\bibnamefont {Huber}},\ and\
  \bibinfo {author} {\bibfnamefont {J.}~\bibnamefont {Neugebauer}},\ }\bibfield
   {title} {\bibinfo {title} {Automated generation of structure datasets for
  machine learning potentials and alloys},\ }\href
  {https://doi.org/10.1038/s41524-025-01669-4} {\bibfield  {journal} {\bibinfo
  {journal} {npj Computational Materials}\ }\textbf {\bibinfo {volume} {11}},\
  \bibinfo {pages} {174} (\bibinfo {year} {2025})}\BibitemShut {NoStop}%
\bibitem [{\citenamefont {Roy}\ \emph {et~al.}(2021)\citenamefont {Roy},
  \citenamefont {Sreeramagiri}, \citenamefont {Babuska}, \citenamefont {Krick},
  \citenamefont {Ray},\ and\ \citenamefont {Balasubramanian}}]{ROY2021110877}%
  \BibitemOpen
  \bibfield  {author} {\bibinfo {author} {\bibfnamefont {A.}~\bibnamefont
  {Roy}}, \bibinfo {author} {\bibfnamefont {P.}~\bibnamefont {Sreeramagiri}},
  \bibinfo {author} {\bibfnamefont {T.}~\bibnamefont {Babuska}}, \bibinfo
  {author} {\bibfnamefont {B.}~\bibnamefont {Krick}}, \bibinfo {author}
  {\bibfnamefont {P.~K.}\ \bibnamefont {Ray}},\ and\ \bibinfo {author}
  {\bibfnamefont {G.}~\bibnamefont {Balasubramanian}},\ }\bibfield  {title}
  {\bibinfo {title} {Lattice distortion as an estimator of solid solution
  strengthening in high-entropy alloys},\ }\href
  {https://doi.org/https://doi.org/10.1016/j.matchar.2021.110877} {\bibfield
  {journal} {\bibinfo  {journal} {Materials Characterization}\ }\textbf
  {\bibinfo {volume} {172}},\ \bibinfo {pages} {110877} (\bibinfo {year}
  {2021})}\BibitemShut {NoStop}%
\bibitem [{\citenamefont {Donaldson}\ \emph {et~al.}(2018)\citenamefont
  {Donaldson}, \citenamefont {Hattar}, \citenamefont {Kaub}, \citenamefont
  {Thompson},\ and\ \citenamefont {Trelewicz}}]{Donaldson2018}%
  \BibitemOpen
  \bibfield  {author} {\bibinfo {author} {\bibfnamefont {O.~K.}\ \bibnamefont
  {Donaldson}}, \bibinfo {author} {\bibfnamefont {K.}~\bibnamefont {Hattar}},
  \bibinfo {author} {\bibfnamefont {T.}~\bibnamefont {Kaub}}, \bibinfo {author}
  {\bibfnamefont {G.~B.}\ \bibnamefont {Thompson}},\ and\ \bibinfo {author}
  {\bibfnamefont {J.~R.}\ \bibnamefont {Trelewicz}},\ }\bibfield  {title}
  {\bibinfo {title} {Solute stabilization of nanocrystalline tungsten against
  abnormal grain growth},\ }\href {https://doi.org/10.1557/jmr.2017.296}
  {\bibfield  {journal} {\bibinfo  {journal} {Journal of Materials Research}\
  }\textbf {\bibinfo {volume} {33}},\ \bibinfo {pages} {68} (\bibinfo {year}
  {2018})}\BibitemShut {NoStop}%
\bibitem [{\citenamefont {Gr{\"o}ger}\ \emph {et~al.}(2008)\citenamefont
  {Gr{\"o}ger}, \citenamefont {Bailey},\ and\ \citenamefont
  {Vitek}}]{Groger2008}%
  \BibitemOpen
  \bibfield  {author} {\bibinfo {author} {\bibfnamefont {R.}~\bibnamefont
  {Gr{\"o}ger}}, \bibinfo {author} {\bibfnamefont {A.~G.}\ \bibnamefont
  {Bailey}},\ and\ \bibinfo {author} {\bibfnamefont {V.}~\bibnamefont
  {Vitek}},\ }\bibfield  {title} {\bibinfo {title} {Multiscale modeling of
  plastic deformation of molybdenum and tungsten: I. atomistic studies of the
  core structure and glide of $1/2\langle111\rangle$ screw dislocations at 0
  k},\ }\href {https://doi.org/10.1016/j.actamat.2008.07.018} {\bibfield
  {journal} {\bibinfo  {journal} {Acta Materialia}\ }\textbf {\bibinfo {volume}
  {56}},\ \bibinfo {pages} {5401} (\bibinfo {year} {2008})}\BibitemShut
  {NoStop}%
\bibitem [{\citenamefont {Kresse}\ and\ \citenamefont
  {Furthm\"uller}(1996)}]{kresse1996efficient}%
  \BibitemOpen
  \bibfield  {author} {\bibinfo {author} {\bibfnamefont {G.}~\bibnamefont
  {Kresse}}\ and\ \bibinfo {author} {\bibfnamefont {J.}~\bibnamefont
  {Furthm\"uller}},\ }\bibfield  {title} {\bibinfo {title} {Efficient iterative
  schemes for ab initio total-energy calculations using a plane-wave basis
  set},\ }\href {https://doi.org/10.1103/PhysRevB.54.11169} {\bibfield
  {journal} {\bibinfo  {journal} {Phys. Rev. B}\ }\textbf {\bibinfo {volume}
  {54}},\ \bibinfo {pages} {11169} (\bibinfo {year} {1996})}\BibitemShut
  {NoStop}%
\bibitem [{\citenamefont {Kresse}\ and\ \citenamefont
  {Furthm{\"u}ller}(1996)}]{kresse1996efficiency}%
  \BibitemOpen
  \bibfield  {author} {\bibinfo {author} {\bibfnamefont {G.}~\bibnamefont
  {Kresse}}\ and\ \bibinfo {author} {\bibfnamefont {J.}~\bibnamefont
  {Furthm{\"u}ller}},\ }\bibfield  {title} {\bibinfo {title} {Efficiency of
  ab-initio total energy calculations for metals and semiconductors using a
  plane-wave basis set},\ }\href {https://doi.org/10.1016/0927-0256(96)00008-0}
  {\bibfield  {journal} {\bibinfo  {journal} {Computational Materials Science}\
  }\textbf {\bibinfo {volume} {6}},\ \bibinfo {pages} {15} (\bibinfo {year}
  {1996})}\BibitemShut {NoStop}%
\bibitem [{\citenamefont {Bl{\"o}chl}(1994)}]{blochl1994projector}%
  \BibitemOpen
  \bibfield  {author} {\bibinfo {author} {\bibfnamefont {P.~E.}\ \bibnamefont
  {Bl{\"o}chl}},\ }\bibfield  {title} {\bibinfo {title} {Projector
  augmented-wave method},\ }\href {https://doi.org/10.1103/PhysRevB.50.17953}
  {\bibfield  {journal} {\bibinfo  {journal} {Physical Review B}\ }\textbf
  {\bibinfo {volume} {50}},\ \bibinfo {pages} {17953} (\bibinfo {year}
  {1994})}\BibitemShut {NoStop}%
\bibitem [{\citenamefont {Kresse}\ and\ \citenamefont
  {Joubert}(1999)}]{kresse1999ultrasoft}%
  \BibitemOpen
  \bibfield  {author} {\bibinfo {author} {\bibfnamefont {G.}~\bibnamefont
  {Kresse}}\ and\ \bibinfo {author} {\bibfnamefont {D.}~\bibnamefont
  {Joubert}},\ }\bibfield  {title} {\bibinfo {title} {From ultrasoft
  pseudopotentials to the projector augmented-wave method},\ }\href
  {https://doi.org/10.1103/PhysRevB.59.1758} {\bibfield  {journal} {\bibinfo
  {journal} {Phys. Rev. B}\ }\textbf {\bibinfo {volume} {59}},\ \bibinfo
  {pages} {1758} (\bibinfo {year} {1999})}\BibitemShut {NoStop}%
\bibitem [{\citenamefont {Perdew}\ \emph {et~al.}(1996)\citenamefont {Perdew},
  \citenamefont {Burke},\ and\ \citenamefont
  {Ernzerhof}}]{perdew1996generalized}%
  \BibitemOpen
  \bibfield  {author} {\bibinfo {author} {\bibfnamefont {J.~P.}\ \bibnamefont
  {Perdew}}, \bibinfo {author} {\bibfnamefont {K.}~\bibnamefont {Burke}},\ and\
  \bibinfo {author} {\bibfnamefont {M.}~\bibnamefont {Ernzerhof}},\ }\bibfield
  {title} {\bibinfo {title} {Generalized gradient approximation made simple},\
  }\href {https://doi.org/10.1103/PhysRevLett.77.3865} {\bibfield  {journal}
  {\bibinfo  {journal} {Physical Review Letters}\ }\textbf {\bibinfo {volume}
  {77}},\ \bibinfo {pages} {3865} (\bibinfo {year} {1996})}\BibitemShut
  {NoStop}%
\bibitem [{\citenamefont {Lysogorskiy}\ \emph {et~al.}(2021)\citenamefont
  {Lysogorskiy}, \citenamefont {van~der Oord}, \citenamefont {Bochkarev},
  \citenamefont {Menon}, \citenamefont {Rinaldi}, \citenamefont
  {Hammerschmidt}, \citenamefont {Mrovec}, \citenamefont {Thompson},
  \citenamefont {Cs{\'a}nyi}, \citenamefont {Ortner},\ and\ \citenamefont
  {Drautz}}]{pacemaker}%
  \BibitemOpen
  \bibfield  {author} {\bibinfo {author} {\bibfnamefont {Y.}~\bibnamefont
  {Lysogorskiy}}, \bibinfo {author} {\bibfnamefont {C.}~\bibnamefont {van~der
  Oord}}, \bibinfo {author} {\bibfnamefont {A.}~\bibnamefont {Bochkarev}},
  \bibinfo {author} {\bibfnamefont {S.}~\bibnamefont {Menon}}, \bibinfo
  {author} {\bibfnamefont {M.}~\bibnamefont {Rinaldi}}, \bibinfo {author}
  {\bibfnamefont {T.}~\bibnamefont {Hammerschmidt}}, \bibinfo {author}
  {\bibfnamefont {M.}~\bibnamefont {Mrovec}}, \bibinfo {author} {\bibfnamefont
  {A.}~\bibnamefont {Thompson}}, \bibinfo {author} {\bibfnamefont
  {G.}~\bibnamefont {Cs{\'a}nyi}}, \bibinfo {author} {\bibfnamefont
  {C.}~\bibnamefont {Ortner}},\ and\ \bibinfo {author} {\bibfnamefont
  {R.}~\bibnamefont {Drautz}},\ }\bibfield  {title} {\bibinfo {title}
  {Performant implementation of the atomic cluster expansion ({PACE}) and
  application to copper and silicon},\ }\href
  {https://doi.org/10.1038/s41524-021-00559-9} {\bibfield  {journal} {\bibinfo
  {journal} {npj Computational Materials}\ }\textbf {\bibinfo {volume} {7}},\
  \bibinfo {pages} {97} (\bibinfo {year} {2021})}\BibitemShut {NoStop}%
\bibitem [{\citenamefont {Pedregosa}\ \emph {et~al.}(2011)\citenamefont
  {Pedregosa}, \citenamefont {Varoquaux}, \citenamefont {Gramfort},
  \citenamefont {Michel}, \citenamefont {Thirion}, \citenamefont {Grisel},
  \citenamefont {Blondel}, \citenamefont {Prettenhofer}, \citenamefont {Weiss},
  \citenamefont {Dubourg}, \citenamefont {Vanderplas}, \citenamefont {Passos},
  \citenamefont {Cournapeau}, \citenamefont {Brucher}, \citenamefont {Perrot},\
  and\ \citenamefont {Duchesnay}}]{scikit-learn}%
  \BibitemOpen
  \bibfield  {author} {\bibinfo {author} {\bibfnamefont {F.}~\bibnamefont
  {Pedregosa}}, \bibinfo {author} {\bibfnamefont {G.}~\bibnamefont
  {Varoquaux}}, \bibinfo {author} {\bibfnamefont {A.}~\bibnamefont {Gramfort}},
  \bibinfo {author} {\bibfnamefont {V.}~\bibnamefont {Michel}}, \bibinfo
  {author} {\bibfnamefont {B.}~\bibnamefont {Thirion}}, \bibinfo {author}
  {\bibfnamefont {O.}~\bibnamefont {Grisel}}, \bibinfo {author} {\bibfnamefont
  {M.}~\bibnamefont {Blondel}}, \bibinfo {author} {\bibfnamefont
  {P.}~\bibnamefont {Prettenhofer}}, \bibinfo {author} {\bibfnamefont
  {R.}~\bibnamefont {Weiss}}, \bibinfo {author} {\bibfnamefont
  {V.}~\bibnamefont {Dubourg}}, \bibinfo {author} {\bibfnamefont
  {J.}~\bibnamefont {Vanderplas}}, \bibinfo {author} {\bibfnamefont
  {A.}~\bibnamefont {Passos}}, \bibinfo {author} {\bibfnamefont
  {D.}~\bibnamefont {Cournapeau}}, \bibinfo {author} {\bibfnamefont
  {M.}~\bibnamefont {Brucher}}, \bibinfo {author} {\bibfnamefont
  {M.}~\bibnamefont {Perrot}},\ and\ \bibinfo {author} {\bibfnamefont
  {E.}~\bibnamefont {Duchesnay}},\ }\bibfield  {title} {\bibinfo {title}
  {Scikit-learn: Machine learning in {P}ython},\ }\href@noop {} {\bibfield
  {journal} {\bibinfo  {journal} {Journal of Machine Learning Research}\
  }\textbf {\bibinfo {volume} {12}},\ \bibinfo {pages} {2825} (\bibinfo {year}
  {2011})}\BibitemShut {NoStop}%
\bibitem [{\citenamefont {Cai}\ and\ \citenamefont
  {Ye}(1996)}]{Cai_Ye_AlCu_1996}%
  \BibitemOpen
  \bibfield  {author} {\bibinfo {author} {\bibfnamefont {J.}~\bibnamefont
  {Cai}}\ and\ \bibinfo {author} {\bibfnamefont {Y.~Y.}\ \bibnamefont {Ye}},\
  }\bibfield  {title} {\bibinfo {title} {Simple analytical
  embedded-atom-potential model including a long-range force for fcc metals and
  their alloys},\ }\href {https://doi.org/10.1103/PhysRevB.54.8398} {\bibfield
  {journal} {\bibinfo  {journal} {Physical Review B}\ }\textbf {\bibinfo
  {volume} {54}},\ \bibinfo {pages} {8398} (\bibinfo {year}
  {1996})}\BibitemShut {NoStop}%
\bibitem [{\citenamefont {Lee}\ \emph {et~al.}(2001)\citenamefont {Lee},
  \citenamefont {Baskes}, \citenamefont {Kim},\ and\ \citenamefont
  {Cho}}]{Lee_Baskes_BCC_2001}%
  \BibitemOpen
  \bibfield  {author} {\bibinfo {author} {\bibfnamefont {B.-J.}\ \bibnamefont
  {Lee}}, \bibinfo {author} {\bibfnamefont {M.~I.}\ \bibnamefont {Baskes}},
  \bibinfo {author} {\bibfnamefont {H.}~\bibnamefont {Kim}},\ and\ \bibinfo
  {author} {\bibfnamefont {Y.~K.}\ \bibnamefont {Cho}},\ }\bibfield  {title}
  {\bibinfo {title} {Second nearest-neighbor modified embedded atom method
  potentials for bcc transition metals},\ }\href
  {https://doi.org/10.1103/PhysRevB.64.184102} {\bibfield  {journal} {\bibinfo
  {journal} {Physical Review B}\ }\textbf {\bibinfo {volume} {64}},\ \bibinfo
  {pages} {184102} (\bibinfo {year} {2001})}\BibitemShut {NoStop}%
\bibitem [{\citenamefont {Fellinger}\ \emph {et~al.}(2010)\citenamefont
  {Fellinger}, \citenamefont {Park},\ and\ \citenamefont
  {Wilkins}}]{Fellinger_Nb_2010}%
  \BibitemOpen
  \bibfield  {author} {\bibinfo {author} {\bibfnamefont {M.~R.}\ \bibnamefont
  {Fellinger}}, \bibinfo {author} {\bibfnamefont {H.}~\bibnamefont {Park}},\
  and\ \bibinfo {author} {\bibfnamefont {J.~W.}\ \bibnamefont {Wilkins}},\
  }\bibfield  {title} {\bibinfo {title} {Force-matched embedded-atom method
  potential for niobium},\ }\href {https://doi.org/10.1103/PhysRevB.81.144119}
  {\bibfield  {journal} {\bibinfo  {journal} {Physical Review B}\ }\textbf
  {\bibinfo {volume} {81}},\ \bibinfo {pages} {144119} (\bibinfo {year}
  {2010})}\BibitemShut {NoStop}%
\bibitem [{\citenamefont {Olsson}(2009)}]{Olsson_V_2009}%
  \BibitemOpen
  \bibfield  {author} {\bibinfo {author} {\bibfnamefont {P.~A.~T.}\
  \bibnamefont {Olsson}},\ }\bibfield  {title} {\bibinfo {title}
  {Semi-empirical atomistic study of point defect properties in bcc transition
  metals},\ }\href {https://doi.org/10.1016/j.commatsci.2009.06.025} {\bibfield
   {journal} {\bibinfo  {journal} {Computational Materials Science}\ }\textbf
  {\bibinfo {volume} {47}},\ \bibinfo {pages} {135} (\bibinfo {year}
  {2009})}\BibitemShut {NoStop}%
\bibitem [{\citenamefont {Ackland}\ and\ \citenamefont
  {Thetford}(1987)}]{Ackland_Thetford_W_1987}%
  \BibitemOpen
  \bibfield  {author} {\bibinfo {author} {\bibfnamefont {G.~J.}\ \bibnamefont
  {Ackland}}\ and\ \bibinfo {author} {\bibfnamefont {R.}~\bibnamefont
  {Thetford}},\ }\bibfield  {title} {\bibinfo {title} {An improved n-body
  semi-empirical model for body-centred cubic transition metals},\ }\href
  {https://doi.org/10.1080/01418618708204464} {\bibfield  {journal} {\bibinfo
  {journal} {Philosophical Magazine A}\ }\textbf {\bibinfo {volume} {56}},\
  \bibinfo {pages} {15} (\bibinfo {year} {1987})}\BibitemShut {NoStop}%
\bibitem [{\citenamefont {Kim}\ \emph {et~al.}(2006)\citenamefont {Kim},
  \citenamefont {Lee},\ and\ \citenamefont {Baskes}}]{Kim_TiZr_2006}%
  \BibitemOpen
  \bibfield  {author} {\bibinfo {author} {\bibfnamefont {Y.-M.}\ \bibnamefont
  {Kim}}, \bibinfo {author} {\bibfnamefont {B.-J.}\ \bibnamefont {Lee}},\ and\
  \bibinfo {author} {\bibfnamefont {M.~I.}\ \bibnamefont {Baskes}},\ }\bibfield
   {title} {\bibinfo {title} {Modified embedded-atom method interatomic
  potentials for ti and zr},\ }\href
  {https://doi.org/10.1103/PhysRevB.74.014101} {\bibfield  {journal} {\bibinfo
  {journal} {Physical Review B}\ }\textbf {\bibinfo {volume} {74}},\ \bibinfo
  {pages} {014101} (\bibinfo {year} {2006})}\BibitemShut {NoStop}%
\bibitem [{\citenamefont {Daw}\ \emph {et~al.}(2011)\citenamefont {Daw},
  \citenamefont {Lawson},\ and\ \citenamefont {Bauschlicher}}]{Daw_HfB_2011}%
  \BibitemOpen
  \bibfield  {author} {\bibinfo {author} {\bibfnamefont {M.~S.}\ \bibnamefont
  {Daw}}, \bibinfo {author} {\bibfnamefont {J.~W.}\ \bibnamefont {Lawson}},\
  and\ \bibinfo {author} {\bibfnamefont {C.~W.}\ \bibnamefont {Bauschlicher}},\
  }\bibfield  {title} {\bibinfo {title} {Interatomic potentials for zirconium
  diboride and hafnium diboride},\ }\href
  {https://doi.org/10.1016/j.commatsci.2011.04.038} {\bibfield  {journal}
  {\bibinfo  {journal} {Computational Materials Science}\ }\textbf {\bibinfo
  {volume} {50}},\ \bibinfo {pages} {2828} (\bibinfo {year}
  {2011})}\BibitemShut {NoStop}%
\bibitem [{\citenamefont {Jang}\ \emph {et~al.}(2018)\citenamefont {Jang},
  \citenamefont {Kim},\ and\ \citenamefont {Lee}}]{Jang_Zn_2018}%
  \BibitemOpen
  \bibfield  {author} {\bibinfo {author} {\bibfnamefont {H.-S.}\ \bibnamefont
  {Jang}}, \bibinfo {author} {\bibfnamefont {K.-M.}\ \bibnamefont {Kim}},\ and\
  \bibinfo {author} {\bibfnamefont {B.-J.}\ \bibnamefont {Lee}},\ }\bibfield
  {title} {\bibinfo {title} {Modified embedded-atom method interatomic
  potentials for pure zn and mg--zn binary system},\ }\href
  {https://doi.org/10.1016/j.calphad.2018.01.003} {\bibfield  {journal}
  {\bibinfo  {journal} {Calphad}\ }\textbf {\bibinfo {volume} {60}},\ \bibinfo
  {pages} {200} (\bibinfo {year} {2018})}\BibitemShut {NoStop}%
\bibitem [{\citenamefont {Lee}\ \emph {et~al.}(2003)\citenamefont {Lee},
  \citenamefont {Shim},\ and\ \citenamefont {Baskes}}]{Lee_Ni_2003}%
  \BibitemOpen
  \bibfield  {author} {\bibinfo {author} {\bibfnamefont {B.-J.}\ \bibnamefont
  {Lee}}, \bibinfo {author} {\bibfnamefont {J.-H.}\ \bibnamefont {Shim}},\ and\
  \bibinfo {author} {\bibfnamefont {M.~I.}\ \bibnamefont {Baskes}},\ }\bibfield
   {title} {\bibinfo {title} {Semiempirical atomic potentials for the fcc
  metals cu, ag, au, ni, pd, pt, al, and pb based on first and second
  nearest-neighbor modified embedded atom method},\ }\href
  {https://doi.org/10.1103/PhysRevB.68.144112} {\bibfield  {journal} {\bibinfo
  {journal} {Physical Review B}\ }\textbf {\bibinfo {volume} {68}},\ \bibinfo
  {pages} {144112} (\bibinfo {year} {2003})}\BibitemShut {NoStop}%
\bibitem [{\citenamefont {Dong}\ \emph {et~al.}(2012)\citenamefont {Dong},
  \citenamefont {Kim}, \citenamefont {Ko}, \citenamefont {Lee},\ and\
  \citenamefont {Lee}}]{Dong_Co_2012}%
  \BibitemOpen
  \bibfield  {author} {\bibinfo {author} {\bibfnamefont {W.-P.}\ \bibnamefont
  {Dong}}, \bibinfo {author} {\bibfnamefont {H.-K.}\ \bibnamefont {Kim}},
  \bibinfo {author} {\bibfnamefont {W.-S.}\ \bibnamefont {Ko}}, \bibinfo
  {author} {\bibfnamefont {B.-M.}\ \bibnamefont {Lee}},\ and\ \bibinfo {author}
  {\bibfnamefont {B.-J.}\ \bibnamefont {Lee}},\ }\bibfield  {title} {\bibinfo
  {title} {Atomistic modeling of pure co and co--al system},\ }\href
  {https://doi.org/10.1016/j.calphad.2012.04.001} {\bibfield  {journal}
  {\bibinfo  {journal} {Calphad}\ }\textbf {\bibinfo {volume} {38}},\ \bibinfo
  {pages} {7} (\bibinfo {year} {2012})}\BibitemShut {NoStop}%
\bibitem [{\citenamefont {Tsuru}\ and\ \citenamefont
  {Suzudo}(2018)}]{TSURU2018221}%
  \BibitemOpen
  \bibfield  {author} {\bibinfo {author} {\bibfnamefont {T.}~\bibnamefont
  {Tsuru}}\ and\ \bibinfo {author} {\bibfnamefont {T.}~\bibnamefont {Suzudo}},\
  }\bibfield  {title} {\bibinfo {title} {First-principles calculations of
  interaction between solutes and dislocations in tungsten},\ }\href
  {https://doi.org/https://doi.org/10.1016/j.nme.2018.07.007} {\bibfield
  {journal} {\bibinfo  {journal} {Nuclear Materials and Energy}\ }\textbf
  {\bibinfo {volume} {16}},\ \bibinfo {pages} {221} (\bibinfo {year}
  {2018})}\BibitemShut {NoStop}%
\bibitem [{\citenamefont {Feng}\ \emph {et~al.}(2024)\citenamefont {Feng},
  \citenamefont {Zhou}, \citenamefont {Zhou}, \citenamefont {Fu}, \citenamefont
  {Luo},\ and\ \citenamefont {Liu}}]{feng2024solute}%
  \BibitemOpen
  \bibfield  {author} {\bibinfo {author} {\bibfnamefont {J.}~\bibnamefont
  {Feng}}, \bibinfo {author} {\bibfnamefont {K.}~\bibnamefont {Zhou}}, \bibinfo
  {author} {\bibfnamefont {X.}~\bibnamefont {Zhou}}, \bibinfo {author}
  {\bibfnamefont {X.}~\bibnamefont {Fu}}, \bibinfo {author} {\bibfnamefont
  {Q.}~\bibnamefont {Luo}},\ and\ \bibinfo {author} {\bibfnamefont
  {Z.}~\bibnamefont {Liu}},\ }\bibfield  {title} {\bibinfo {title} {Solute
  strengthening and softening from screw dislocation in bcc tantalum: A
  first-principles study},\ }\href@noop {} {\bibfield  {journal} {\bibinfo
  {journal} {arXiv preprint arXiv:2404.05175}\ } (\bibinfo {year}
  {2024})}\BibitemShut {NoStop}%
\bibitem [{\citenamefont {Hu}\ \emph {et~al.}(2017)\citenamefont {Hu},
  \citenamefont {Fellinger}, \citenamefont {Butler}, \citenamefont {Wang},
  \citenamefont {Darling}, \citenamefont {Kecskes}, \citenamefont {Trinkle},\
  and\ \citenamefont {Liu}}]{Liu}%
  \BibitemOpen
  \bibfield  {author} {\bibinfo {author} {\bibfnamefont {Y.-J.}\ \bibnamefont
  {Hu}}, \bibinfo {author} {\bibfnamefont {M.~R.}\ \bibnamefont {Fellinger}},
  \bibinfo {author} {\bibfnamefont {B.~G.}\ \bibnamefont {Butler}}, \bibinfo
  {author} {\bibfnamefont {Y.}~\bibnamefont {Wang}}, \bibinfo {author}
  {\bibfnamefont {K.~A.}\ \bibnamefont {Darling}}, \bibinfo {author}
  {\bibfnamefont {L.~J.}\ \bibnamefont {Kecskes}}, \bibinfo {author}
  {\bibfnamefont {D.~R.}\ \bibnamefont {Trinkle}},\ and\ \bibinfo {author}
  {\bibfnamefont {Z.-K.}\ \bibnamefont {Liu}},\ }\bibfield  {title} {\bibinfo
  {title} {Solute-induced solid-solution softening and hardening in bcc
  tungsten},\ }\href {https://doi.org/10.1016/j.actamat.2017.09.019} {\bibfield
   {journal} {\bibinfo  {journal} {Acta Materialia}\ }\textbf {\bibinfo
  {volume} {141}},\ \bibinfo {pages} {304} (\bibinfo {year}
  {2017})}\BibitemShut {NoStop}%
\bibitem [{\citenamefont {Zheng}\ \emph {et~al.}(2020)\citenamefont {Zheng},
  \citenamefont {Li}, \citenamefont {Tran}, \citenamefont {Chen}, \citenamefont
  {Horton}, \citenamefont {Winston}, \citenamefont {Persson},\ and\
  \citenamefont {Ong}}]{ZHENG202040}%
  \BibitemOpen
  \bibfield  {author} {\bibinfo {author} {\bibfnamefont {H.}~\bibnamefont
  {Zheng}}, \bibinfo {author} {\bibfnamefont {X.-G.}\ \bibnamefont {Li}},
  \bibinfo {author} {\bibfnamefont {R.}~\bibnamefont {Tran}}, \bibinfo {author}
  {\bibfnamefont {C.}~\bibnamefont {Chen}}, \bibinfo {author} {\bibfnamefont
  {M.}~\bibnamefont {Horton}}, \bibinfo {author} {\bibfnamefont
  {D.}~\bibnamefont {Winston}}, \bibinfo {author} {\bibfnamefont {K.~A.}\
  \bibnamefont {Persson}},\ and\ \bibinfo {author} {\bibfnamefont {S.~P.}\
  \bibnamefont {Ong}},\ }\bibfield  {title} {\bibinfo {title} {Grain boundary
  properties of elemental metals},\ }\href
  {https://doi.org/https://doi.org/10.1016/j.actamat.2019.12.030} {\bibfield
  {journal} {\bibinfo  {journal} {Acta Materialia}\ }\textbf {\bibinfo {volume}
  {186}},\ \bibinfo {pages} {40} (\bibinfo {year} {2020})}\BibitemShut
  {NoStop}%
\end{thebibliography}%

\clearpage
\onecolumngrid

\renewcommand{\topfraction}{0.9}
\renewcommand{\bottomfraction}{0.8}
\renewcommand{\textfraction}{0.07}
\renewcommand{\floatpagefraction}{0.6}
\setcounter{topnumber}{4}
\setcounter{bottomnumber}{4}
\setcounter{totalnumber}{6}

\setcounter{section}{0}
\setcounter{figure}{0}
\setcounter{table}{0}
\setcounter{equation}{0}
\renewcommand{\thesection}{S\arabic{section}}
\renewcommand{\thesubsection}{S\arabic{section}.\arabic{subsection}}
\renewcommand{\thefigure}{S\arabic{figure}}
\renewcommand{\thetable}{S\arabic{table}}
\renewcommand{\theequation}{S\arabic{equation}}
\def\theHsection{S\arabic{section}}
\def\theHfigure{S\arabic{figure}}
\def\theHtable{S\arabic{table}}
\def\theHequation{S\arabic{equation}}

\begin{center}
  \textbf{\large Supplementary Information}
\end{center}

\section{Convergence with training-set size}
\label{sec:si_training_convergence}
The structural library was taken from the database of Kolli \textit{et al.}~\cite{Kolli}. Crystallographic symmetry analysis of these prototypes identified more than 2500 symmetry-inequivalent sites, each representing one local atomic environment. Sites were chosen from this pool by farthest-point sampling on the Mahalanobis distance in atomic cluster expansion (ACE) descriptor space~\cite{piersante_prm}. Sampling started from a seed set of the HCP, FCC, BCC, $\omega$, and C15 Laves prototypes, and each subsequent step added the site farthest from those already chosen.

\begin{figure}[htbp]
  \centering
  \includegraphics[width=\textwidth]{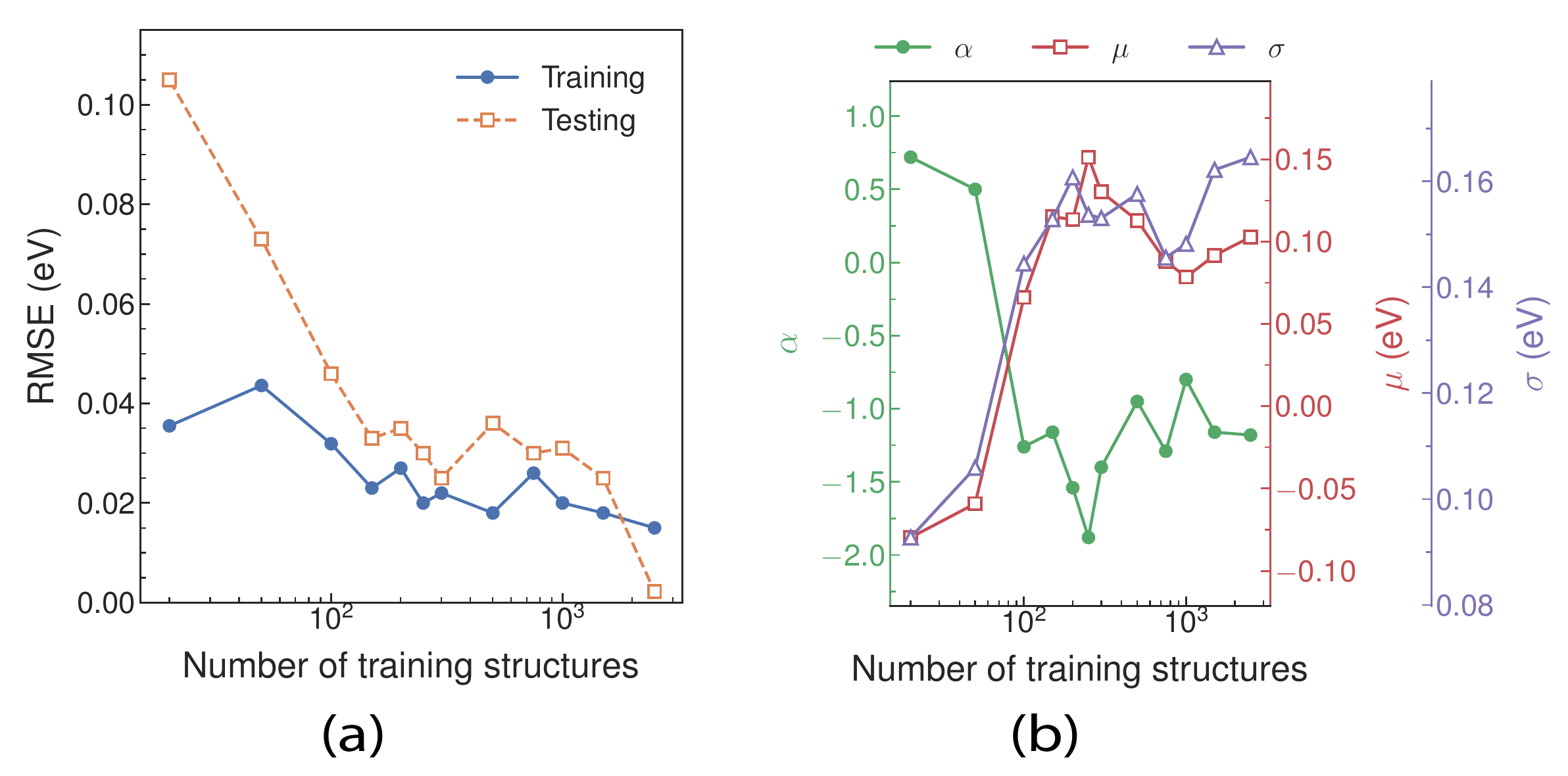}
  \caption{
    Convergence of the Al--Mg interaction model with training-set size.
    (a) Training and testing root-mean-square errors (RMSE) in the solute-substitution energies against the number of sites selected by farthest-point sampling in ACE descriptor space.
    (b) Shape ($\alpha$), location ($\mu$), and scale ($\sigma$) parameters of a skew-normal distribution fitted to the predicted Mg grain-boundary segregation-energy spectrum over approximately 80,000 grain-boundary sites from random Al polycrystals~\cite{Wagih_Schuh_2022}. A training-set size of 150 sites was adopted.
  }
  \label{fig:si_training_convergence}
\end{figure}

We used Al--Mg to determine the number of training sites required for converged predictions. Models were parameterized on the first $N$ sampled sites, for $N$ from 20 to 2500, and tested on the sites left out of the fit. \Cref{fig:si_training_convergence}a shows the resulting training and testing errors in the solute-substitution energies. The testing RMSE falls from 105\,meV at $N=20$ to 33\,meV at $N=150$, and changes by less than 10\,meV beyond that point.

We also checked the convergence of the predicted property itself. Each of these models was applied to approximately 80,000 grain-boundary sites drawn from the random Al polycrystals of Wagih \textit{et al.}~\cite{Wagih_Schuh_2022}, and the resulting segregation-energy spectrum was fitted to a skew-normal distribution. \Cref{fig:si_training_convergence}b shows the shape ($\alpha$), location ($\mu$), and scale ($\sigma$) parameters against training-set size. All three parameters scatter for small training sets and settle as more distinct environments enter the fit. Beyond 150 sites, both the testing error and the fitted spectrum parameters are stable. We therefore adopted 150 training sites throughout, which balances the prediction error against the cost of generating the first-principles data.

\section{Edge-dislocation strengthening calculations}
\label{sec:si_edge_strengthening}

The edge-dislocation strengthening calculations follow the framework of Leyson \textit{et al.}~\cite{LEYSON_CURTIN_Al}. In this model, the energy fluctuations encountered as an edge dislocation moves through a random solid solution are set by the binding-energy landscape $U(x_i,y_j)$. This landscape is the solute binding energy evaluated as a function of solute position relative to the dislocation core. A representative binding-energy landscape for Al--Mg is shown in \cref{fig:almg_dft}b. The dislocation lowers its energy by adopting a roughened configuration of amplitude $w_c$ and characteristic length $\zeta_c$. These two quantities set the strengthening energy barrier $\Delta E_b$ and the critical resolved shear stress (CRSS). The Al dislocation line tension, the solute misfit volumes for each Al--X system, and the remaining material parameters required by the model were taken from the same reference.

\begin{figure}[htbp]
  \centering
  \includegraphics[width=0.9\textwidth]{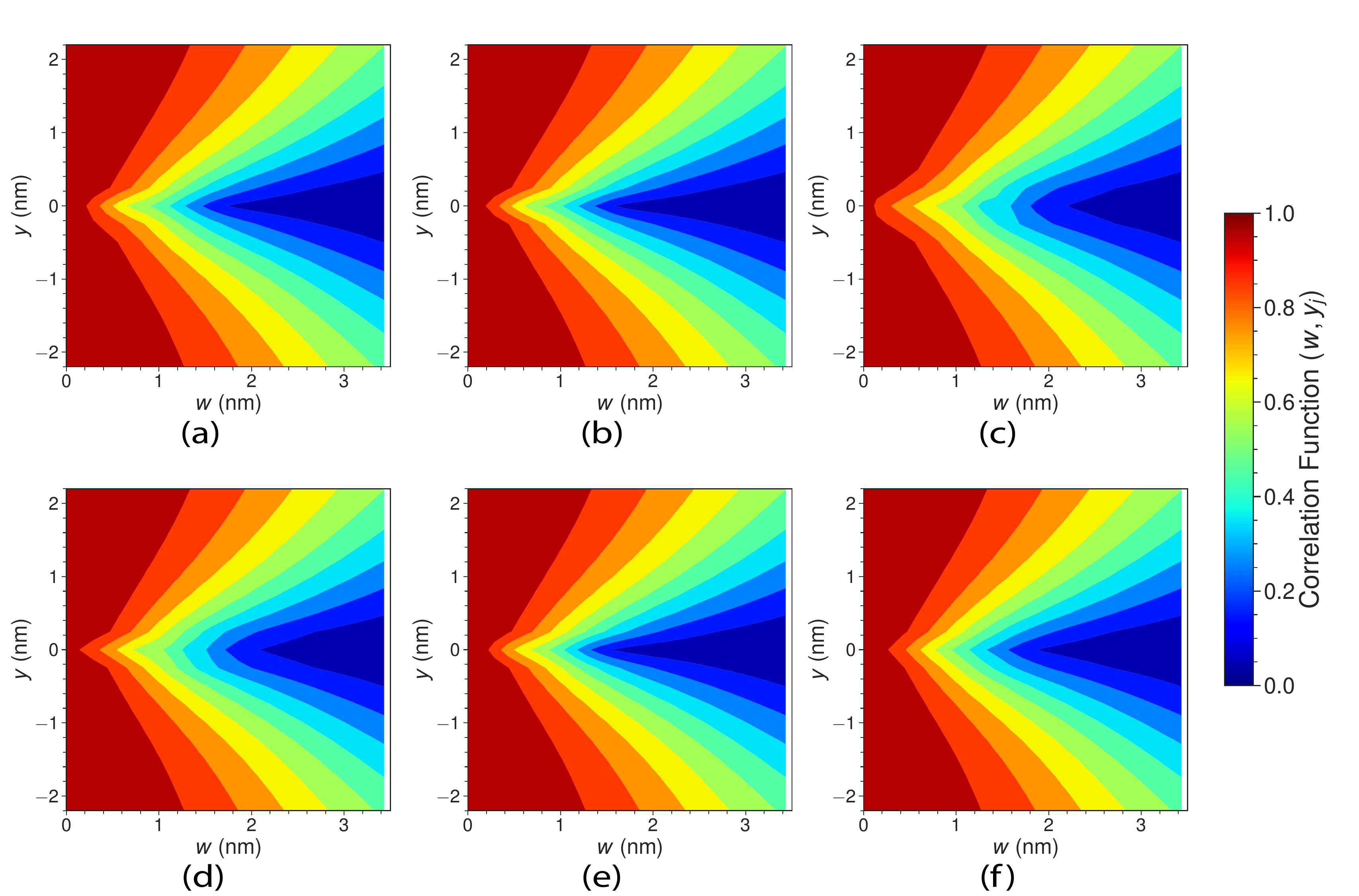}
  \caption{
    Correlation function $\chi(w,y_j)$ of the solute--edge-dislocation binding energy as a function of dislocation displacement $w$ and atomic row $y_j$, for (a) Mg, (b) Cu, (c) Cr, (d) Mn, (e) Si, and (f) Fe solutes in Al. Rows are indexed normal to the slip plane, and $\chi$ measures how much of the landscape at row $y_j$ is retained after the dislocation glides a distance $w$.
  }
  \label{fig:si_edge_chi}
\end{figure}

The correlation function $\chi(w,y_j)$ describes how the binding-energy landscape at an atomic row $y_j$ changes when the dislocation is displaced by a distance $w$. \Cref{fig:si_edge_chi} shows $\chi(w,y_j)$ computed from the predicted Al--X solute--dislocation binding energies. Interactions close to the dislocation core decorrelate over short glide distances, while the more distant elastic contributions remain correlated over larger displacements. The distant contributions therefore add less to the energy fluctuations that oppose dislocation motion.

\begin{figure}[htbp]
  \centering
  \includegraphics[width=0.9\textwidth]{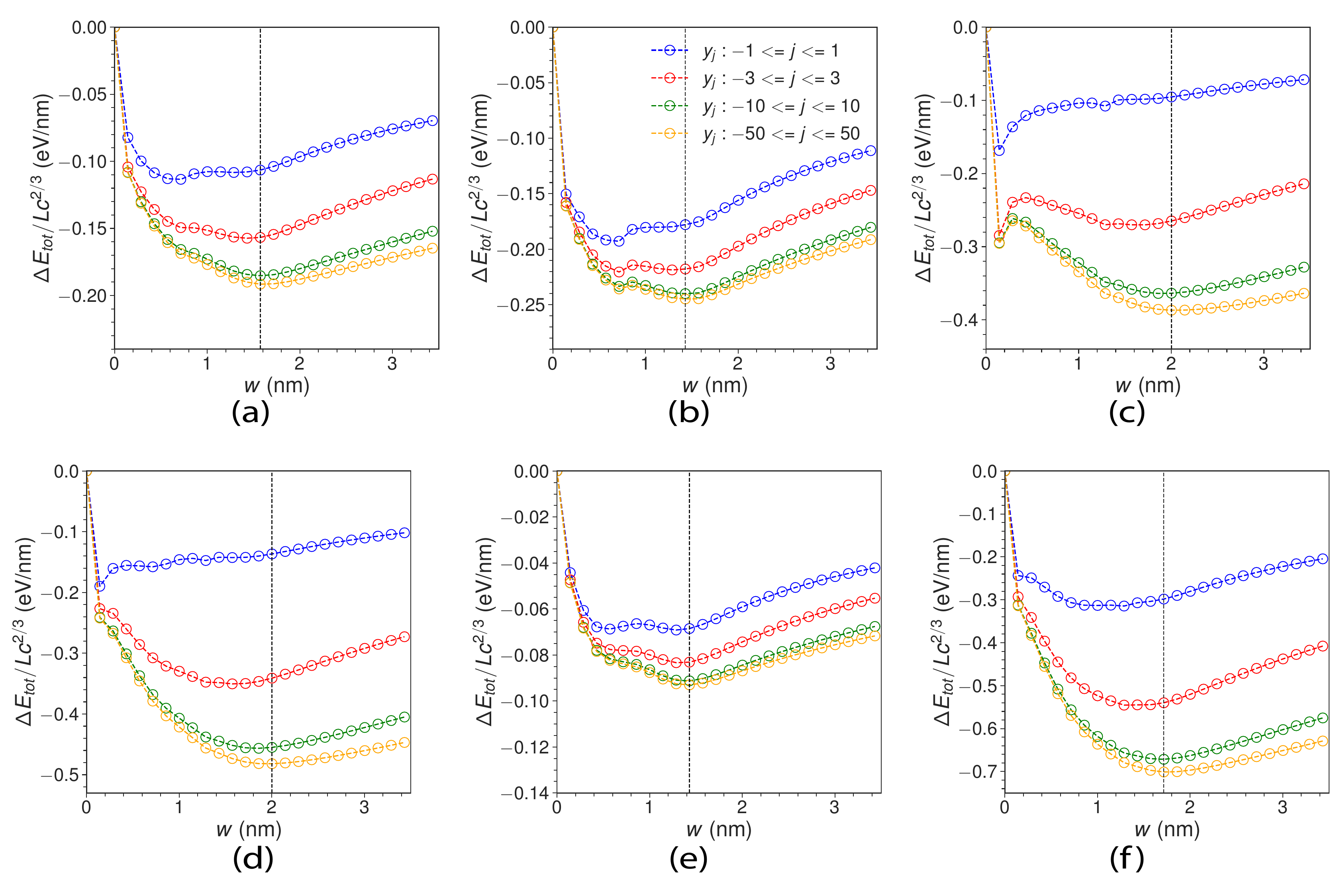}
  \caption{
    Convergence of the edge-dislocation energy landscape with respect to the range of atomic rows included normal to the slip plane for (a) Mg, (b) Cu, (c) Cr, (d) Mn, (e) Si, and (f) Fe solutes in Al. The scaled total energy, $\Delta E_{\mathrm{tot}}/(L c^{2/3})$, is shown as a function of the roughening amplitude $w$ for progressively increasing ranges of $y_j$. Vertical dashed lines indicate the corresponding optimized $w_c$.
  }
  \label{fig:si_edge_energy_convergence}
\end{figure}

The fluctuation energy was combined with the energetic cost of increasing the dislocation line length to determine the preferred roughening amplitude. Because the solute--dislocation interaction extends into the elastic far field, we tested convergence with respect to the number of atomic rows retained. \Cref{fig:si_edge_energy_convergence} compares the energy profiles obtained over progressively larger ranges of $y_j$. The minima obtained with $-10\leq j\leq10$ already lie close to those obtained with $-50\leq j\leq50$, so the optimized $w_c$ and the resulting barrier are converged with respect to this range.

\begin{figure}[htbp]
  \centering
  \includegraphics[width=0.45\textwidth]{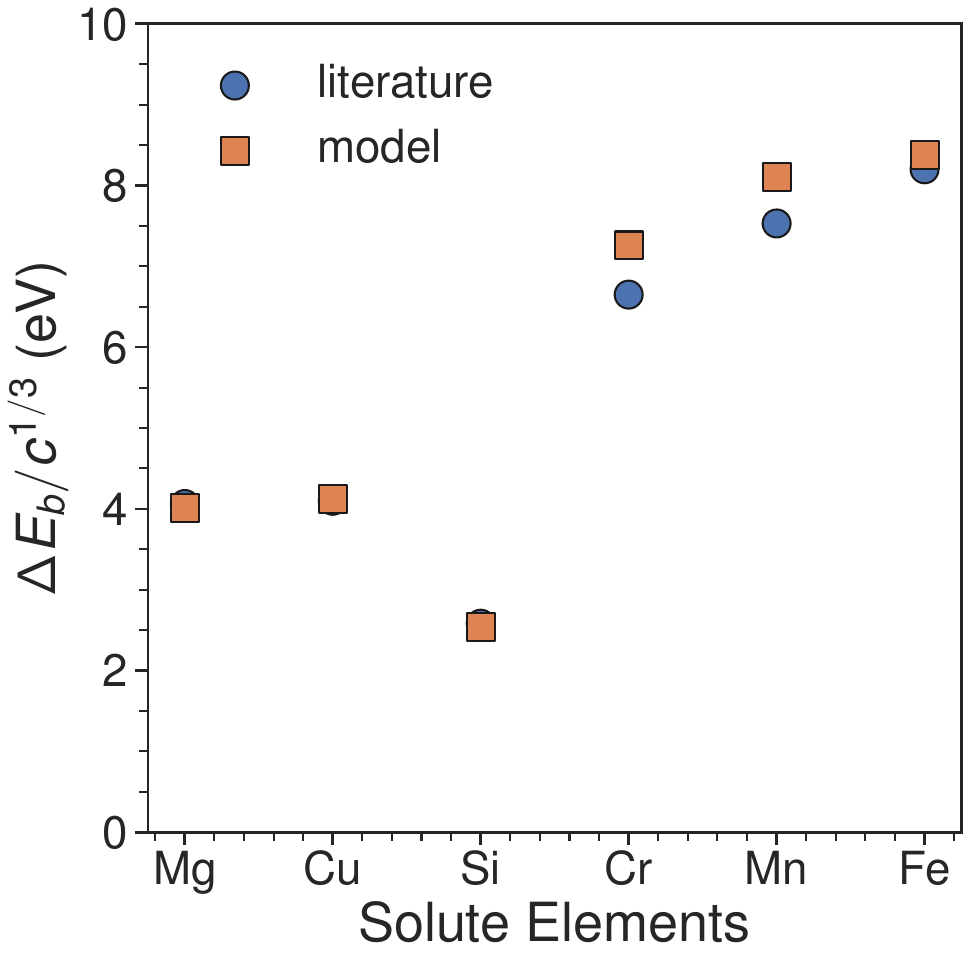}
  \caption{
    Characteristic strengthening barrier $\Delta E_b/c^{1/3}$ for Mg, Cu, Cr, Mn, Si, and Fe in Al, compared with the values reported by Leyson \textit{et al.}~\cite{LEYSON_CURTIN_Al}.
  }
  \label{fig:si_edge_barrier}
\end{figure}

The characteristic barrier $\Delta E_b$ for thermally activated glide was then obtained from the optimized dislocation configuration, again following Leyson \textit{et al.}~\cite{LEYSON_CURTIN_Al}. In the dilute limit the barrier scales as $c^{1/3}$, so $\Delta E_b/c^{1/3}$ can be compared directly between solutes. \Cref{fig:si_edge_barrier} shows that the values obtained with the binding-energy model parameterized in this study agree with those reported by Leyson \textit{et al.}~\cite{LEYSON_CURTIN_Al} for Mg, Cu, Cr, Mn, Si, and Fe in Al.

\section{Screw-dislocation binding energies}
\label{sec:si_screw_validation}

The strengthening models for dilute BCC alloys require the spatial distribution of solute--screw-dislocation binding energies around the dislocation core~\cite{GHAFAROLLAHI_Curtin_BCC}. We write the binding energy of a solute at position $(x_i,y_j)$ relative to the screw dislocation as $U_{ij}=U(x_i,y_j)$. The $\frac{1}{2}\langle111\rangle$ screw-dislocation core has threefold symmetry, so symmetry-related solute positions share the same binding energy and need to be evaluated only once. First-principles studies commonly report these energies against a site index that labels successive symmetry-inequivalent positions outward from the core~\cite{RAO_BCC, Liang_Qi_desc, TSURU2018221, feng2024solute, WAKEDA_screw_Fe}. As the dislocation advances by one Peierls-valley spacing $a$, the change in binding energy is

\begin{equation}
  \Delta U_{ij}(a)
  =
  U(x_i-a,y_j)-U(x_i,y_j).
\end{equation}

In the dilute limit, the primary input to the strengthening models is $\Delta\widetilde{E}_{p}$, which is computed as~\cite{GHAFAROLLAHI_Curtin_BCC}

\begin{equation}
  \Delta \widetilde{E}_{p}
  =
  \left[
    c\sum_{i,j}\left(\Delta U_{ij}(a)\right)^2
  \right]^{1/2},
\end{equation}

where $c$ is the solute concentration. The site-resolved binding-energy landscape around the screw core is therefore the atomistic input to the strengthening calculations.

\begin{figure}[htbp]
  \centering
  \includegraphics[width=1.0\textwidth]{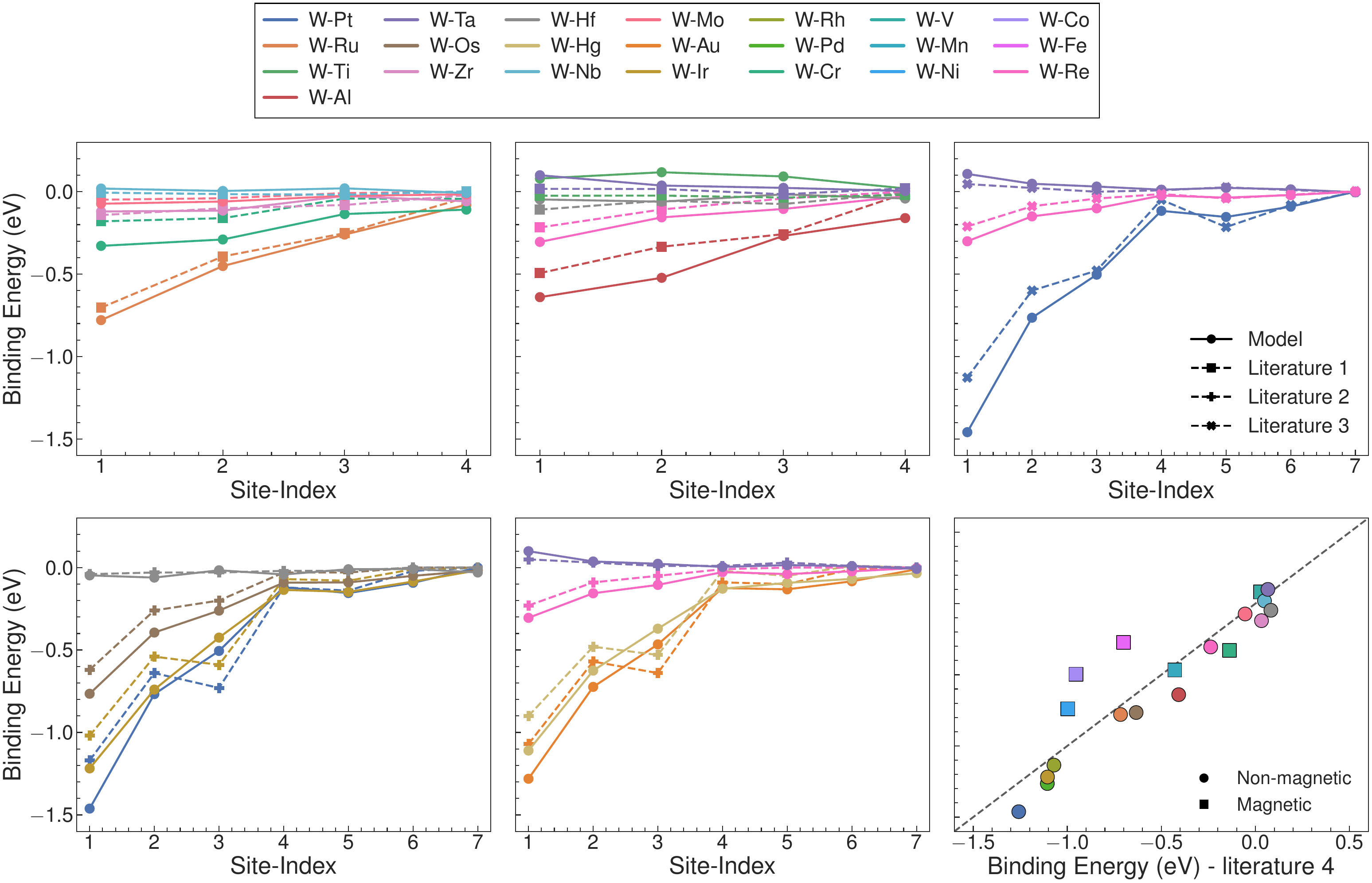}
  \caption{
    Validation of predicted solute--screw-dislocation binding energies in W against available DFT calculations. Panels (a,b) compare the present predictions with the results of Rao \textit{et al.}~\cite{RAO_BCC}, (c) with Hu \textit{et al.}~\cite{Liang_Qi_desc}, and (d,e) with Tsuru and Suzudo~\cite{TSURU2018221}, at the corresponding symmetry-inequivalent sites around the $\frac{1}{2}\langle111\rangle$ screw-dislocation core. Panel (f) compares the binding energy at the first site with published calculations~\cite{Liu}, for which only this site was available. Circular and square markers in (f) denote non-magnetic and magnetic solutes, respectively. The reference calculations for the magnetic solutes were performed without spin polarization, unlike the present calculations.
  }
  \label{fig:si_w_screw_validation}
\end{figure}

\begin{figure}[htbp]
  \centering
  \includegraphics[width=\textwidth]{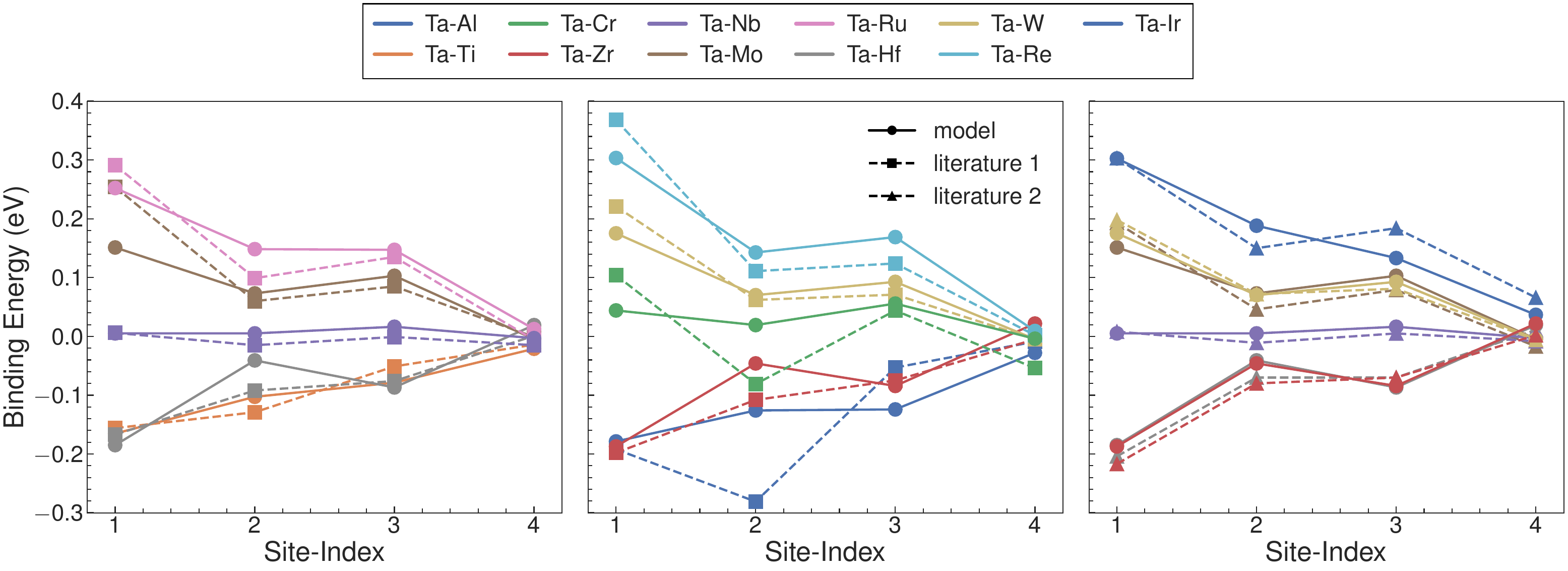}
  \caption{
    Validation of predicted solute--screw-dislocation binding energies in Ta against available DFT calculations. Panels (a,b) compare the present predictions with the results of Rao \textit{et al.}~\cite{RAO_BCC} and (c) with Feng \textit{et al.}~\cite{feng2024solute}, at the corresponding symmetry-inequivalent sites around the $\frac{1}{2}\langle111\rangle$ screw-dislocation core.
  }
  \label{fig:si_ta_screw_validation}
\end{figure}

\begin{figure}[htbp]
  \centering
  \includegraphics[width=\textwidth]{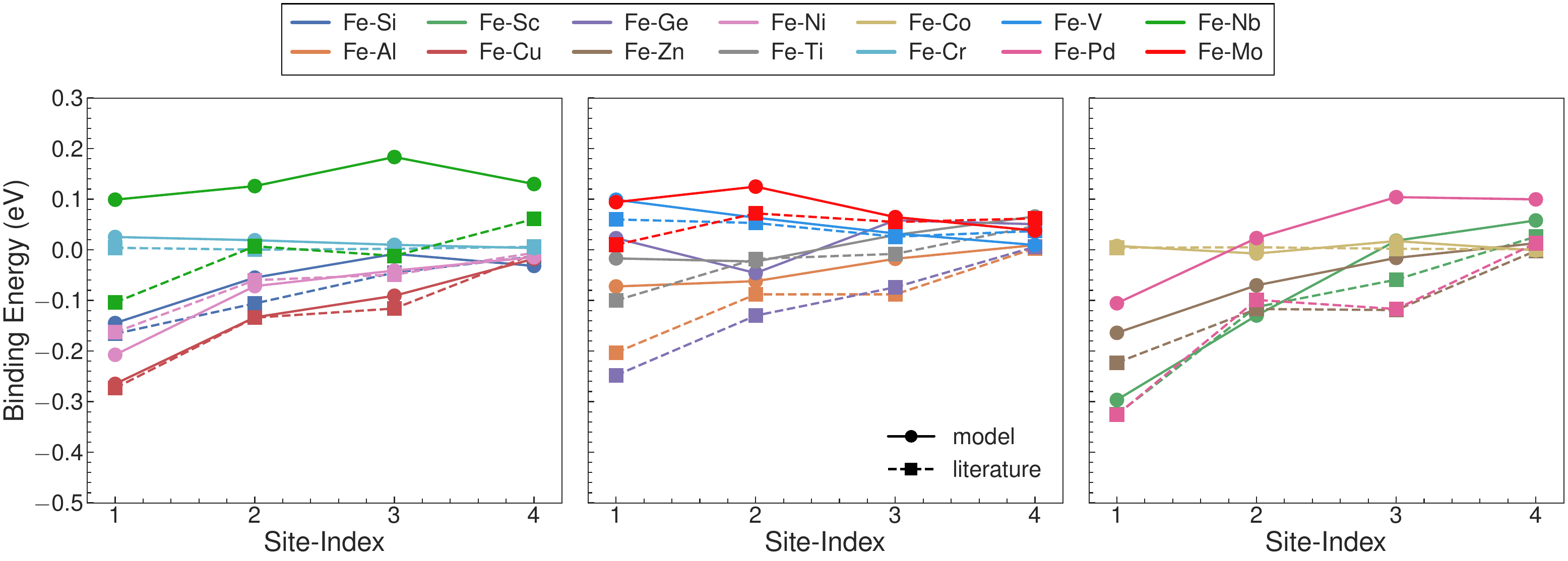}
  \caption{
    Validation of predicted solute--screw-dislocation binding energies in Fe against available DFT calculations. Panels (a--c) compare the present predictions with the results of Wakeda \textit{et al.}~\cite{WAKEDA_screw_Fe}, at the corresponding symmetry-inequivalent sites around the $\frac{1}{2}\langle111\rangle$ screw-dislocation core.
  }
  \label{fig:si_fe_screw_validation}
\end{figure}

\begin{figure}[htbp]
  \centering
  \includegraphics[width=0.75\textwidth]{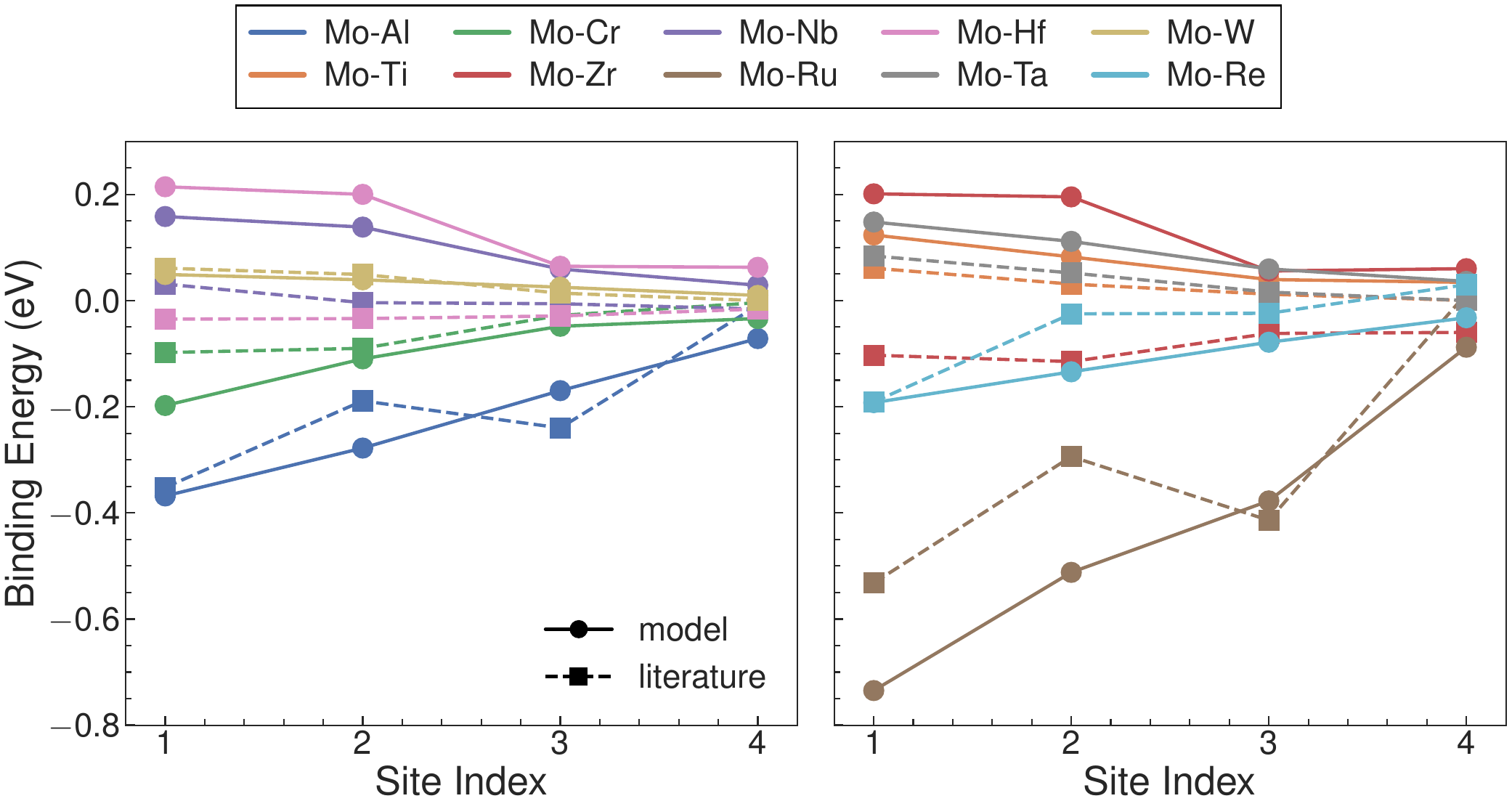}
  \caption{
    Validation of predicted solute--screw-dislocation binding energies in Mo against available DFT calculations. Panels (a,b) compare the present predictions with the results of Rao \textit{et al.}~\cite{RAO_BCC}, at the corresponding symmetry-inequivalent sites around the $\frac{1}{2}\langle111\rangle$ screw-dislocation core.
  }
  \label{fig:si_mo_screw_validation}
\end{figure}

\begin{figure}[htbp]
  \centering
  \includegraphics[width=0.45\textwidth]{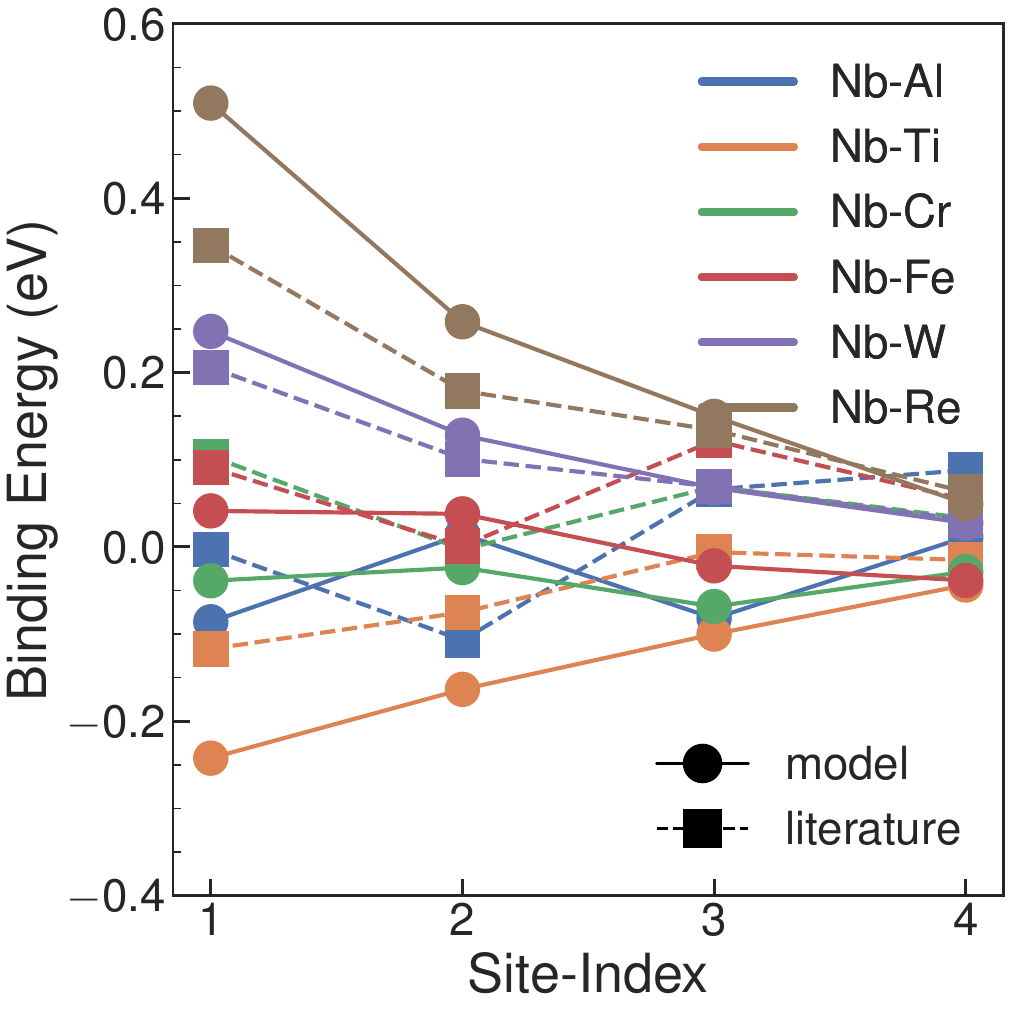}
  \caption{
    Validation of predicted solute--screw-dislocation binding energies in Nb against available DFT calculations, for the solutes not shown in the main text. The present predictions are compared with the results of Rao \textit{et al.}~\cite{RAO_BCC} at the corresponding symmetry-inequivalent sites around the $\frac{1}{2}\langle111\rangle$ screw-dislocation core.
  }
  \label{fig:si_nb_screw_validation}
\end{figure}

We validated the predicted site-resolved binding-energy landscapes for screw dislocations in five BCC solvents. \Cref{fig:si_w_screw_validation,fig:si_ta_screw_validation,fig:si_fe_screw_validation,fig:si_mo_screw_validation,fig:si_nb_screw_validation} compare the predictions of our model with published first-principles calculations for W, Ta, Fe, Mo, and Nb~\cite{RAO_BCC, Liang_Qi_desc, TSURU2018221, feng2024solute, WAKEDA_screw_Fe, Liu}.
\Cref{fig:fe_strengthening} compares the temperature dependence of the CRSS obtained from these energies for Fe--Si and Fe--Ni with experimental measurements~\cite{KITAJIMA1979965,CHEN19811171}.

\section{Validation of the relaxation procedure}
\label{sec:si_relax_validation}

Computing the solute--defect binding energy requires two models, as set out in \cref{eq:solute_defect_binding_energy_with_relaxation_redefined,eq:defect_local_function,eq:force_difference_ace}. A static energy model predicts the unrelaxed solute-substitution binding energy, and a force model predicts the solute-induced forces that relax the local atomic environment after substitution. To verify that this scheme reproduces relaxed binding energies, we considered the Al $\Sigma5(0\bar{1}\bar{3})$ grain boundary of Zheng \textit{et al.}~\cite{ZHENG202040}.
Four symmetry-inequivalent sites lie at the grain boundary, arranged in a kite-like pattern, and we used one of these as the test site.

\begin{figure}[htbp]
  \centering
  \includegraphics[width=0.55\textwidth]{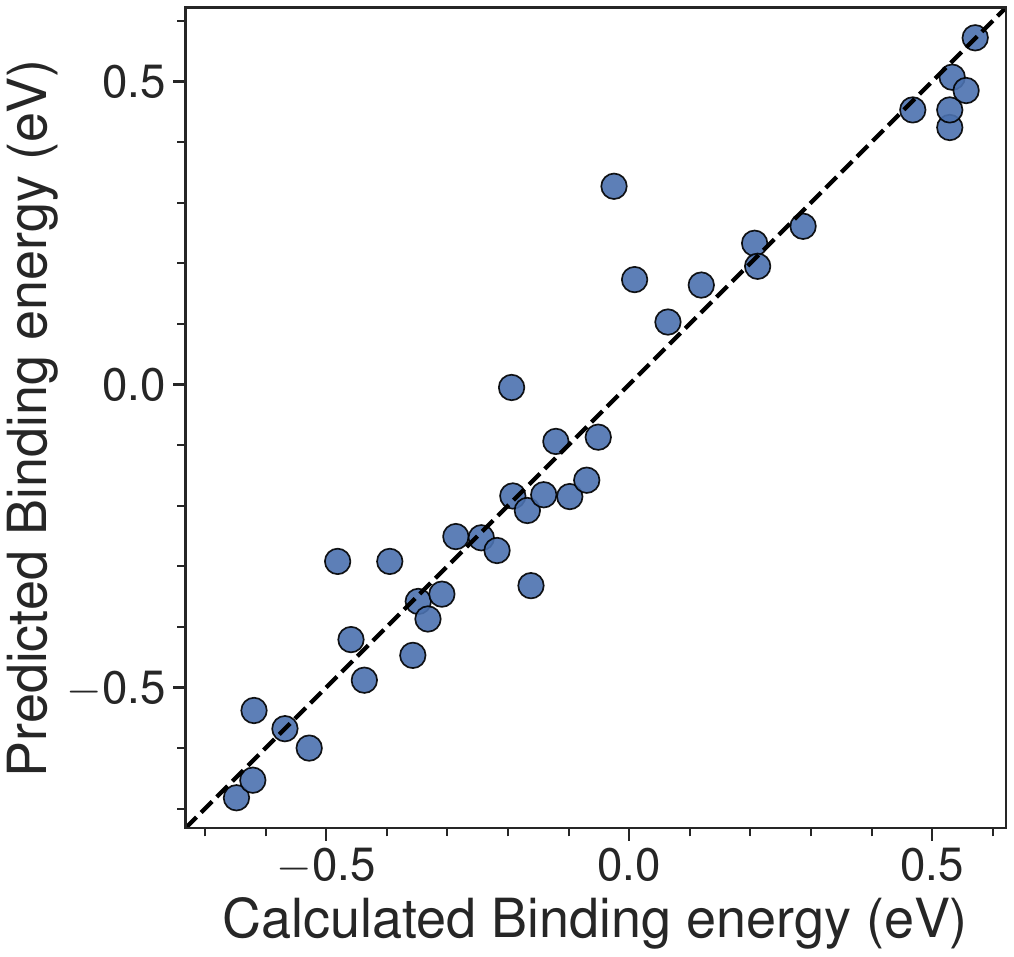}
  \caption{
    Validation of the relaxation procedure for solute binding at one of the four symmetry-inequivalent sites in the kite-like pattern of the Al $\Sigma5(0\bar{1}\bar{3})$ grain boundary. Relaxed binding energies from the present framework, which combines the static energy model with relaxation driven by the predicted solute-induced forces, are plotted against direct DFT calculations. The root-mean-square error over the solutes shown is 93\,meV.
  }
  \label{fig:si_relax_validation}
\end{figure}

For each solute, we computed the relaxed binding energy at this site in two ways. In the first, all sites in the cell were relaxed with DFT, and the relaxed energies gave the solute--grain-boundary binding energy. In the second, the learning framework of \cref{fig:mldefect_workflow} computed the same quantity, separating the static binding energy from the relaxation energy. \Cref{fig:si_relax_validation} compares the two. The predictions agree with the DFT values with an RMSE of 93\,meV, showing that the force model recovers the relaxation contribution to the binding energy.

\end{document}